\documentclass[journal, lettersize]{IEEEtran}

\newcommand{\edit}[1]{{\color{black} #1}}

\usepackage{soul}

\usepackage{amsmath,amsfonts}
\usepackage{array}
\usepackage{textcomp}
\usepackage{stfloats}
\usepackage{url}
\usepackage{verbatim}
\usepackage{graphicx}
\def\BibTeX{{\rm B\kern-.05em{\sc i\kern-.025em b}\kern-.08em
		T\kern-.1667em\lower.7ex\hbox{E}\kern-.125emX}} 
\usepackage{balance} 

\usepackage{xargs}                  
 \usepackage{latexsym}
\usepackage[table,xcdraw]{xcolor}
\usepackage{tabularx}
\usepackage{amssymb, amsthm}
\usepackage{placeins}
\usepackage[font=small,labelfont=bf]{caption}
\usepackage{subcaption}
\usepackage{mathtools}
\usepackage{multirow}
\usepackage{cite, enumerate}
\usepackage[inline,shortlabels]{enumitem}
\usepackage{dsfont}
\usepackage{stackengine,scalerel}
\usepackage{bm}
\usepackage{accents}
\usepackage[normalem]{ulem}
\usepackage{tikz}
\usepackage{circuitikz}
\usepackage{tikz-3dplot}
\usetikzlibrary{shapes.geometric, arrows, positioning, decorations.pathreplacing,decorations.pathmorphing,shapes,backgrounds,patterns,decorations.text}
\usepackage{tkz-euclide}
\tikzset{
    bs/.pic = {                                      
        \draw[line width = 1pt,-round cap] (0,0.4\R) -- (-0.2\R,-0.2\R);
        \draw[line width = 1pt,-round cap] (0,0.4\R) -- (0.2\R,-0.2\R);
        \draw[line width = 1pt] (-0.2\R,-0.2\R) -- (0.133\R,0);
        \draw[line width = 1pt] (0.2\R,-0.2\R) -- (-0.133\R,0);
        \draw[line width = 1pt,-round cap] (-0.133\R,0) -- (0.067\R,0.2\R);
        \draw[line width = 1pt,-round cap] (0.133\R,0) -- (-0.067\R,0.2\R);
        \draw[line width = 1pt,-round cap] (-0.213\R,0.4\R) -- (0.213\R,0.4\R);
        \draw[line width = 1pt,-round cap] \foreach \x in {-0.21, -0.14,...,0.22} {(\x\R,0.4\R) -- (\x\R,0.47\R)};
        \node (dim) at (0,0)  [align=center,minimum width=0.5\R,minimum height=1\R] {};
    },
}
\tikzset{
    user/.pic = {     
        \draw[rounded corners=0.02\R] (-0.09\R,-0.17\R) rectangle (0.09\R,0.17\R) ;                     
        \draw[fill=gray] (-0.08\R,-0.12\R) rectangle (0.08\R,0.12\R);                          
        \draw[rounded corners=0.005\R] (-0.04\R,0.14\R) rectangle (0.04\R,0.15\R);                     
        \draw (0,-0.14\R) circle (0.012\R) ; 
        \node (dim) at (0,0)  [align=center,minimum width=0.2\R,minimum height=0.3\R] {};
    }
}

\tikzset{
  drone/.pic = {
    \begin{scope}[scale=0.3]
      \fill[black] (-1.2,0) to[out=5,in=175] (1.2,0)
                     -- (0.7,-0.3) -- (-0.7,-0.3) -- cycle;
      \foreach \x in {-1.2,1.2} {
        \draw[very thick, black, line cap=round] (\x,0.1) -- (\x,0.4); 
        \draw[very thick, black, line cap=round] (\x-0.5,0.4) -- (\x+0.5,0.4); 
        \fill[black] (\x,0.4) circle (0.06); 
      }
      \fill[black] (-0.5,-0.3) -- (-0.9,-1) -- (-0.7,-1) -- (-0.3,-0.3) -- cycle;
      \fill[black] (0.5,-0.3) -- (0.9,-1) -- (0.7,-1) -- (0.3,-0.3) -- cycle;
      \fill[black] (-0.25,-0.75) rectangle (0.25,-1.25);
      \fill[red] (0,-1.0) circle (0.08);
    \end{scope}
  }
}

\tikzset{
    target/.pic = {
    \begin{scope}[scale=0.6]
        \tikzset{every path/.style={line width=1.3pt}}
        \draw
            (-1,0) -- (-0.75,0)
            .. controls (-0.65,0) and (-0.65,-0.1) .. (-0.6,-0.1)
            arc[start angle=270, end angle=450, radius=0.2cm]
            .. controls (-0.55,-0.1) and (-0.55,0) .. (-0.45,0)
            -- (0.45,0)
            .. controls (0.55,0) and (0.55,-0.1) .. (0.6,-0.1)
            arc[start angle=270, end angle=450, radius=0.2cm]
            .. controls (0.65,-0.1) and (0.65,0) .. (0.75,0)
            -- (1,0) -- (1,0.5) -- (-1,0.5) -- cycle;
        \draw[line width=1pt] (-0.6,0.5) -- (-0.4,0.9) -- (0.4,0.9) -- (0.6,0.5);
        \draw[line width=1pt] (-0.3,0.55) rectangle (0.0,0.85);
        \draw[line width=1pt] (0.1,0.55) rectangle (0.4,0.85);
        \fill (-0.6,-0.1) circle (0.02);
        \fill (0.6,-0.1) circle (0.02);
        \end{scope}
    }
}
\tikzset{
    repeater/.pic={
        \begin{scope}[scale=.78]
            \tikzset{every path/.style={line width=1.3pt}}
            \draw (-.6,-.2) rectangle (.6,.4);
            \draw (-.6,0) -- (-.6,.8);   
            \draw (.6,.4) -- (.6,.8);     

            \draw (-.9,1) -- (-.6,.8) -- (-0.3,1) -- cycle;
	     \draw (.3,1) -- (.6,.8) -- (0.9,1) -- cycle;
         \draw[->,thick, blue] (-.6,1) .. controls (-.4,1) and (-.4,1) .. (.25,1) node [xshift= -2mm, yshift=2mm]{$\alpha_{\sfu,l}$};
	     \draw[<-,thick, red] (-.4,.8) .. controls (-.4,.8) and (-.4,.8) .. (.4,.8) node [xshift= -4mm, yshift=-2mm]{$\alpha_{\sfd,l}$};
        \end{scope}
    }
}

\tikzset{
    repeater_second/.pic={
        \begin{scope}[scale=.78]
            \tikzset{every path/.style={line width=1.3pt}}
            \draw (-.6,-.2) rectangle (.6,.4);
            \draw (-.6,0) -- (-.6,.8);   
            \draw (.6,.4) -- (.6,.8);     

            \draw (-.9,1) -- (-.6,.8) -- (-0.3,1) -- cycle;
	     \draw (.3,1) -- (.6,.8) -- (0.9,1) -- cycle;
         \draw[->,thick, blue] (-.6,1) .. controls (-.4,1) and (-.4,1) .. (.25,1) node [xshift= -2mm, yshift=2mm]{$\alpha_{\sfu,l'}$};
	     \draw[<-,thick, red] (-.4,.8) .. controls (-.4,.8) and (-.4,.8) .. (.4,.8) node [xshift= -4mm, yshift=-2mm]{$\alpha_{\sfd,l'}$};
        \end{scope}
    }
}

\DeclareMathAlphabet\mathbfcal{OMS}{cmsy}{b}{n}

\usepackage{nicematrix}
\usepackage{arydshln}

\newenvironment{myfigure*}
{\begin{figure*}[!t]\centering}
	{\hrule\end{figure*}}

\newcommand{\mt}[1]{\mathsf{#1}}

\newcommand{\E}[1]{{ \mathbb{E} \big[#1  \big] }}
\newcommand{\Elr}[1]{{ \mathbb{E} \left[#1  \right] }}

\newcommand{\bsr}[1]{{\left[ #1 \right]}}
\newcommand{\bbr}[1]{{\left\{ #1 \right\}}}

\newcommand{\snorm}[1]{{ \left\Vert #1 \right\Vert_{2}^2 }}

\newcommand{\vect}[1]{{\mathbf{ #1}}}

\newcommand{\ocirc}[1]{\ThisStyle{\ensurestackMath{%
  \stackon[.3pt]{\SavedStyle#1}{\SavedStyle\kern.05\LMpt\circ}}}}

\newcommand{\abslr}[1]{{\left\lvert {#1}\right\rvert}}
\newcommand{\abs}[1]{{\big\lvert {#1}\big\rvert}}

\def\vI{\vect{I}}

\def\sfd{{\mt{d}}}

\def\sfu{{\mt{u}}}

\def\vZ{\mathbf{0}}

\newtheorem{thm}{Theorem}

\newtheorem{prop}{Proposition}

\newtheorem{res}{Result}

\usepackage{amsmath,amssymb,amsfonts}
\usepackage{array}
\usepackage{textcomp}
\usepackage{stfloats}
\usepackage{url}
\usepackage{verbatim}
\usepackage{graphicx}
\usepackage{cite}
\usepackage{color}
\usepackage{xcolor}
\usepackage{algorithm, algpseudocode}
\usepackage{booktabs}

\definecolor{BluishGreen}{RGB}{0,158,115}

\usepackage[acronym,shortcuts]{glossaries}
\newacronym{3GPP}{3GPP}{3rd Generation Partnership Project}
\newacronym{5G}{5G}{fifth-generation}
\newacronym{AP}{AP}{access point}
\newacronym{AWGN}{AWGN}{additive white Gaussian noise}
\newacronym{BS}{BS}{base station}
\newacronym{CCCP}{CCCP}{concave-convex procedure}
\newacronym{qos}{QoS}{quality-of-service}
\newacronym{CDF}{CDF}{cumulative distribution function}
\newacronym{CSCG}{CSCG}{circularly symmetric complex Gaussian}
\newacronym{CSI}{CSI}{channel state information}
\newacronym{DC}{DC}{difference of convex}
\newacronym{DMRS}{DMRS}{demodulation reference signals}
\newacronym{iid}{i.i.d.}{independent and identically distributed}
\newacronym{ISI}{ISI}{inter-symbol interference}
\newacronym{LDT}{LDT}{Lagrangian dual transform}
\newacronym{LoS}{LoS}{line-of-sight}
\newacronym{MIMO}{MIMO}{multiple-input multiple-output}
\newacronym{MMSE}{MMSE}{minimum mean-squared error}
\newacronym{MRT}{MRT}{maximum ratio transmission}
\newacronym{NCR}{NCR}{network-controlled repeater}
\newacronym{NLoS}{NLoS}{non-line-of-sight}
\newacronym{NR}{NR}{New Radio}
\newacronym{PDF}{PDF}{probability density function}
\newacronym{QT}{QT}{quadratic transform}
\newacronym{RAMIMO}{RA-MIMO}{repeater-assisted massive MIMO}
\newacronym{RF}{RF}{radio frequency}
\newacronym{RIS}{RIS}{reconfigurable intelligent surface}
\newacronym{SE}{SE}{spectral efficiency}
\newacronym{SI}{SI}{side information}
\newacronym{SINR}{SINR}{signal-to-interference-plus-noise ratio}
\newacronym{SNR}{SNR}{signal-to-noise ratio}
\newacronym{TDD}{TDD}{time-division duplex}
\newacronym{UatF}{UatF}{use-and-then-forget}
\newacronym{UE}{UE}{user equipment}
\newacronym{ZF}{ZF}{zero forcing}

 \usepackage[breaklinks]{hyperref}
 \hypersetup{
 	colorlinks   = true, 
 	urlcolor     = cyan, 
 	linkcolor    = magenta, 
 	citecolor   = magenta, 
}
\usepackage[capitalise,nameinlink]{cleveref}  
\usepackage{prettyref}
\crefformat{equation}{(#2#1#3)} 

\crefname{figure}{Fig.}{Figs.}
\crefname{section}{Sec.}{Secs.}
\crefname{algocf}{Algo.}{Algos.}
\Crefname{algocf}{Algorithm}{Algorithms}
\crefname{thm}{Theorem}{Theorem}
\crefname{res}{Result}{Results}

\allowdisplaybreaks

\begin{document}

\title{Robust Gain Control for Repeater-Assisted Massive MIMO With Imperfect CSI and Calibration Errors}
\author{Kohei Ueda,~\IEEEmembership{Graduate Student Member, IEEE}, Anubhab Chowdhury,~\IEEEmembership{Member, IEEE},\\Koji Ishibashi,~\IEEEmembership{Senior Member, IEEE}, and Erik G. Larsson,~\IEEEmembership{Fellow, IEEE}
\thanks{
{A part of this work has been presented in the 34th European Signal Processing Conference~(EUSIPCO), 2026~\cite{Ueda2026Calibration}.}}
\thanks{The work of K. Ueda was performed while visiting Link\"oping University.}
\thanks{Kohei Ueda and Koji Ishibashi are with the Advanced Wireless and Communication Research Center (AWCC), The University of Electro-Communications, Tokyo 182-8585, Japan (Emails: \{kohei.ueda, koji\}@ieee.org)}
\thanks{Anubhab Chowdhury and Erik G. Larsson are with the Department of Electrical Engineering (ISY), Linköping University, 58183 Linköping, Sweden. Emails: {\{anuch87, erik.g.larsson\}{@liu.se}}}
\thanks{This work was supported in part by the KAW foundation, ELLIIT, the Swedish Research Council (VR), JST CRONOS, Japan Grant Number JPMJCS24N1, and JST BOOST, Japan Grant Number JPMJBS2415.}
}


\maketitle

\begin{abstract}
Reciprocity-based downlink beamforming is imperative for scalable time-division duplex~(TDD) massive MIMO deployments; however, the calibrated transceiver coefficients deviate over time, and/or there can be measurement errors in the calibration process itself, introducing errors in the downlink beamforming gain. This, coupled with the estimation error of the over-the-air reciprocal channels, can further deteriorate the achievable downlink \edit{spectral efficiency (SE)}. Specifically, in a massive MIMO system with a large number of~(swarm) dual-antenna repeaters, a mismatch between forward and reverse path gains at the repeaters can exacerbate the overall calibration error between the users and the base-station~(BS), which potentially also contains calibration errors of their individual radio-frequency chains. 
We derive an analytical~(closed-form lower bound) expression of the downlink SE accounting for the channel estimation error and calibration imperfections at all terminals. Finally, we develop a framework for repeater gain optimization using fractional programming. The presented results can then be simplified to several special cases, underscoring situations wherein such errors can become pronounced.
\end{abstract}


\section{Introduction}
\IEEEPARstart{M}{assive} \ac{MIMO}, a key technology of \ac{5G} mobile communication systems, provides high \ac{SE} and enhanced spatial multiplexing by leveraging large antenna arrays at the \ac{BS} \cite{2014_Erik_Magazine}.
However, cellular massive \ac{MIMO} systems suffer from coverage holes caused by shadowing and blockages.
Furthermore, in \ac{LoS} environments, the limited number of propagation paths constrains the effective channel rank, which in turn restricts the spatial multiplexing gains that massive \ac{MIMO} can otherwise provide.
\par
Distributed \ac{MIMO}, in which \acp{AP} are geographically distributed across the coverage area and cooperatively serve all \acp{UE}, has been actively investigated as a promising approach for achieving uniform \ac{qos}~\cite{2017_CFvsSC}. However, its practical deployment requires extensive high-capacity fronthaul infrastructure and synchronization among geographically separated \acp{AP}, which leads to high deployment and operational costs. 

As an alternative solution for resolving the limitations of cellular massive \ac{MIMO} and the deployment challenges of distributed \ac{MIMO} systems,~\ac{RAMIMO} was conceptualized  in~\cite{2005_repeater_cellular, 2007_repeater_WCDMA, 2010_repeater_LoSMIMO}. Dense deployments of repeaters~(often termed swarms of repeaters) and associated signal processing challenges~(such as inter-repeater interactions) have recently been investigated in~\cite{Sara_Vieira_Erik_Mag, 2025_Jianan_repeater,2026_repeater_Mag}. 
These repeaters are low-cost, low-power devices, capable of receiving and retransmitting signals instantly with amplification. They can be deployed on a large scale, geographically distributed across cells, to mitigate coverage holes and increase channel rank in cellular massive \gls{MIMO} systems~\cite{Byoung_Magazine}. Numerical experiments in~\cite{Sara_Vieira_Erik_Mag} demonstrated that \ac{RAMIMO} systems can procure \gls{SE} comparable to distributed \gls{MIMO} while obviating the large high-capacity fronthaul signaling overhead and the phase synchrony required by the latter. Moreover, the compatibility of repeaters with the next generation of wireless physical layer technologies has been studied in~\cite{Anubhab_Erik_ISAC_Repeater, Martin_Anubhab_Erik_ICASSP, Sergiy_WCL, Ozan_repeaters, Erik_EUSIPCO, Ueda2026TDDvsFDD, 2026_ueda_VTC}.
\edit{
In addition to the aforementioned studies demonstrating the benefits of repeaters, the uplink performance of RA-MIMO systems has also been analytically investigated in \cite{2026_repeater_OFDM, 2026_iimori_repeater_diversity}.
}
Finally, the dual-antenna repeater\footnote{As delineated in~\cite{Sara_Vieira_Erik_Mag}, repeaters can essentially be manufactured in a more rudimentary form as single-antenna~(the same antenna, shared between the input-output amplifier chain, is used simultaneously for transmission and reception) or dual-antenna with dedicated amplification paths for uplink and downlink. While the former does not require reciprocity calibration, it offers less amplification gain compared to the latter. Also, dual-antenna repeaters are more robust to self-oscillation, making them a more practically viable choice.} technology is actively being considered in the \ac{5G} \ac{NR} standards since \gls{3GPP} Release $18$~\cite{3gpp}, named as \gls{NCR}.
\par
\edit{Here, we underscore that the aforementioned studies on \ac{RAMIMO} largely rely on the assumption of perfect \ac{CSI} for uplink combining~\cite{2025_Jianan_repeater}, power control~\cite{Ozan_repeaters}, etc.
However, in practical systems, \ac{CSI} is acquired through channel estimation and is inevitably subject to estimation errors, which can degrade the beamforming performance and the resulting \ac{SE}.
In addition to 
imperfect \ac{CSI}, dual-antenna repeaters need to be reciprocal to appear transparent to the \gls{BS} and the \acp{UE}, i.e., the gains of the \ac{RF} analog circuits for the forward and reverse paths should be equal.}
In this regard,~\cite{Erik_WCL} developed an over-the-air reciprocity calibration framework to estimate the ratio of the forward to reverse path gains, following which a compensation for the mismatch in the uplink/downlink \ac{RF} circuit gains can be executed. 
The propounded strategy in~\cite{Erik_WCL} also extends to multiple repeaters.
Nonetheless, these over-the-air calibration techniques heavily rely on channel estimates, which in turn are prone to errors. When reciprocity-based beamforming is applied in the downlink, the calibration errors degrade the beamforming gain, and consequently the overall downlink \gls{SE}~\cite{Luo_Calibration, 2018_Emil_reciprocityError, 2017_Vieira_TWC, 2014_Caire_calibrationSync, Adve_TCOM, Ueda2026CalibrationDMIMO}.
\par
\edit{
Existing studies on reciprocity calibration can be broadly categorized into three groups based on the considered system architecture: conventional massive MIMO, distributed MIMO, and \ac{RAMIMO} systems.
For conventional massive MIMO systems, \cite{Luo_Calibration} investigated the effects of calibration errors at the \ac{BS} and \acp{UE} on the downlink \ac{SE} performance.
In \cite{2018_Emil_reciprocityError}, the authors derived a closed-form expression of the downlink \ac{SINR} for a massive \ac{MIMO} system with imperfect \ac{CSI} in addition to calibration errors at the \ac{BS} and \acp{UE}.
In contrast, the work in \cite{2017_Vieira_TWC} proposed a calibration method for massive \ac{MIMO} systems and evaluated the performance through real-world experiments.
Different from the aforementioned works for massive \ac{MIMO} systems,~\cite{2014_Caire_calibrationSync, Adve_TCOM, Ueda2026CalibrationDMIMO} investigated the calibration method and the effects of calibration errors in distributed \ac{MIMO} systems. Then~\cite{2014_Caire_calibrationSync} proposed an over-the-air calibration method among distributed \acp{AP} to achieve reciprocity-based coherent downlink beamforming.
The works in \cite{Adve_TCOM, Ueda2026CalibrationDMIMO} evaluated the effects of calibration errors on the downlink \ac{SE} performance in distributed \ac{MIMO} systems.
While \cite{Adve_TCOM} derived a closed-form expression of the downlink \ac{SINR} with calibration errors, \cite{Ueda2026CalibrationDMIMO} discussed the optimality of the calibration process in terms of maximizing the downlink \ac{SE}.
These, however, do not consider the existence of repeaters, which can introduce additional calibration errors due to the mismatch between the forward and reverse link gains and the resulting degradation in the downlink \ac{SE}.
The work in~\cite{Yiming_PIMRC} investigated the effects of mismatched forward and reverse link gains at the repeaters on the downlink~\gls{SINR}. Nevertheless, the results therein ignore the possible direct link channel between the \gls{BS} and the \acp{UE}, and are restricted to the errors only in the repeaters' calibration coefficients. Table~\ref{tab:comparison_related_works} compares the system assumptions and analytical scope of the proposed framework with those of the most relevant papers.
\par
Finally, in contrast to the aforementioned uplink analyses~\cite{2026_repeater_OFDM, 2026_iimori_repeater_diversity}, we derive closed-form expressions for the downlink SE of RA-MIMO systems that quantify the joint effects of imperfect \ac{CSI} and residual reciprocity calibration errors at the BS, UEs, and multiple repeaters. The analysis includes the direct BS–UE link and both \ac{LoS} and \ac{NLoS} BS–repeater channels. We use the resulting expressions to design a robust repeater gain-control method.
}
\begin{table*}[t]
\centering
\caption{\edit{Comparison with existing studies on reciprocity calibration errors.}}
\label{tab:comparison_related_works}
\renewcommand{\arraystretch}{1.25}
\setlength{\tabcolsep}{5pt}
\begin{tabular}{lcccccc}
\toprule
& \textbf{Direct link}
& \textbf{Multiple repeaters}
& \textbf{Imperfect CSI}
& \textbf{Calibration-error sources}
& \textbf{BS--repeater channel}
& \textbf{Gain control} \\
\midrule
Massive MIMO
\cite{Luo_Calibration,2018_Emil_reciprocityError,
2017_Vieira_TWC}
& Yes
& N/A
& Partially
& BS and/or UE
& N/A
& No \\
Distributed MIMO
\cite{2014_Caire_calibrationSync,Adve_TCOM, Ueda2026CalibrationDMIMO}
& Yes
& N/A
& No
& Access points
& N/A
& No \\
\ac{RAMIMO}
\cite{Yiming_PIMRC}
& No
& Yes
& Yes
& Repeater only
& \ac{LoS}
& No \\
\textbf{Proposed framework}
& \textbf{Yes}
& \textbf{Yes}
& \textbf{Yes}
& \textbf{BS, UE, and repeaters}
& \textbf{LoS and NLoS}
& \textbf{Yes} \\

\bottomrule
\end{tabular}
\end{table*}
\par
\subsection*{Key Contributions}
\begin{enumerate}
\item We develop a framework to analyze the downlink performance of \ac{RAMIMO} systems under imperfect \ac{CSI} and reciprocity calibration errors at the \acp{UE}, \ac{BS}, and repeaters. We first characterize the ergodic capacity and then evaluate the side-information bound with downlink \ac{DMRS}.
\item We derive a closed-form downlink \ac{SINR} lower bound using the use-and-then-forget approach. The expression explicitly captures beamforming uncertainty, calibration-induced self-interference, channel-estimation errors, and multi-user interference for both \ac{MRT} and \ac{ZF} precoding. This yields a comprehensive performance analysis under practical non-ideal environments.
\item To validate the tightness of the proposed analysis framework, we evaluate the channel hardening behavior of the \ac{RAMIMO} system under two BS-to-repeater channel models: a deterministic \ac{LoS} model and a \ac{NLoS} Rayleigh fading model. This analysis provides an assessment of how accurately the proposed \ac{SINR} expression captures, asymptotically, the system performance in the large-antenna regime.
\item We further propose a repeater gain control method based on the derived \ac{SINR} expression. By explicitly accounting for the effects of imperfect \ac{CSI} and calibration errors, the proposed method enables robust gain control that remains effective under these impairments.
\end{enumerate}
\par
Numerical results demonstrate the effect of calibration errors and imperfect \ac{CSI} based on the proposed framework, and the effectiveness of the proposed gain control method.

\subsubsection*{Notation}
The identity matrix of size $N$ and all-zero vector of size $N\times 1$ are denoted as $\mathbf{I}_N$ and $\mathbf{0}_N$, respectively.
A \ac{CSCG} distribution with mean vector $\boldsymbol{\mu}$, and covariance matrix $\boldsymbol{\Sigma}$ is denoted by $\mathcal{CN}(\boldsymbol{\mu},\boldsymbol{\Sigma})$.
The operators $(\cdot)^{*}$, $(\cdot)^{\mathrm{T}}$, and $(\cdot)^{\mathrm{H}}$ denote the conjugate, transpose, and Hermitian transpose, respectively.
The expectation, Hadamard product, and $\ell_2$-norm are denoted as $\mathbb{E}[\cdot]$, $\odot$, and $\|\cdot\|$, respectively.

\section{System Model}
\begin{figure}[t]
	\centering
		\begin{tikzpicture}
		\newdimen\R
		\R=2cm
		\draw (-4,3) pic (BSt) {bs} node [xshift = 0mm, yshift=12mm] {$\mathbf{t}_{\mathrm{dl}}\in\mathbb{C}^{N}$};
		\draw (1.7,.7) pic (UE) {user};
		\draw (2.4,1.7) pic (UE2) {user};		
		\draw (2,3.1) pic (UE3) {user} node [yshift=-6mm, xshift=2.3mm]{$k$-th User~$\bbr{t_{\mathrm{U}, k}, r_{\mathrm{U}, k}}$};
		\draw (-2,1) pic (R) {repeater} node [yshift=-4mm]{$l$-th repeater};
		\node  [align=center,below=-4mm of BStdim.south] {\gls{MIMO} \gls{BS}\\ $\bbr{\mathbf{T}_{\mathrm{B}},\mathbf{R}_{\rm B}}$};
		
		\draw[-{Stealth[length=3.5mm,  open, round]},black, dashed, thick,shorten >= 0.3cm] (-4,3.8) to (-2.2,1.7) node [xshift=-5mm, yshift=13mm]{$\mathbf{g}_{l}^{\rm T}$};
		
		\draw[-{Stealth[length=3.5mm,  open, round]},black, dashed, thick,shorten >= 0.3cm] (-4,3.8) to (2,3.1) node [xshift=-15mm, yshift=0mm]{$\mathbf{h}_{k}$};
		
		\draw[-{Stealth[length=3.5mm,  open, round]},black, dashed, thick,shorten >= 0.3cm] (-1.4,1.9) to (2,3.1) node [xshift=-20mm, yshift=-4mm]{$f_{k, l}$};

\draw[-{Stealth[length=3.5mm,  open, round]},black, dashed, thick,shorten >= 0.3cm] (-1.4,1.9) to (2.4,1.7);
\draw[-{Stealth[length=3.5mm,  open, round]},black, dashed, thick,shorten >= 0.3cm] (-1.4,1.9) to (1.7,1); 
		\end{tikzpicture}
	\caption{Swarm repeater-assisted system. Dashed lines~($--$) indicate over-the-air channels that are reciprocal. Solid lines ($-$) in blue and red along the repeater indicate the forward and reverse path gains. }\label{fig:system_model}
\end{figure}
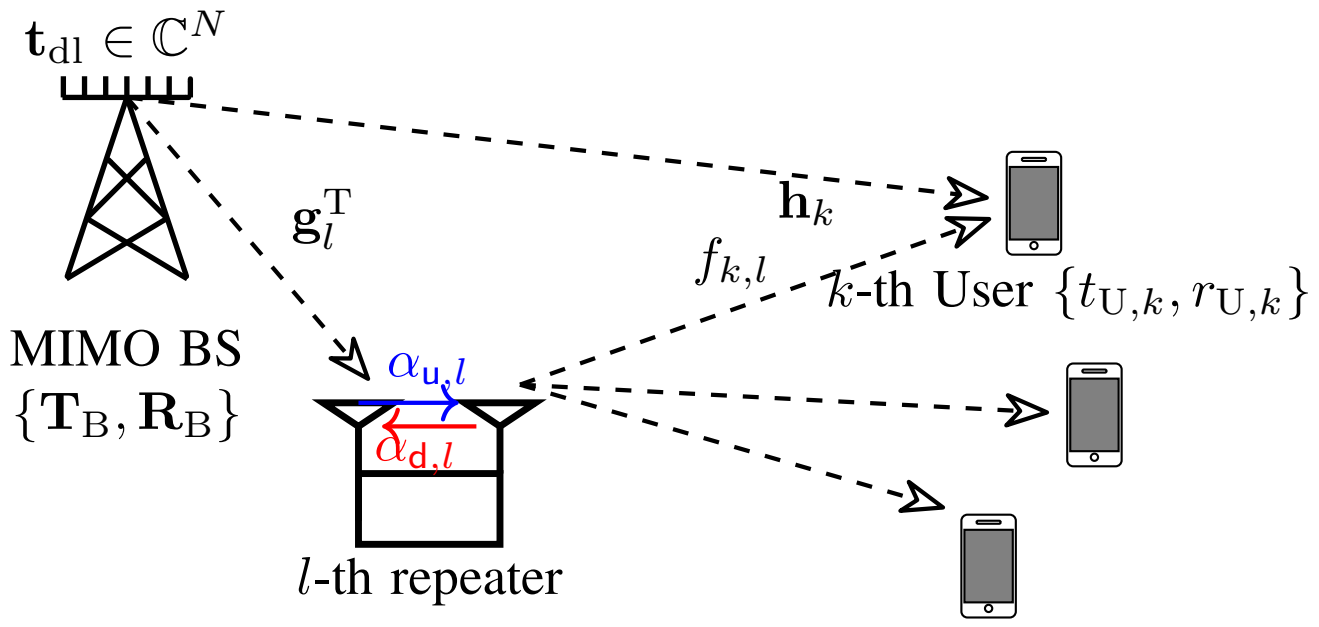

We consider a dual-antenna repeater-assisted system where $K$ \acp{UE} are being served by a massive \gls{MIMO} \gls{BS} and $L$ repeaters, operating in \gls{TDD}, shown in Fig. \ref{fig:system_model}.
The \gls{BS} is equipped with $N$ antennas, and \acp{UE} are all single-antenna. 
The diagonal matrices $\mathbf{T}_{\rm B}$ and $\mathbf{R}_{\rm B}\in\mathbb{C}^{N\times N}$ consist of the transmit and receive reciprocity coefficients, representing the phase and amplitude offsets of the transceiver circuits.
Their $n$-th diagonal elements, $t_{\mathrm{B}, n}$ and $r_{\mathrm{B}, n}$, correspond to the $n$-th \gls{BS} antenna.
Similarly, the reciprocity coefficients for the $k$-th \gls{UE} are denoted by $\left\{t_{\mathrm{U}, k}\right\}$ and $\left\{r_{\mathrm{U}, k}\right\}$. 
Then, let $\alpha_{\mathrm{u},\ell}$ and $\alpha_{\mathrm{d},\ell}$ be the forward and reverse link complex-valued gains of the $\ell$-th repeater.
Next, the over-the-air channels from the $k$-th \gls{UE} to the \gls{BS}, the $\ell$-th repeater to the \gls{BS}, and the $\ell$-th repeater to the $k$-th \gls{UE} are denoted by $\mathbf{h}_{k}\in\mathbb{C}^{N\times 1}$, $\mathbf{g}_{\ell}\in\mathbb{C}^{N\times 1}$, and $f_{k,\ell}\in\mathbb{C}$, respectively.
These over-the-air channels are reciprocal.

\par
The uplink channel from the $k$-th \gls{UE} to the \gls{BS} is:
\begin{align}
\mathbf{h}_{\mathrm{ul}, k}&= t_{\mathrm{U}, k}\mathbf{R}_{\rm B}\mathbf{h}_{k} + \sum\nolimits_{\ell=1}^L \alpha_{\mathrm{u},\ell} t_{\mathrm{U}, k}f_{k,\ell}\mathbf{R}_{\rm B}\mathbf{g}_{\ell}\nonumber\\
&=\bar{\mathbf{h}}_{k} + \sum\nolimits_{\ell=1}^L \alpha_{\mathrm{u},\ell}\bar{f}_{k,\ell}\bar{\mathbf{g}}_{\ell},
\end{align}
where $\bar{\mathbf{h}}_{k}=t_{\mathrm{U}, k}\mathbf{R}_{\rm B}\mathbf{h}_{k}$, $\bar{f}_{k, \ell} = t_{\mathrm{U}, k}f_{k,\ell}$, and $\bar{\mathbf{g}}_{\ell} = \mathbf{R}_{\rm B}\mathbf{g}_{\ell}$ denote the effective end-to-end channels for the direct UE–BS, UE–repeater, and repeater–BS links, respectively, incorporating the corresponding transceiver hardware responses.
Next, the equivalent downlink channel for the $k$-th \gls{UE} can be expressed as
\begin{align}
&\mathbf{h}_{\mathrm{dl},k}^{\rm T} = r_{\mathrm{U},k}\mathbf{h}_{k}^{\rm T}\mathbf{T}_{\rm B} + r_{\mathrm{U}, k}\sum\nolimits_{\ell=1}^L\alpha_{\mathrm{d}, \ell}f_{k,\ell}\mathbf{g}_{\ell}^{\rm T}\mathbf{T}_{\rm B}\nonumber\\
&= \frac{r_{\mathrm{U},k}}{t_{\mathrm{U},k}}\left\{ \bar{\mathbf{h}}_{k}^{\rm T} + \left(\sum\nolimits_{\ell=1}^L\frac{\alpha_{\mathrm{d}, \ell}}{\alpha_{\mathrm{u}, \ell}}\alpha_{\mathrm{u}, \ell}\bar{f}_{k,\ell}\bar{\mathbf{g}}_{\ell}\right)^{\rm T} \right\}\mathbf{R}_{\rm B}^{-1}\mathbf{T}_{\rm B},\label{eq:ul_dl}
\end{align}
where we used the fact that $\mathbf{T}_{\rm B}$ and $\mathbf{R}_{\rm B}$ are diagonal. To capture the mismatches in the calibration coefficients, we define $e_{\mathrm{U}, k}=\frac{r_{\mathrm{U}, k}}{t_{\mathrm{U}, k}}$, $\mathbf{E}_{\mathrm{B}}=\mathbf{R}_{\rm B}^{-1}\mathbf{T }_{\mathrm{B}}$, and $e_{\mathrm{R},\ell}=\frac{\alpha_{\mathrm{d},\ell}}{\alpha_{\mathrm{u},\ell}}$.
\edit{Here, $e_{\mathrm{U},k}$, $\mathbf{E}_{\mathrm{B}}$, and $e_{\mathrm{R},\ell}$ represent the uplink-to-downlink transceiver-response ratios at the $k$-th UE, the BS antennas, and the $\ell$-th repeater, respectively. Their amplitudes and phases characterize the corresponding gain and phase mismatches between the uplink and downlink RF chains.}
Thus, after taking the transpose, we rewrite the downlink channel in~\eqref{eq:ul_dl} as
\begin{align}
  \label{eq:def_dl_channel}
\mathbf{h}_{\mathrm{dl},k} = e_{\mathrm{U},k}\mathbf{E}_{\mathrm{B}}\left(\bar{\mathbf{h}}_{k} + \sum\nolimits_{\ell=1}^L \alpha_{\mathrm{u}, \ell}e_{\mathrm{R},\ell}\bar{f}_{k,\ell}\bar{\mathbf{g}}_{\ell}\right),
\end{align}
which establishes the relation between the equivalent uplink and downlink channels for \ac{RAMIMO} systems with reciprocity imperfections.
\subsubsection{Modeling Calibration Errors} 
In practice, $e_{\mathrm{U}, k}$, $\mathbf{E}_{\mathrm{B}}$, and $e_{\mathrm{R},\ell}$ need to be calibrated and compensated~\cite{Erik_WCL}, so that the repeaters appear transparent to the \acp{UE} and the \gls{BS}, and the \gls{BS} can use reciprocity-based beamforming. 
{However, these calibration processes are prone to estimation errors due to noisy observations during the over-the-air calibration process and the cumulative impact of \ac{CSI} errors.}
We capture such errors in reciprocity calibration as \cite{Adve_TCOM, 2017_Vieira_TWC}: $e_{\mathrm{U}, k}=\hat{e}_{\mathrm{U}, k}+\tilde{e}_{\mathrm{U}, k}$, $\mathbf{E}_{\mathrm{B}}=\hat{\mathbf{E}}_{\mathrm{B}}+\tilde{\mathbf{E}}_{\mathrm{B}}$, and $e_{\mathrm{R},\ell}=\hat{e}_{\mathrm{R},\ell}+\tilde{e}_{\mathrm{R},\ell}$, where $\hat{e}_{\mathrm{U}, k}$, $\hat{\mathbf{E}}_{\mathrm{B}}$, and $\hat{e}_{\mathrm{R},\ell}$ are the estimated ``mismatch" coefficients and assumed to be \emph{known}~\cite{Adve_TCOM}.
As shown in \cite{2017_Vieira_TWC}, the calibration errors at each device, namely $\tilde{e}_{\mathrm{U}, k}$, $\tilde{\mathbf{E}}_{\mathrm{B}}$, and $\tilde{e}_{\mathrm{R},\ell}$, can be accurately modeled as zero-mean \ac{CSCG} random variables, which stem from noisy measurements during the over-the-air calibration process\footnote{\edit{When the channels between the repeater and the calibration devices, as well as the calibration coefficients of these devices, are known, the repeater calibration error follows an exact zero-mean \ac{CSCG} distribution under the least-squares estimation model \cite{Erik_WCL}. 
When these quantities are estimated with errors, the CSCG distribution is no longer exact but can be justified as an approximation at sufficiently high calibration SNR through a first-order linearization of the estimator.}}.
Note that the phase-based calibration errors considered in~\cite{Erik_WCL} represent slow temporal variations caused by temperature changes and oscillator drift. However, as mentioned above, if the calibration procedure itself is subject to noise-induced errors, the effect of calibration errors cannot be avoided even when data transmission is performed immediately after calibration.
Therefore, in this paper, we consider the errors arising from the over-the-air calibration process itself and model these variables as zero-mean \ac{CSCG} random variables with variances/covariance being $\sigma^2_{\mathrm{U}, k}$, $\sigma^2_{\mathrm{B}}\vI_{N}$, and $\sigma^2_{\mathrm{R},\ell}$, respectively. 
Also, calibration errors across \acp{UE} and repeaters are independent.
Note that the above calibration error variance at each device can be predicted based on the over-the-air calibration \ac{SNR} \cite{2017_Vieira_TWC, 2026_repeater_calibration_MMSE}.
\par

\subsubsection{Impact on Uplink Channel Estimation}
As a first step to capture the effects of calibration errors on system performance, we consider a noiseless repeater and abstract the channel estimation procedure. We consider $\bar{\mathbf{h}}_{k}=\hat{\bar{\mathbf{h}}}_{k}+\tilde{\bar{\mathbf{h}}}_{k}$, $\bar{f}_{k,\ell}=\hat{\bar{f}}_{k,\ell} + \tilde{\bar{f}}_{k,\ell}$, and $\bar{\mathbf{g}}_{\ell}=\hat{\bar{\mathbf{g}}}_{\ell}+\tilde{\bar{\mathbf{g}}}_{\ell}$, where $\hat{\mathbf{x}}$ denotes the estimated channels and $\tilde{\mathbf{x}}$ being the estimation error.
{Let $\mathcal{L}_{\mathrm{L}}\subset\{1, 2, \dots,L\}$ be the index set of repeaters that have a \ac{LoS} path 
between the \ac{BS}, and $\mathcal{L}_{\mathrm{N}}\subset\{1, 2, \dots,L\}$ be the index set otherwise, where $|\mathcal{L}_{\mathrm{L}}|=L_{\mathrm{L}}$, $|\mathcal{L}_{\mathrm{N}}|=L_{\mathrm{N}}$, $L=L_{\mathrm{L}}+L_{\mathrm{N}}$, and  $\mathcal{L}_{\mathrm{L}}\cap \mathcal{L}_{\mathrm{N}}=\emptyset$.} \footnote{Index sets $\mathcal{L}_{\mathrm{L}}$ and $\mathcal{L}_{\mathrm{N}}$ are available at the \ac{BS} because both the \ac{BS} and repeaters are installed at high and fixed positions such as rooftops of the building, where the \ac{LoS} path is essentially determined by static structures and is rarely blocked by temporarily moving objects.}
{We emphasize that the subsequent analyses are agnostic of the underlying channel conditions; only to understand the effects of repeaters with \ac{LoS} link with the \ac{BS}, we consider the mentioned set partitions.}
Then, the equivalent downlink channel in~\eqref{eq:def_dl_channel} becomes
\begin{align}
  \mathbf{h}_{\mathrm{dl}, k}&=\left(\hat{e}_{\mathrm{U}, k}+\tilde{e}_{\mathrm{U}, k}\right)\left(\hat{\mathbf{E}}_{\mathrm{B}}+\tilde{\mathbf{E}}_{\mathrm{B}}\right)\left\{\left(\hat{\bar{\mathbf{h}}}_{k}+\tilde{\bar{\mathbf{h}}}_{k}\right)\right.\nonumber\\
  &+\sum_{\ell\in \mathcal{L}_{\mathrm{L}}} \alpha_{\mathrm{u}, \ell}\left(\hat{e}_{\mathrm{R},\ell}+\tilde{e}_{\mathrm{R},\ell}\right)\left( \hat{\bar{f}}_{k,\ell} + \tilde{\bar{f}}_{k,\ell} \right)\bar{\mathbf{g}}_{\ell}\nonumber\\
  &\left.+\sum_{\ell^\prime\in \mathcal{L}_{\mathrm{N}}} \alpha_{\mathrm{u}, \ell^\prime}\left(\hat{e}_{\mathrm{R},\ell^\prime} + \tilde{e}_{\mathrm{R},\ell^\prime}\right)\left( \hat{\bar{f}}_{k,\ell^\prime} + \tilde{\bar{f}}_{k,\ell^\prime} \right)\left(\hat{\bar{\mathbf{g}}}_{\ell^\prime}+\tilde{\bar{\mathbf{g}}}_{\ell^\prime}\right)\right\}\nonumber\\
  \label{eq:dl_channel}
  &\triangleq\hat{\mathbf{h}}_{\mathrm{dl}, k}+\tilde{\mathbf{h}}_{\mathrm{dl}, k}.
\end{align}
Here, the estimated equivalent downlink channel and the error vector can respectively be expressed as
\begin{subequations}
  \label{eq:dl_effective}
\begin{align}
  \label{eq:hat_dl_effective}
  & \hat{\mathbf{h}}_{\mathrm{dl},k} = \hat{e}_{\mathrm{U},k}\hat{\mathbf{E}}_{\rm B}\hat{\mathbf{h}}_{\mathrm{ul},k},\\
  &\tilde{\mathbf{h}}_{\mathrm{dl}, k}=\tilde{e}_{\mathrm{U}, k}\hat{\mathbf{E}}_{\mathrm{B}}\hat{\mathbf{h}}_{\mathrm{ul}, k}\!+\!e_{\mathrm{U}, k}\left(\tilde{\mathbf{E}}_{\mathrm{B}}\tilde{\mathbf{h}}_{\mathrm{ul}, k}\!+\!\hat{\mathbf{E}}_{\mathrm{B}}\tilde{\mathbf{h}}_{\mathrm{ul}, k}\!+\!\tilde{\mathbf{E}}_{\mathrm{B}}\hat{\mathbf{h}}_{\mathrm{ul}, k}\right),\label{eq:tilde_dl_effective}
\end{align}
\end{subequations} 
where
\begin{subequations}
\label{eq:ul_effective}
\begin{align}
  &\hat{\mathbf{h}}_{\mathrm{ul}, k} \triangleq \hat{\bar{\mathbf{h}}}_{k} + \sum_{\ell\in\mathcal{L}_{\mathrm{L}}} \alpha_{\mathrm{u}, \ell}\hat{e}_{\mathrm{R},\ell}\hat{\bar{f}}_{k,\ell}\bar{\mathbf{g}}_{\ell} + \sum_{\ell^\prime\in \mathcal{L}_{\mathrm{N}}}\alpha_{\mathrm{u}, \ell^\prime}\hat{e}_{\mathrm{R},\ell^\prime}\hat{\bar{f}}_{k,\ell^\prime}\hat{\bar{\mathbf{g}}}_{\ell^\prime},\\
  &\tilde{\mathbf{h}}_{\mathrm{ul}, k} \triangleq \tilde{\bar{\mathbf{h}}}_{k} + \sum_{\ell\in\mathcal{L}_{\mathrm{L}}} \alpha_{\mathrm{u}, \ell}\left( e_{\mathrm{R},\ell}\tilde{f}_{k,\ell} + \tilde{e}_{\mathrm{R}, \ell}\hat{f}_{k,\ell} \right)\bar{\mathbf{g}}_{\ell} +\\
  &\! \sum_{\ell^\prime\in \mathcal{L}_{\mathrm{N}}}\!\!\alpha_{\mathrm{u}, \ell^\prime}\!\!\left\{ \tilde{e}_{\mathrm{R},\ell^\prime}\hat{\bar{f}}_{k,\ell^\prime}\hat{\bar{\mathbf{g}}}_{\ell^\prime} \!+\!e_{\mathrm{R},\ell^\prime}\!\left(\!\hat{\bar{f}}_{k,\ell^\prime}\tilde{\bar{\mathbf{g}}}_{\ell^\prime}\!+\!\tilde{\bar{f}}_{k,\ell^\prime}\hat{\bar{\mathbf{g}}}_{\ell^\prime} \!+\! \tilde{\bar{f}}_{k,\ell^\prime}\tilde{\bar{\mathbf{g}}}_{\ell^\prime}\!\right)\!\right\}.\nonumber
\end{align}
\end{subequations}
It is clear from~\eqref{eq:tilde_dl_effective} that $ \tilde{\mathbf{h}}_{\mathrm{dl}, k}$ is also affected by the estimated channels as well as the errors due to the multiplicative nature of the calibration coefficients.
Thus, a calibration error can potentially increase the variance of the error in the effective estimated downlink channel, thereby degrading the \gls{SE}, which is discussed in the following sections.
\section{Performance Analysis}
\label{sec:analysis}
Using $\hat{\mathbf{h}}_{\mathrm{dl}, k}$ in~\eqref{eq:hat_dl_effective}, the \gls{BS} transmits the precoded signal as $\mathbf{t}_{\mathrm{dl}}=\sum\nolimits_{k=1}^{K}\sqrt{\rho}\mathbf{v}_{k}s_{k},$
where $\rho$ is the total downlink transmit power and $s_{k}\sim\mathcal{CN}(0, 1)$ is the unit energy data symbol intended for the $k$-th \gls{UE}.
The precoders, \ac{MRT} and \ac{ZF}, are
\begin{align}
    \label{eq:def_BF}
    \hspace*{-1em}\mathbf{V} = \begin{cases}
        \text{MRT}:\hat{\mathbf{H}}_{\mathrm{dl}}^\ast \mathrm{diag}(\sqrt{\eta_{1}}, \dots, \sqrt{\eta_K}), & 
        \\\text{ZF}:\hat{\mathbf{H}}_{\mathrm{dl}}^\ast\left( \hat{\mathbf{H}}_{\mathrm{dl}}^{\rm T}\hat{\mathbf{H}}_{\mathrm{dl}}^\ast \right)^{-1} \mathrm{diag}(\sqrt{\eta_{1}}, \dots, \sqrt{\eta_K}). & 
    \end{cases}\hspace*{-1em}
\end{align}
Here, $\mathbf{V}=[\mathbf{v}_1,\dots,\mathbf{v}_K]\in\mathbb{C}^{N\times K}$ and $\hat{\mathbf{H}}_{\mathrm{dl}} = [\hat{\mathbf{h}}_{\mathrm{dl}, 1}, \dots, \hat{\mathbf{h}}_{\mathrm{dl}, K}]\in\mathbb{C}^{N\times K}$.
$\eta_{k}\in\bsr{0,1}$ is the power normalization and allocation variable for the $k$-th \gls{UE}.
We consider $\mathbb{E}\left[s_{k}s_{n}^{*}\right]=0, \forall k\neq n$ and $\mathbb{E}[\snorm{\mathbf{t}_{\mathrm{dl}}}]\leq \rho$.
Thus, the signal received at the $k$-th \gls{UE} can be expressed as:
\begin{align}
\label{eq:estimated_signal}
\hat{s}_{k}=\sqrt{\rho}\mathbf{h}_{\mathrm{dl}, k}^{\rm T}\mathbf{v}_{k}s_{k}+\sum\nolimits_{n\neq k}\sqrt{\rho}\mathbf{h}_{\mathrm{dl}, k}^{\rm T}\mathbf{v}_{n}s_{n}+w_{k},
\end{align}
where $w_{k}\sim\mathcal{CN}(0, \sigma_{\rm UE}^2)$ is the \gls{AWGN} at the $k$-th \gls{UE}.
\par
\subsubsection{Ergodic Capacity}
\edit{Here, the \ac{UE} is assumed to have perfect knowledge of the equivalent downlink channel $\mathbf{h}_{\mathrm{dl}, k}$, which is not practical in real systems. However, it serves as a benchmark for evaluating the performance of practical systems with imperfect \ac{CSI}.}
Based on~\eqref{eq:estimated_signal}, the ergodic capacity is obtained as
\begin{align}
  \label{eq:ergodic_cap}
  C_k &= \mathbb{E}\left[ \log_{2}\left( 1 + \frac{\rho\left| \mathbf{h}_{\mathrm{dl}, k}^{\mathrm{T}}\mathbf{v}_k \right|^2}{\sum_{n\neq k} \rho\left| \mathbf{h}_{\mathrm{dl}, k}^{\mathrm{T}}\mathbf{v}_n \right|^2 + \sigma_{\mathrm{UE}}^2} \right) \right],
\end{align}
where we assume the ergodicity of both channel coefficients and calibration errors. 
Here, the expectation with respect to the calibration coefficients reflects long-term averaging over slowly drifting hardware impairments, rather than fast variations within each codeword to evaluate the average effect of calibration errors.
It is worth noting that the calibration errors vary very slowly with time compared to the time-variations of the over-the-air channel \cite{2012_ARGOS}.
\par
\subsubsection{Side-Information Bound}
\edit{In addition to the ergodic capacity in~\eqref{eq:ergodic_cap}, we evaluate the \ac{SE} based on side-information bounds obtained with the downlink \ac{DMRS}, where the \ac{UE} can explicitly use the estimated equivalent channel $g^{\rm eff}_k \triangleq \sqrt{\rho}\mathbf{h}_{\mathrm{dl}, k}^{\rm T}\mathbf{v}_k$ for decoding.}
Using the estimated equivalent channel $\hat{g}^{\rm eff}_k$, the \ac{SI} bound \cite[Ch. 2.3]{Marzetta_Larsson_Yang_Ngo_2016}, where we treat $\hat{g}_k^{\rm eff}$ as the \ac{SI}, provides the following lower bound on ergodic capacity, which is $C_{k}^{\rm SI} = \mathbb{E}\left[ \log_2(1 + \mathrm{SINR}^{\rm SI}_k) \right],$
where
\begin{align*}
    \mathrm{SINR}_{k}^{\rm SI} = \frac{|\hat{g}_k^{\rm eff}|^2}{\mathbb{E}\left[|e_k^{\rm eff}|^2|\hat{g}_k^{\rm eff}\right] \!+\!\! \sum\nolimits_{n\neq k}\rho\mathbb{E}\left[|\mathbf{h}_{\mathrm{dl}, k}^{\rm T}\mathbf{v}_{n}|^2|\hat{g}_{k}^{\rm eff}\right] \!+\! \sigma^2_{\rm UE} },
\end{align*}
and $e_k^{\rm eff} \triangleq g_k^{\rm eff} - \hat{g}_k^{\rm eff}$.
To capture the fundamental effect of calibration errors on the \ac{SE} performance, we make a few approximations following \cite{Ueda2026CalibrationDMIMO}.
We assume that the equivalent channel $g^{\rm eff}_k$ follows a \ac{CSCG} distribution and is statistically independent to $\hat{g}_k^{\rm eff}$.
This implies $\mathbb{E} [ |e_k^{\rm eff}|^2 | \hat{g}^{\rm eff}_k ]\approx\mathbb{E}[ |e_k^{\rm eff}|^2]$.
Similarly, assuming the independence between $\mathbf{h}_{\mathrm{dl}, k}^{\rm T}\mathbf{v}_{n}$ and $\hat{g}^{\rm eff}_k$, the conditional expectation becomes $\mathbb{E}[|\mathbf{h}_{\mathrm{dl}, k}^{\rm T}\mathbf{v}_{n}|^2|\hat{g}_{k}^{\rm eff}] \approx \mathbb{E}[|\mathbf{h}_{\mathrm{dl}, k}^{\rm T}\mathbf{v}_{n}|^2]$, where this assumption is accurate in the large-antenna system \cite{2013_Hoydis_mMIMO}.
Later, we numerically evaluate the aforementioned ergodic capacity and \ac{SI} bound to capture the effect of calibration and channel estimation error on the \ac{SE}, and the analytical evaluation is left for future work.
\par
\subsubsection{Use-and-then-Forget Bound}
\edit{Here, we evaluate the \ac{SE} based on the use-and-then-forget bound, where the \ac{UE} has statistical knowledge of the equivalent channel and the variations in the channel, and calibrations are considered as interferences.}
For further quantifying the effect of calibration error on the capacity by providing a closed-form expression, we rewrite $\hat{s}_{k}$, following the principle of the use-and-then-forget bound~\cite[Ch. 3.2]{Marzetta_Larsson_Yang_Ngo_2016} as 
$\hat{s}_{k}=\sqrt{\rho}\mathbb{E}[\hat{\mathbf{h}}_{\mathrm{dl}, k}^{\rm T}\mathbf{v}_{k}]s_{k}+z_{k},$
where the effective interference-plus-\gls{AWGN} $z_{k}$ constitutes
\begin{align}
z_{k}&=\sqrt{\rho}\left(\hat{\mathbf{h}}_{\mathrm{dl}, k}^{\rm T}\mathbf{v}_{k}-\mathbb{E}\left[\hat{\mathbf{h}}_{\mathrm{dl}, k}^{\rm T}\mathbf{v}_{k}\right]\right)s_{k}\nonumber\\
&\hspace{2ex}+\sqrt{\rho}{\tilde{\mathbf{h}}_{\mathrm{dl}, k}^{\rm T}\mathbf{v}_{k}}s_{k}+\sum\nolimits_{n \neq k}\sqrt{\rho}\mathbf{h}_{\mathrm{dl}, k}^{\rm T}\mathbf{v}_{n}s_{n}+w_{k}.\nonumber
\end{align}

\begin{prop}\label{prop:Uncorrelated}
If the calibration errors $\tilde{e}_{\mathrm{R}, \ell}$, $\tilde{e}_{\mathrm{U}, k}$ and $\tilde{\mathbf{E}}_{\mathrm{B}}$ are zero-mean random variables,  $\hat{\mathbf{h}}_{\mathrm{dl}, k}$ is uncorrelated with $\tilde{\mathbf{h}}_{\mathrm{dl}, k}$;   consequently, $z_{k}$ is uncorrelated with $\mathbb{E}[\hat{\mathbf{h}}_{\mathrm{dl}, k}^{\rm T}\mathbf{v}_k]s_{k}$, where $\mathbf{v}_k$ is calculated from $\hat{\mathbf{h}}_{\mathrm{dl}, k}^{*}$.
\end{prop}
\begin{proof}
  See Appendix \ref{app:prop_1}.
\end{proof}
With this, a lower bound on the downlink \gls{SE} of the $k$-th \gls{UE} can be evaluated as $C_{k}=\log\left(1+\mathrm{SINR}_{k}\right)$, where the downlink \gls{SINR} is computed as $\mathrm{SINR}_{k}\triangleq {\abs{\sqrt{\rho} \mathbb{E}[\hat{\mathbf{h}}_{\mathrm{dl}, k}^{\rm T}\mathbf{v}_k]}^2}/{\mathbb{E}[\abs{z_{k}}^2]}$.
We can further break this down as
\begin{align}
\mathrm{SINR}_{k}=\frac{\mathrm{G}_k}{\mathrm{BI}_{k}+\mathrm{CI}_{k}+\mathrm{MI}_{k}+\sigma_{\rm UE}^2},\label{eq:SINR_k}
\end{align}
where the terms are defined as
\begin{subequations}
\begin{align}
&\mathrm{G}_k{\triangleq\rho\left|\mathbb{E}\left[\hat{\mathbf{h}}_{\mathrm{dl}, k}^{\rm T}\mathbf{v}_k\right]\right|^2},\\
&\mathrm{BI}_{k}{\triangleq \rho\mathrm{Var}\left(\hat{\mathbf{h}}_{\mathrm{dl}, k}^{\rm T}\mathbf{v}_k\right)},\\
&\mathrm{CI}_{k}\triangleq \rho\mathbb{E}\left[\left|\tilde{\mathbf{h}}_{\mathrm{dl}, k}^{\rm T}\mathbf{v}_k\right|^2\right],\\
\label{eq:def_MIk}
&\mathrm{MI}_{k}\triangleq\sum\nolimits_{n \neq k}{\rho}\mathbb{E}\left[\left|\mathbf{h}_{\mathrm{dl}, k}^{\rm T}\mathbf{v}_n\right|^2\right];
\end{align}
\end{subequations}
and they are respectively the desired signal power, the variance of the beamforming uncertainty, self-interference due to calibration imperfections, and multi-\gls{UE} interference, all at the $k$-th \gls{UE}. 
We note that the \gls{SINR} in~\eqref{eq:SINR_k} can be evaluated for any channel model.
To obtain an intuitive understanding of the effects of imperfect calibration and channel estimation on the downlink \gls{SINR}, a mathematically tractable closed-form expression of~\eqref{eq:SINR_k} is required.
This further depends on the underlying distributions of the channels.
\par
\subsubsection{Channel Statistics and Estimation Model}
\edit{To obtain closed-form expressions, we specify the channel distributions and estimation statistics used in the following analysis.
We model the direct BS-UE and UE-repeater channels as Rayleigh fading.
For the BS-repeater links, we consider deterministic \ac{LoS} channels and Rayleigh-fading NLoS channels.
The effective equivalent channels are distributed as
\begin{subequations}
\begin{align}
\bar{\mathbf{h}}_k &\sim \mathcal{CN}(\mathbf{0},\boldsymbol{\Sigma}_{\bar{\mathbf{h}}_k}),\\
\bar{f}_{k,\ell} &\sim \mathcal{CN}(0,\sigma_{f_{k,\ell}}^2),\\
\bar{\mathbf{g}}_\ell &\sim \mathcal{CN}(\mathbf{0},\boldsymbol{\Sigma}_{\bar{\mathbf{g}}_\ell}),\quad \ell\in\mathcal{L}_{\mathrm{N}},
\end{align}
\end{subequations}
where
\begin{subequations}
\begin{align}
\boldsymbol{\Sigma}_{\bar{\mathbf{h}}_k}&=\beta_{h_k}|t_{\mathrm{U},k}|^2 \mathbf{R}_{\mathrm{B}}\mathbf{R}_{\mathrm{B}}^{\mathrm H},\\
\sigma_{f_{k,\ell}}^2 &=|t_{\mathrm{U},k}|^2\beta_{f_{k,\ell}},\\
\boldsymbol{\Sigma}_{\bar{\mathbf{g}}_\ell} &=\beta_{g_\ell} \mathbf{R}_{\mathrm{B}}\mathbf{R}_{\mathrm{B}}^{\mathrm H}.
\end{align}
\end{subequations}
For the random channel components, we adopt a \ac{MMSE} channel-estimation model with orthogonal pilots and independent Gaussian observation noise.
The corresponding estimate covariance matrices and variances are given below.
\begin{subequations}
  \begin{align}
    \hat{\bar{\mathbf{h}}}_{k} &\sim\mathcal{CN}(\mathbf{0}_{N}, \mathbf{K}_{\bar{\mathbf{h}}_k})\\
    \hat{\bar{f}}_{k,\ell} &\sim \mathcal{CN}(0, \hat{\sigma}_{f_{k,\ell}}^2)\\
    \hat{\bar{\mathbf{g}}}_{\ell} &\sim\mathcal{CN}(\mathbf{0}_{N}, \mathbf{K}_{\bar{\mathbf{g}}_{\ell}}),
  \end{align}
\end{subequations}
where
\begin{subequations}
  \begin{align}
    \mathbf{K}_{\bar{\mathbf{h}}_k} &= \rho_{\rm p}\boldsymbol{\Sigma}_{\bar{\mathbf{h}}_{ k}}\left(\rho_{\rm p}\boldsymbol{\Sigma}_{\bar{\mathbf{h}}_{k}} + \sigma_{\rm BS}^2\mathbf{I}_N\right)^{-1}\boldsymbol{\Sigma}_{\bar{\mathbf{h}}_{ k}},\\
    \hat{\sigma}_{f_{k,\ell}}^2 &= {(\sigma_{f_{k,\ell}}^2)^2\rho_{\mathrm{p}}}/\left(\sigma_{f_{k,\ell}}^2{\rho_{\mathrm{p}} + \sigma_{\mathrm{BS}}^2}\right)\\
    \label{eq:def_Kg}
    \mathbf{K}_{\bar{\mathbf{g}}_{\ell}} &= \rho_{\rm p}\boldsymbol{\Sigma}_{\bar{\mathbf{g}}_{\ell}}\left(\rho_{\rm p}\boldsymbol{\Sigma}_{\bar{\mathbf{g}}_{\ell}} + \sigma_{\rm BS}^2\mathbf{I}_N\right)^{-1}\boldsymbol{\Sigma}_{\bar{\mathbf{g}}_{\ell}}.
  \end{align}
\end{subequations}
The estimation statistics follow from the adopted Gaussian observation model; their derivation is provided in Appendix~\ref{app:channel_statistics}.
}
\edit{\subsection{Spectral Efficiency With MRT Precoder}}
\label{sec:SINR_MRT}
\begin{thm}\label{thm:SINR_general}
The downlink \gls{SINR} of the $k$-th \gls{UE} assuming \ac{MRT}, with imperfectly calibrated reciprocity coefficients and imperfect \ac{CSI} can be written as 
\begin{align}
    \label{eq:SINR_general}
    \mathrm{SINR}_k = \frac{\eta_k\left| \hat{e}_{\mathrm{U}, k} \right|^4(G_k^{\rm D} + G_k^{\rm L} + G_k^{\rm N} + G_k^{\rm C})}{I_k^{\rm D} + I_k^{\rm L} + I_k^{\rm N} + \sigma_{\rm UE}^2/\rho},
\end{align}
where
\begin{subequations}
\label{eq:desire_def}
\begin{align}
    G_k^{\rm D} &= \left| \mathrm{Tr}\left\{\mathbf{K}_{\bar{\mathbf{h}}_{k}}|\hat{\mathbf{E}}_{\mathrm{B}}|^{2}\right\} \right|^2\\
    G_k^{\rm L} &= \left| \mathrm{Tr}\left\{ {\hat{\mathbf{G}}}_{k}^{\rm est}|\hat{\mathbf{E}}_{\rm B}|^2 \right\} \right|^2\\
    G_k^{\rm N} &= \left| \mathrm{Tr}\left\{ {\hat{\mathbf{K}}}_{\bar{\mathbf{g}}_{k}}^{\rm est}|\hat{\mathbf{E}}_{\rm B}|^2 \right\} \right|^2\\
    G_k^{\rm C} &= 2\mathrm{Tr}\left\{ \mathbf{K}_{\bar{\mathbf{h}}_{k}}|\hat{\mathbf{E}}_{\rm B}|^2 \right\}\mathrm{Tr}\left\{ \left( {\hat{\mathbf{K}}}_{\bar{\mathbf{g}}_{k}}^{\rm est} + {\hat{\mathbf{G}}}_{k}^{\rm est} \right)|\hat{\mathbf{E}}_{\rm B}|^2 \right\}\nonumber\\
    &\hspace{2ex}+ 2\mathrm{Tr}\left\{ {\hat{\mathbf{G}}}_{k}^{\rm est}|\hat{\mathbf{E}}_{\rm B}|^2 \right\}\mathrm{Tr}\left\{ {\hat{\mathbf{K}}}_{\bar{\mathbf{g}}_{k}}^{\rm est}|\hat{\mathbf{E}}_{\rm B}|^2 \right\}
\end{align}
\end{subequations}
represent the desired signal power and 
\begin{subequations}
\label{eq:interference_def}
\begin{align}
    I_k^{\rm D} &= \sum_{n=1}^K \delta_{nk}\mu_{nk}^{\rm D} + \sum_{n^\prime \neq k} \sigma_{\mathrm{B}}^2 \left( \delta_{n^\prime k}\xi_{n^\prime k}^{\rm D} + \delta_{kk}\dot{\xi}_{kk}^{\rm D}\right) + \dot{\delta}_{kk}\nu_{kk}^{\rm D}\\
    I_k^{\rm L} &= \sum_{n=1}^K \delta_{nk}\mu_{nk}^{\rm L} + \sum_{n^\prime \neq k} \sigma_{\mathrm{B}}^2 \left( \delta_{n^\prime k}\xi_{n^\prime k}^{\rm L} + \delta_{kk}\dot{\xi}_{kk}^{\rm L}\right) + \dot{\delta}_{kk}\nu_{kk}^{\rm L}\\
    I_k^{\rm N} &= \sum_{n=1}^K \delta_{nk}\mu_{nk}^{\mathrm{N}} + \delta_{kk}\dot{\mu}_{kk}^{\mathrm{N}} + \sum_{n^\prime \neq k} \delta_{n^\prime k}\check{\mu}_{n^\prime k}^{\mathrm{N}} \\
    &\hspace{4ex}+ \sigma_{\mathrm{B}}^2 \left( \delta_{n^\prime k}\xi_{n^\prime k}^{\mathrm{N}} + \delta_{kk}\dot{\xi}_{kk}^{\mathrm{N}} + \delta_{n^\prime k}\check{\xi}_{n^\prime k}^{\mathrm{N}} \right) + \dot{\delta}_{kk}\nu_{kk}^{\mathrm{N}}\nonumber,
\end{align}
\end{subequations}
represent interference power, respectively.
\edit{The UE calibration error variance enters through $\delta_{nk}$ and $\dot{\delta}_{kk}$, whereas the BS calibration error variance $\sigma_{\mathrm{B}}^2$ explicitly weights interference terms in the denominator.
The repeater calibration error variance is incorporated into the \ac{LoS} and NLoS auxiliary quantities through the corresponding channel moment matrices.
These auxiliary quantities are algebraic abbreviations introduced to express the closed-form results compactly and do not have a one-to-one correspondence with individual physical effects.
The numerator represents the coherent desired-signal power, while the denominator accounts for effective-channel uncertainty, multi-user interference, and noise.
The detailed auxiliary definitions are collected in
Table~\ref{tab:variable} in Appendix~\ref{app:SINR_general}.}
\end{thm}
\begin{proof}
  See Appendix \ref{app:SINR_general}.
\end{proof}
In the derived \ac{SINR} in \eqref{eq:SINR_general} and the terms defined in \eqref{eq:desire_def} and \eqref{eq:interference_def}, the effect of calibration errors and channel estimation errors can be decomposed into each channel component.
\emph{The superscripts ``$\rm D$,'' ``$\rm L$,'' ``$\rm N$,'' and ``$\rm C$'' represent the contribution of ``Direct link,'' ``\ac{LoS} repeater,'' ``NLoS repeater,'' and ``Combined \ac{LoS} and NLoS repeaters,'' respectively.} Therefore, $G_k^{\rm D}$ represents the beamforming gain due to the direct link channel, $G_k^{\rm L}$ corresponds to the gain contributed by the repeaters having \ac{LoS} link with the \ac{BS}, and so on.
\par
For the ease of notation, we define the simplified expression of the closed-form \ac{SINR} in \eqref{eq:SINR_general} as follows:
\begin{align}
    \label{eq:SINR_MRT_simplified}
    \mathrm{SINR}_k^{\mathrm{MRT}} = \bbr{{D_k^{\mathrm{MRT}}(\eta_k)}/{I_k^{\mathrm{MRT}}(\boldsymbol{\eta})}},
\end{align}
where $D_k^{\mathrm{MRT}}\in\mathbb{R}_+$ and $I_k^{\mathrm{MRT}}\in\mathbb{R}_+$ are numerator and denominator of \eqref{eq:SINR_general}, respectively.
\subsubsection{Special Case: Assuming LoS for All Repeaters}
If all repeaters have \ac{LoS} channel between the \ac{BS}, i.e., $\mathcal{L}=\mathcal{L}_{\mathrm{L}}$, the variables related to the \ac{NLoS} components become zero $\xi_{nk}^{\mathrm{N}}=\dot{\xi}_{kk}^{\mathrm{N}}=\check{\xi}_{nk}^{\mathrm{N}}=\mu_{nk}^{\mathrm{N}}=\dot{\mu}_{kk}^{\mathrm{N}}=\check{\mu}_{nk}^{\mathrm{N}}=\nu_{kk}^{\mathrm{N}}=0$.
If we further assume that there are no calibration errors at the \ac{BS} and \acp{UE}, i.e., $\sigma_{\mathrm{U},k}^2=0,e_{\mathrm{U}, k}=\hat{e}_{\mathrm{U}, k}=1, \forall k,$ and $\sigma_{\mathrm{B}}^2=0,\mathbf{E}_{\mathrm{B}}=\hat{\mathbf{E}}_{\mathrm{B}}=\vI_{N}$. This case subsumes the results in~\cite{Yiming_PIMRC}.

\subsubsection{Special Case: Without Repeaters}
If there is no repeater or no active repeater, i.e., $\alpha_{\mathrm{u},\ell}=\alpha_{\mathrm{d},\ell}=0,\forall \ell$, the closed-form expression in \eqref{eq:SINR_general} equals \cite{2018_Emil_reciprocityError}, the single-antenna \ac{UE} case.
\subsection{Spectral Efficiency With ZF Precoder}
\label{sec:SINR_ZF}
In this subsection, we provide the closed-form expression of the \ac{SE} with \ac{ZF} precoder, which is defined in \eqref{eq:def_BF}, in the large-antenna limit, i.e., \edit{$N\to\infty$.}
\begin{thm}\label{thm:SINR_ZF}
{In the large-antenna regime~(i.e., \edit{$N\to\infty$}), the downlink \gls{SINR} of the $k$-th \gls{UE} with \ac{ZF} precoding, with imperfectly calibrated reciprocity coefficients and estimated \ac{CSI} can be expressed as 
\begin{align}
    \label{eq:SINR_ZF}
    \mathrm{SINR}_k^{\mathrm{ZF}} &\approx \frac{D_k^{\mathrm{MRT}}\left(\frac{N-K}{N}\eta_k\right)}{I_k^{\mathrm{MRT}}\left(\frac{N-K}{N}\eta_k\right) - \sum_{n^\prime \neq k}\check{\delta}_{n^\prime k}\zeta_{n^\prime k}},
\end{align}
}
where
\begin{subequations}
    \begin{align}
        \check{\delta}_{nk} &= \frac{N-K}{N}\eta_{n}|\hat{e}_{\mathrm{U}, n}|^4,\\
        \zeta_{nk}^{\mathrm{D}} &= \mathrm{Tr}\left\{ |\hat{\mathbf{E}}_{\mathrm{B}}|^2 \mathbf{K}_{\bar{\mathbf{h}}_k} |\hat{\mathbf{E}}_{\mathrm{B}}|^2 \mathbf{K}_{\bar{\mathbf{h}}_n} \right\}\\
        \zeta_{nk}^{\mathrm{L}} &= \mathrm{Tr}\left\{ |\hat{\mathbf{E}}_{\mathrm{B}}|^2 \hat{\mathbf{G}}^{\rm est}_{k} |\hat{\mathbf{E}}_{\mathrm{B}}|^2 (\mathbf{K}_{\bar{\mathbf{h}}_n} + \hat{\mathbf{G}}^{\rm est}_{n}) \right\} \nonumber\\
        &+ \mathrm{Tr}\left\{ |\hat{\mathbf{E}}_{\mathrm{B}}|^2 \mathbf{K}_{\bar{\mathbf{h}}_k} |\hat{\mathbf{E}}_{\mathrm{B}}|^2 \hat{\mathbf{G}}^{\rm est}_{n} \right\}\\
        \zeta_{nk}^{\mathrm{N}} &= \mathrm{Tr}\left\{ |\hat{\mathbf{E}}_{\mathrm{B}}|^2 \hat{\mathbf{K}}^{\rm est}_{\bar{\mathbf{g}}_n} |\hat{\mathbf{E}}_{\mathrm{B}}|^2 (\mathbf{K}_{\bar{\mathbf{h}}_k} + \hat{\mathbf{K}}_{\bar{\mathbf{g}}_k}^{\rm est}) \right\} \nonumber\\
        &+ \mathrm{Tr}\left\{ |\hat{\mathbf{E}}_{\mathrm{B}}|^2 \mathbf{K}_{\bar{\mathbf{h}}_n} |\hat{\mathbf{E}}_{\mathrm{B}}|^2 \hat{\mathbf{K}}_{\bar{\mathbf{g}}_k}^{\rm est} \right\} \nonumber\\
        &+ \sum_{\ell=1}^L \mathrm{Tr}\left\{ \hat{\mathbf{K}}^{\rm est}_{\bar{\mathbf{g}}_{n,\ell}} |\hat{\mathbf{E}}_{\mathrm{B}}|^2 \right\}\mathrm{Tr}\left\{ \hat{\mathbf{K}}^{\rm est}_{\bar{\mathbf{g}}_{k,\ell}} |\hat{\mathbf{E}}_{\mathrm{B}}|^2 \right\},
    \end{align}
\end{subequations}
and $\zeta_{nk} = \zeta_{nk}^{\mathrm{D}} + \zeta_{nk}^{\mathrm{L}} + \zeta_{nk}^{\mathrm{N}}$.
\end{thm}
\begin{proof}
    See Appendix \ref{app:SINR_ZF}.
\end{proof}
From \eqref{eq:SINR_ZF}, we observe that the approximated closed-form expression of \ac{SINR} for \ac{ZF} precoder resembles that of \ac{MRT} case, implying that the following analysis and gain control design can be applied to both cases with only minor adjustments.
\subsection{Channel Hardening and Tightness of the Proposed Bound}
The proposed \ac{SINR} lower bound accounts for the deviation from the mean of the equivalent channel as an effective interference term.
Therefore, it becomes tight when the equivalent channel $\mathbf{h}_{\mathrm{ul},k}^{\mathrm{H}}\mathbf{h}_{\mathrm{ul},k}$ approaches its mean, i.e., when channel hardening occurs.
As suggested in \cite{2017_Erik_NoPilot}, the degree of channel hardening can be quantified using the metric $\frac{\mathrm{Var}\left\{ \|\mathbf{h}_k\|^2 \right\}}{\left( \mathbb{E}\left[ \|\mathbf{h}_k\|^2 \right] \right)^2} = \left\{\frac{ \mathbb{E}\left[ \|\mathbf{h}_k\|^4 \right]}{\left( \mathbb{E}\left[ \|\mathbf{h}_k\|^2 \right] \right)^2} - 1\right\}$.
In case of the \ac{LoS} repeaters $\ell\in\mathcal{L}_{\mathrm{L}}$, the above channel hardening metric can be written as
\begin{align*}
    &\frac{\displaystyle \frac{\beta_{h_k}^2}{N} \!+\!\!\!\! \sum_{\ell,m\in\mathcal{L}_{\mathrm{L}}}\!\! |\alpha_{\mathrm{u}, \ell}|^2\sigma_{f_{k,\ell}}^2\!\left\{\! \frac{2}{N}\beta_{h_k}\beta_{g_{\ell}} \!+\! \frac{|\alpha_{\mathrm{u}, m}|^2}{N^2}\sigma_{f_{k,m}}^2|\mathbf{g}_\ell^{\mathrm{H}}\mathbf{g}_m|^2 \!\right\}
    }{\displaystyle \beta_{h_k}^2 + \sum_{\ell,m\in\mathcal{L}_{\mathrm{L}}} 2|\alpha_{\mathrm{u}, \ell}|^2\sigma_{f_{k,\ell}}^2 (\beta_{h_k}\beta_{g_{\ell}} + |\alpha_{\mathrm{u}, m}|^2\sigma_{f_{k,m}}^2\beta_{g_\ell}\beta_{g_m}) }.
\end{align*}
Here, the numerator and denominator of the first term can be calculated similarly as in Appendix \ref{app:SINR_general}.
We model the channel between the BS and the $\ell$-th repeater as $\mathbf{g}_{\ell} = \sqrt{\beta_{g_{\ell}}}\mathbf{a}(\theta_\ell)$, where $\mathbf{a}(\theta_\ell)$ denotes the array response vector toward BS-repeater angle $\theta_{\ell}$.
Assuming $\theta_\ell \neq \theta_{\ell^\prime},\forall (\ell, \ell^\prime)\in\mathcal{L}$, we obtain ${{\mathrm{Var}\left\{ \|\mathbf{h}_k\|^2 \right\}}/{\left\{ \mathbb{E}\left[ \|\mathbf{h}_k\|^2 \right] \right\}^2}}\rightarrow 0, \quad N,L\rightarrow \infty.$
\edit{It is worth noting that since the orthogonality of the \ac{LoS} channels between the \ac{BS} and repeaters holds in the large-antenna limit, the convergence speed of the channel hardening metric is expected to be slower than that of the conventional massive \ac{MIMO} system without repeaters.}
\par
Next, in the case of the \ac{NLoS} repeaters with $N,L\rightarrow \infty$, the channel hardening metric can be written as
\begin{align}
    &\frac{\displaystyle \sum\nolimits_{\ell^\prime\in\mathcal{L}_{\mathrm{N}}} |\alpha_{\mathrm{u},\ell^\prime}|^4\sigma_{f_{k,\ell^\prime}}^4\beta_{g_{\ell^\prime}}^2}{\displaystyle\beta_{h_k}^2 + \sum\nolimits_{\ell,m\in\mathcal{L}_{\mathrm{N}}}\!\!\! |\alpha_{\mathrm{u},\ell}|^2\sigma_{f_{k,\ell}}^2\beta_{g_\ell} (2\beta_{h_k}+ |\alpha_{\mathrm{u},m}|^2\sigma_{f_{k,m}}^2 \beta_{g_{m}}) }.\nonumber
\end{align}
Consequently, the channels with \ac{NLoS} repeaters do not harden.
Note that for the \ac{NLoS} repeater case, by setting the repeater gain to $\alpha_{\mathrm{u},\ell} = 1,\forall \ell$, the resulting model reduces to the keyhole channel model in \cite[Ch.~7.3]{Marzetta_Larsson_Yang_Ngo_2016}.
In contrast to the \ac{NLoS} case, when repeaters are deployed only along \ac{LoS} paths from the \ac{BS}, the effective channels exhibit channel hardening, which implies that the proposed \ac{SINR} bound becomes tighter with an increasing number of BS antennas.
However, in the presence of \ac{NLoS} repeaters, the effective channels do not harden, and the bound is consequently expected to be looser than in the \ac{LoS}-repeater case.

\section{Repeater Gain Control}
In this section, we propose a repeater gain control method based on a closed-form \ac{SINR} expression for the \ac{ZF} precoder provided in Section \ref{sec:SINR_ZF}.
It is worth noting that the proposed gain control can be applied to both of the \ac{MRT} and \ac{ZF} cases by considering an additional term, $\sum_{n^\prime \neq k}\check{\delta}_{n^\prime k}\zeta_{n^\prime k}$.
Throughout this section, we assume that the estimates of reciprocity coefficients are set to 1, i.e., $\hat{e}_{\mathrm{U}, k} = \hat{e}_{\mathrm{R}, \ell} = \hat{e}_{\mathrm{B}, n} = 1, \forall k, \ell, n$, these values correspond to the mean of the reciprocity coefficients.
For simplicity, we further assume $t_{\mathrm{U},k}=1,\forall k$, and $\mathbf{R}_{\rm B}=\mathbf{I}_N$, which leads to $r_{\mathrm{U},k}=e_{\mathrm{U},k}$ and $\mathbf{E}_{\rm B}=\mathbf{T}_{\rm B}$.
\par
\edit{Let $\mathbf{p}=[p_1,\dots,p_L]^{\mathrm{T}}$, where $p_\ell=\alpha_\ell^2$ and $\alpha_\ell\geq0$ is the nominal amplification gain designed to be common to the uplink and downlink.
Ideally, the effective gains satisfy $|\alpha_{\mathrm{u},\ell}|=|\alpha_{\mathrm{d},\ell}|=\alpha_{\ell}, \forall \ell$.
In practice, hardware-induced amplitude and phase mismatches between the actual gains are addressed through reciprocity calibration using $e_{\mathrm{R},\ell}=\alpha_{\mathrm{d},\ell}/\alpha_{\mathrm{u},\ell}$.}
Based on these definitions, the numerator of the closed-form \ac{SINR} in \eqref{eq:SINR_general} can be rewritten as
\begin{subequations}
\begin{align}
  &D_k(\mathrm{p}) = D_{\mathrm{L}, k}(\mathbf{p}) + D_{\mathrm{N}, k}(\mathbf{p}) + \left| \mathrm{Tr}\left\{\mathbf{K}_{\bar{\mathbf{h}}_{k}}\right\} \right|^2,\\
  &D_{\mathrm{L}, k}(\mathbf{p}_{\mathrm{L}}) = 2\mathrm{Tr}\left( \mathbf{K}_{\bar{\mathbf{h}}_{k}} \right)\mathbf{1}_{L_{\mathrm{L}}}^{\mathrm{T}}\mathbf{D}_{\ell}\left( \hat{\mathbf{G}}^{\rm est}_{k,\ell} \right) \mathbf{p}_{\mathrm{L}}\nonumber\\
  &\hspace{5ex}+ \mathbf{p}_{\mathrm{L}}^{\mathrm{T}}\mathbf{D}_{\ell}\left( \hat{\mathbf{G}}^{\rm est}_{k,\ell} \right)\mathbf{1}_{L_{\mathrm{L}}}\mathbf{1}_{L_{\mathrm{L}}}^{\mathrm{T}}\mathbf{D}_{\ell}\left( \hat{\mathbf{G}}^{\rm est}_{k,\ell} \right)\mathbf{p}_{\mathrm{L}},\\
  &D_{\mathrm{N}, k}(\mathbf{p}_{\mathrm{N}}) = 2\mathrm{Tr}\left( \mathbf{K}_{\bar{\mathbf{h}}_{k}} \right)\mathbf{1}_{L_{\mathrm{N}}}^{\mathrm{T}}\mathbf{D}_{\ell}\left( \hat{\mathbf{K}}^{\rm est}_{\bar{\mathbf{g}}_{k,\ell}} \right) \mathbf{p}_{\mathrm{N}} \nonumber\\
  &\hspace{5ex}+ \mathbf{p}_{\mathrm{N}}^{\mathrm{T}}\mathbf{D}_{\ell}\left( \hat{\mathbf{K}}_{\bar{\mathbf{g}}_{k,\ell}} \right)\mathbf{1}_{L_{\mathrm{N}}}\mathbf{1}_{L_{\mathrm{N}}}^{\mathrm{T}}\mathbf{D}_{\ell}\left( \hat{\mathbf{K}}_{\bar{\mathbf{g}}_{k,\ell}} \right)\mathbf{p}_{\mathrm{N}},
\end{align}
\end{subequations}
where $\mathbf{p}_{\mathrm{L}} = [p_{L_1}, \dots,p_{L_{L_{\mathrm{L}}}}]^{\mathrm{T}}\in\mathbb{R}_+^{L_{\mathrm{L}}\times 1}, \mathcal{L}_{\mathrm{L}}=\{L_1,\dots,L_{L_{\mathrm{L}}}\}$ and $\mathbf{p}_{\mathrm{N}} = [p_{N_1}, \dots,p_{N_{L_{\mathrm{N}}}}]^{\mathrm{T}}\in\mathbb{R}_+^{L_{\mathrm{N}}\times 1},\mathcal{L}_{\mathrm{N}}=\{N_1,\dots,N_{L_{\mathrm{N}}}\}$.
By factorizing \eqref{eq:SINR_general} with respect to $\mathbf{p}$ using the above equation, we can rewrite the \ac{SINR} as follows:
\begin{align}
  \label{eq:SINR_factorize_p}
  &\mathrm{SINR}_k(\mathbf{p})= \\
  &\frac{D_k(\mathbf{p})}{\mathbf{p}_{\mathrm{N}}^{\mathrm{T}}\left\{ \boldsymbol{\Gamma}_{\mathrm{d}, k} + \bar{\boldsymbol{\Gamma}}_{\mathrm{N}, k} \right\}\mathbf{p}_{\mathrm{N}} + \mathbf{p}_{\mathrm{L}}^{\mathrm{T}}\bar{\boldsymbol{\Gamma}}_{\mathrm{L},k} \mathbf{p}_{\mathrm{L}} + \boldsymbol{\gamma}_{\mathrm{L}}^{\mathrm{T}}\mathbf{p}_{\mathrm{L}} + \boldsymbol{\gamma}_{\mathrm{N}}^{\mathrm{T}}\mathbf{p}_{\mathrm{N}} + \gamma_{k}}\nonumber,
\end{align}
where the variables in this equation are defined in Table \ref{tab:opt_variable}.
\begin{table*}[t]
\caption{Auxiliary variables in the SINR Expression for optimization}
\footnotesize
\label{tab:opt_variable}
    \begin{tabular}{c}
    \toprule
    \begin{minipage}[c]{\hsize}
    \footnotesize
    \begin{equation*}
      \begin{aligned}
          &\boldsymbol{\Gamma}_{\mathrm{d}, k} = \sum\nolimits_{n=1}^K\sum\nolimits_{n^\prime \neq k} 2\sigma_{\mathrm{U}, k}^2\left\{ \mathbf{D}_{\ell}\left( \hat{\mathbf{K}}_{\bar{\mathbf{g}}_{k,\ell}} \right) \right\}^2 + (1+\sigma_{\mathrm{U},k}^2)\left[ \mathbf{D}_{\ell}( \hat{\mathbf{K}}^{\rm err}_{\bar{\mathbf{g}}_{k,\ell}} )\mathbf{D}_{\ell}( \hat{\mathbf{K}}_{\bar{\mathbf{g}}_{n^\prime,\ell}} )+ \mathbf{D}_{\ell}\left( \hat{\mathbf{K}}_{\bar{\mathbf{g}}_{n^\prime,\ell}} \hat{\mathbf{K}}^{\rm err}_{\bar{\mathbf{g}}_{k,\ell}} \right) + \mathbf{D}_{\ell}\left( \hat{\mathbf{K}}_{\bar{\mathbf{g}}_{k,\ell}}\bar{\hat{\boldsymbol{\Sigma}}}_{\bar{\mathbf{g}}_{k, \ell}} \right)\right.\\
          &\left.\hspace{10ex}+\mathbf{D}_{\ell}\left( \bar{\mathbf{K}}^{\rm sum}_{\bar{\mathbf{g}}_{k,\ell}} \right)\mathbf{D}_{\ell}\left( \hat{\mathbf{K}}_{\bar{\mathbf{g}}_{n,\ell}} \right) + \sigma_{\mathrm{B}}^2\left\{ \mathbf{D}_{\ell}\left( \hat{\mathbf{K}}_{\bar{\mathbf{g}}_{n^\prime, \ell}} \odot (\hat{\mathbf{K}}^{\rm err}_{\bar{\mathbf{g}}_{k,\ell}})^{\mathrm{T}} \right) + \mathbf{D}_{\ell}\left( \hat{\mathbf{K}}_{\bar{\mathbf{g}}_{k, \ell}} \odot \bar{\hat{\boldsymbol{\Sigma}}}_{\bar{\mathbf{g}}_{k,\ell}}^{\mathrm{T}} \right) + \mathbf{D}_{\ell}\left( \hat{\mathbf{K}}_{\bar{\mathbf{g}}_{n, \ell}} \odot \left( \bar{\mathbf{K}}^{\rm sum}_{\bar{\mathbf{g}}_{k, \ell}} + \hat{\mathbf{K}}^{\rm err}_{\bar{\mathbf{g}}_{k, \ell}} \right)^{\mathrm{H}} \right) \right\} \right]\\
          &\bar{\boldsymbol{\Gamma}}_{\mathrm{L}, k} = \sum\nolimits_{n=1}^{K}\sum\nolimits_{n^\prime\neq k}  (1+\sigma_{\mathrm{U}, k}^2)\left[ \mathbf{T}_{\ell, m}(\bar{\mathbf{G}}^{\rm sum}_{k,\ell}\hat{\mathbf{G}}_{n,m}) + \sigma_{\mathrm{B}}^2\left\{ \mathbf{T}_{\ell, m}\left( \hat{\mathbf{G}}_{n,\ell}\odot (\bar{\mathbf{G}}^{\rm sum}_{k, m})^{\mathrm{T}} \right) + \mathbf{T}_{\ell,m}\left( \hat{\mathbf{G}}_{k,\ell}\odot \hat{\mathbf{G}}_{k,m}^{\mathrm{H}}\!\right)\!\right\}\! \right]\nonumber\\
          &\hspace{10ex}+ \sigma_{\mathrm{U},k}^2\mathbf{D}_{\ell}( \hat{\mathbf{G}}_{k,\ell} )\mathbf{1}_{L_{\rm L}}\mathbf{1}_{L_{\rm L}}^{\mathrm{T}}\mathbf{D}_{\ell}( \hat{\mathbf{G}}_{k,\ell} ) - \mathbf{T}_{\ell, m}(\hat{\mathbf{G}}_{k,\ell}\hat{\mathbf{G}}_{n^\prime,m}), \nonumber\\
          &\bar{\boldsymbol{\Gamma}}_{\mathrm{N}, k} = \sum\nolimits_{n=1}^K\sum\nolimits_{n^\prime \neq k} (1+\sigma_{\mathrm{U}, k}^2)\left[ \sigma_{\mathrm{B}}^2\left\{ \mathbf{T}_{\ell,m}(\hat{\mathbf{K}}_{\bar{\mathbf{g}}_{n,\ell}} \odot (\bar{\boldsymbol{\Sigma}}^{\rm sum}_{\bar{\mathbf{g}}_{k,m}})^{\rm T}) + \mathbf{T}_{\ell, m}\left( \hat{\mathbf{K}}_{\bar{\mathbf{g}}_{k,\ell}} \odot \hat{\mathbf{K}}_{\bar{\mathbf{g}}_{k,m}}^{\mathrm{H}} \right) \right\} + \mathbf{T}_{\ell, m}\left( \hat{\mathbf{K}}_{\bar{\mathbf{g}}_{n,\ell}}\bar{\boldsymbol{\Sigma}}^{\rm sum}_{\bar{\mathbf{g}}_{k,m}} \right) \right] \nonumber\\
          &\hspace{10ex}+ \sigma_{\mathrm{U}, k}^2\mathbf{D}_{\ell}\left( \hat{\mathbf{K}}_{\bar{\mathbf{g}}_{k,\ell}} \right)\mathbf{1}_{L_N}\mathbf{1}_{L_N}^{\mathrm{T}}\mathbf{D}_{\ell}\left( \hat{\mathbf{K}}_{\bar{\mathbf{g}}_{k,\ell}} \right) - \mathbf{T}_{\ell, m}\left( \hat{\mathbf{K}}_{\bar{\mathbf{g}}_{n^\prime,\ell}}\hat{\mathbf{K}}_{\bar{\mathbf{g}}_{k,m}} \right) \!-\! \mathbf{D}_{\ell}( \hat{\mathbf{K}}_{\bar{\mathbf{g}}_{n^\prime,\ell}} )\mathbf{1}_{L_N}\mathbf{1}_{L_N}^{\mathrm{T}}\mathbf{D}_{\ell}( \hat{\mathbf{K}}_{\bar{\mathbf{g}}_{k,\ell}})\nonumber\\
          &\boldsymbol{\gamma}_{\mathrm{L}, k} = \left[ \sum\nolimits_{n=1}^K (1+\sigma_{\mathrm{U}, k}^2)\left\{ \mathbf{D}_{\ell}(\boldsymbol{\Sigma}_{\bar{\mathbf{h}}_k}\hat{\mathbf{G}}_{n,\ell}) + \mathbf{D}_{\ell}(\bar{\mathbf{G}}^{\rm sum}_{k,\ell}\boldsymbol{\Sigma}_{\bar{\mathbf{h}}_n})\right.\right. + \sigma_{\mathrm{B}}^2\left\{ \mathbf{D}_{\ell}\left( \mathbf{K}_{\bar{\mathbf{h}}_n}\odot\bar{\mathbf{G}}^{\rm sum}_{k,\ell} \right) + \mathbf{D}_{\ell}\left( \hat{\mathbf{G}}_{n,\ell}\odot \boldsymbol{\Sigma}_{\bar{\mathbf{h}}_{k}}^{\mathrm{T}} \right) \right.\nonumber\\
          &\left.\left.\left.\hspace{10ex}+ 2\mathbf{D}_{\ell}\left( \mathbf{K}_{\bar{\mathbf{h}}_k}\odot \hat{\mathbf{G}}_{k,\ell}^{\rm H} \right) \right\} \right\} + 2\sigma_{\mathrm{U}, k}^2\mathrm{Tr}\left\{\mathbf{K}_{\bar{\mathbf{h}}_k}\right\} \mathbf{D}_{\ell}\left( \hat{\mathbf{G}}_{k,\ell} \right) - \sum\nolimits_{n^\prime \neq k} \mathbf{D}_{\ell}(\hat{\mathbf{G}}_{k,\ell}\mathbf{K}_{\bar{\mathbf{h}}_{n^\prime}}) - \mathbf{D}_{\ell}(\mathbf{K}_{\bar{\mathbf{h}}_{k}}\hat{\mathbf{G}}_{n^\prime,\ell}) \right]\mathbf{1}_{L_{\mathrm{L}}},\\
          &\boldsymbol{\gamma}_{\mathrm{N}, k} = \left[ \sum\nolimits_{n=1}^K(1+\sigma_{\mathrm{U},k}^2)\left\{ \mathbf{D}_{\ell}\left( \mathbf{K}_{\bar{\mathbf{h}}_n}\bar{\boldsymbol{\Sigma}}^{\rm sum}_{\bar{\mathbf{g}}_{k,\ell}} \right) \right. + \sigma_{\mathrm{B}}^2\left\{ \mathbf{D}_{\ell}(\mathbf{K}_{\bar{\mathbf{h}}_n} \odot (\bar{\boldsymbol{\Sigma}}^{\rm sum}_{\bar{\mathbf{g}}_{k,\ell}})^{\rm T}) + \mathbf{D}_{\ell}(\hat{\mathbf{K}}_{\bar{\mathbf{g}}_{n,\ell}}\odot  \boldsymbol{\Sigma}_{\bar{\mathbf{h}}_{k}}^{\rm T}) \right\} \right\}\nonumber\\
          &\left.\hspace{10ex}+ 2\sigma_{\mathrm{U},k}^2\mathrm{Tr}\left\{ \mathbf{K}_{\bar{\mathbf{h}}_{k}} \right\}\mathbf{D}_{\ell}\left( \hat{\mathbf{K}}_{\bar{\mathbf{g}}_{k,\ell}} \right) + \mathbf{D}_{\ell}\left( \hat{\mathbf{K}}_{\bar{\mathbf{g}}_{n,\ell}}  \boldsymbol{\Sigma}_{\bar{\mathbf{h}}_k} \right) -\sum\nolimits_{n^\prime \neq k} \mathbf{D}_{\ell}\left( \mathbf{K}_{\bar{\mathbf{h}}_k}\hat{\mathbf{K}}_{\bar{\mathbf{g}}_{n^\prime,\ell}} \right) - \mathbf{D}_{\ell}\left( \hat{\mathbf{K}}_{\bar{\mathbf{g}}_{k,\ell}}\mathbf{K}_{\bar{\mathbf{h}}_{n^\prime}} \right) \right]\mathbf{1}_{L_{\mathrm{N}}},\\
          &\gamma_k = \sum\nolimits_{n=1}^K (1 + \sigma_{\mathrm{U}, k}^2)\left( \mu_{nk}^{\mathrm{D}} + \sigma_{\mathrm{B}}^2\xi_{nk}^{\mathrm{D}} + \sigma_{\mathrm{B}}^2\dot{\xi}_{kk}^{\mathrm{D}} \right) + \sigma_{\mathrm{U},k}^2\nu_{kk}^{\mathrm{D}} - \sum\nolimits_{n^\prime \neq k}\zeta_{n^\prime k}^{\mathrm{D}}+ \sigma_{\mathrm{BS}}^2.
      \end{aligned}
      \vspace{.5ex}
    \end{equation*}
    \end{minipage}\\
    \bottomrule
    \end{tabular}
\end{table*}
In Table \ref{tab:opt_variable}, $\mathbf{T}_{\ell,m}(\cdot)$, $\mathbf{D}_{\ell}(\cdot), \ell,m\in\{1,\dots,L\}$ are defined as
\begin{align}
  &\mathbf{T}_{\ell, m}(\mathbf{A}_\ell\mathbf{B}_{m}) = \begin{bmatrix}
    \mathrm{Tr}\left\{ \mathbf{A}_1\mathbf{B}_1 \right\} & \cdots & \mathrm{Tr}\left\{ \mathbf{A}_1\mathbf{B}_{L} \right\}\\
    \vdots & \ddots & \vdots\\
    \mathrm{Tr}\left\{ \mathbf{A}_{L}\mathbf{B}_1 \right\} & \cdots & \mathrm{Tr}\left\{ \mathbf{A}_{L}\mathbf{B}_{L} \right\}
  \end{bmatrix}\\
  &\mathbf{D}_{\ell}(\mathbf{A}_{\ell} \mathbf{B}_\ell) = \mathrm{diag}\left( \mathrm{Tr}\left\{ \mathbf{A}_1\mathbf{B}_1\right\}, \dots, \mathrm{Tr}\left\{ \mathbf{A}_{L}\mathbf{B}_{L} \right\} \right).
\end{align}
Based on the above \ac{SINR} expression, the optimization problem for repeater gain control can be formulated as
\begin{subequations}
  \label{eq:opt_original}
\begin{align}
  \label{eq:opt_original_obj}
  \underset{\mathbf{p}\in \mathbb{R}_{+}^{L}}{\mathrm{maximize}}\quad &\sum_{k=1}^K \log_{2}\left( 1 + \mathrm{SINR}_k(\mathbf{p}) \right)\\
  \label{eq:opt_original_maxgain}
  \mathrm{subject~to}\quad & 0 \le p_{\ell} \le A_{\mathrm{max}},~\forall \ell\\
  \label{eq:opt_original_maxpow}
  & 0\le p_{\ell} \le \frac{P_{\mathrm{R}}}{\rho_{\mathrm{DL}}\beta_{g_{\ell}}},~\forall \ell,
\end{align}
\end{subequations}
where $A_{\mathrm{max}}$ denotes the maximum amplification gain of the repeater.
In the above optimization problem, only the maximum amplification gain and transmit power of the repeaters are considered, while the mutual interaction among repeaters is ignored, which may lead to system instability \cite{2025_Jianan_repeater}.
Therefore, repeater gain control that accounts for the system stability condition is required.
The stability condition of the repeater gain can be obtained as \cite{2025_Jianan_repeater} $\alpha_\ell\sum_{\ell^\prime=1}^L|h_{\ell,\ell^\prime}^{\mathrm{R}}|\le \theta, \forall \ell,$
where $\theta\in(0,1]$ and $h_{\ell, \ell^\prime}^{\mathrm{R}}\in \mathbb{C}$ are a predetermined parameter that guarantees that the repeaters operate within the stability region, and the channel coefficient between the $\ell$-th and $\ell^\prime$-th repeaters.
However, the above system stability condition is derived based on the instantaneous channel magnitude between the $\ell$-th and $\ell^\prime$-th repeaters and may impose much overhead on the system for channel estimation and feedback as the number of repeaters increases.
A stability condition that only depends on the long-term statistics, such as large-scale fading coefficients, is required for practical system design.
\par
First, the channel between the $\ell$-th and $\ell^\prime$-th repeater is modeled as
\begin{align}
  h_{\ell, \ell^\prime}^{\mathrm{R}} = \begin{cases}
  \sqrt{\beta^{\mathrm{R}}_{\ell, \ell^\prime}}e^{-j\tau_{\ell,\ell^\prime}} & \text{if } (\ell, \ell^\prime) \text{ is LoS},\\
  \sqrt{\beta_{\ell, \ell^\prime}^{\mathrm{R}}}g_{\ell, \ell^\prime}^{\mathrm{R}} & \text{if } (\ell, \ell^\prime) \text{ is NLoS},
  \end{cases}
\end{align}
where $g_{\ell, \ell^\prime}^{\mathrm{R}}\sim \mathcal{CN}(0, 1)$ and $\tau_{\ell, \ell^\prime}$ is propagation delay.
Note that we can use the information of \ac{LoS} and \ac{NLoS} between repeaters because all repeaters are static and placed at high positions.
If an \ac{LoS} path exists between the $\ell$-th and $\ell^\prime$-th repeaters, the amplitude of the channel can be expressed as $|h_{\ell, \ell^\prime}^{\mathrm{R}}|=\sqrt{\beta^{\mathrm{R}}_{\ell, \ell^\prime}}$, and otherwise it follows a Rayleigh distribution.
Therefore, we set the amplitude of the \ac{NLoS} channel coefficient based on the $ q$-th percentile of the \ac{CDF} of the Rayleigh distribution. Thus, we model the amplitude of the channel between the $\ell$-th and $\ell^\prime$-th repeater as follows:
\begin{align}
  A_{\ell, \ell^\prime} = |h_{\ell,\ell^\prime}^{\mathrm{R}}| = \begin{cases}
    \sqrt{\beta_{\ell, \ell^\prime}^{\mathrm{R}}} & \text{if } (\ell, \ell^\prime) \text{ is LoS},\\
    F^{-1}(q)\sqrt{\beta_{\ell, \ell^\prime}^{\mathrm{R}}} & \text{if } (\ell, \ell^\prime) \text{ is NLoS},
  \end{cases}
\end{align}
where $F^{-1}(q)=\sqrt{-\ln(1-q)}$ is the inverse \ac{CDF} of the Rayleigh distribution, which returns the $q$-th percentile value.
\edit{By defining the event that the amplitude of the inter-repeater channel between the $\ell$-th and $\ell^\prime$-th repeaters is greater than $A_{\ell, \ell^\prime}$ as $E_{\ell, \ell^\prime} = \{|h_{\ell, \ell^\prime}| > A_{\ell, \ell^\prime}(q)\}$, the probability that all inter-repeater channels 
are less than $A_{\ell, \ell^\prime}$ can be expressed as
\begin{align}
  &\mathrm{Pr}(|h_{\ell, \ell^\prime}| \le A_{\ell, \ell^\prime}(q), \forall (\ell, \ell^\prime)\in \mathcal{E}_{\rm N})\nonumber\\
  &= 1 - \mathrm{Pr}\left( \bigcup_{(\ell, \ell^\prime)\in \mathcal{E}_{\rm N}} E_{\ell, \ell^\prime} \right),
\end{align}
where $\mathcal{N}_{\ell}$ and $\mathcal{E}_{\mathrm{N}} = \{(\ell, \ell^\prime): \ell< \ell^\prime, \ell^\prime \in \mathcal{N}_{\ell}\}$ denotes the set of repeaters those channel gain with the $\ell$-th repeater is \ac{NLoS} and the set of all inter-repeater channel pairs.
The union bound gives an upper bound on the probability as:
\begin{align}
  \mathrm{Pr}\left( \bigcup_{(\ell, \ell^\prime)\in \mathcal{E}_{\rm N}} E_{\ell, \ell^\prime} \right) \le \sum_{(\ell, \ell^\prime)\in \mathcal{E}_{\rm N}} \mathrm{Pr}(E_{\ell, \ell^\prime}) = J (1-q),
\end{align}
where $J = |\mathcal{E}_{\rm N}|$ is the number of \ac{NLoS} inter-repeater channel pairs.
Using this bound, we can express the lower bound on the probability as:
\begin{align}
  \mathrm{Pr}(|h_{\ell, \ell^\prime}| \le A_{\ell, \ell^\prime}(q), \forall (\ell, \ell^\prime)\in \mathcal{E}_{\rm N}) \ge 1 - J (1-q).
\end{align}
Thus, if we set the required stability probability as $P_{\rm stab}$, we can choose $q$ such that:
\begin{align}
  q \ge 1 - \frac{1-P_{\rm stab}}{J}.
\end{align}
By selecting $q$ according to this inequality, we can ensure that the overall stability probability of the system meets the desired target $P_{\rm stab}$.
}
Then, we reformulate the optimization problem as follows:
\begin{subequations}
\begin{align}
  \underset{\mathbf{p}\in \mathbb{R}_{+}^{L}}{\mathrm{maximize}}\quad &\sum_{k=1}^K \log_{2}\left( 1 + \mathrm{SINR}_k(\mathbf{p}) \right)\\
  \label{eq:stability_constraint_original}
  \mathrm{subject~to}\quad & p_{\ell}\le \left( \frac{\theta}{\sum_{\ell^\prime=1}^L A_{\ell, \ell^\prime}} \right)^2, \forall \ell\\
  &\eqref{eq:opt_original_maxgain} \text{ and }\eqref{eq:opt_original_maxpow}.
\end{align}
\end{subequations}
From \eqref{eq:SINR_factorize_p}, it is obvious that $\bar{\boldsymbol{\Gamma}}_{\mathrm{L}, k}$ and $\bar{\boldsymbol{\Gamma}}_{\mathrm{N}, k}$ are not positive semi-definite.
Let the symmetric part of $\bar{\boldsymbol{\Gamma}}_{Z,k}$ be $\boldsymbol{\Gamma}_{Z,k} = \frac{\bar{\boldsymbol{\Gamma}}_{Z,k} + \bar{\boldsymbol{\Gamma}}_{Z,k}^{\mathrm{T}}}{2}.$
Here, quadratic term in \eqref{eq:SINR_factorize_p} depends only on the symmetric part of a matrix, since the contribution of the skew-symmetric component becomes zero, i.e., $\mathbf{p}_Z^{\mathrm{T}}\bar{\boldsymbol{\Gamma}}_{Z,k}\mathbf{p}_Z=\mathbf{p}_Z^{\mathrm{T}}\boldsymbol{\Gamma}_{Z,k}\mathbf{p}_Z$.
We can decompose the symmetric matrix $\boldsymbol{\Gamma}_{Z, k}, Z\in\{\mathrm{L}, \mathrm{N}\}$ into the sum of two symmetric components corresponding to its positive and negative eigenvalues, respectively.
Specifically, 
\begin{align}
  \label{eq:decompose_gamma}
  \boldsymbol{\Gamma}_{Z, k} = \boldsymbol{\Gamma}_{Z, k}^{(+)} - \boldsymbol{\Gamma}_{Z, k}^{(-)},
\end{align}
where both {$\boldsymbol{\Gamma}_{Z, k}^{(+)} \succeq 0$ and $\boldsymbol{\Gamma}_{Z, k}^{(-)} \succ 0$} are constructed from the eigenvectors associated with the non-negative and negative eigenvalues of $\boldsymbol{\Gamma}_{Z, k}$, respectively.
Based on \eqref{eq:decompose_gamma}, the quadratic form in
\eqref{eq:SINR_factorize_p} can be rewritten as
\begin{align}
  \label{eq:SINR_denominator}
  \mathbf{p}^{\mathrm{T}} \boldsymbol{\Gamma}_{Z, k} \mathbf{p} = \mathbf{p}^{\mathrm{T}} \boldsymbol{\Gamma}_{Z, k}^{(+)} \mathbf{p} - \mathbf{p}^{\mathrm{T}}\boldsymbol{\Gamma}_{Z, k}^{(-)}\mathbf{p}.
\end{align}
The above function can be regarded as a \ac{DC} function.
Therefore, the \ac{DC} function can be transformed into a convex function via \ac{CCCP} \cite{2001_CCCPoriginal}.
{Specifically, \ac{CCCP} iteratively constructs a convex surrogate by linearizing the concave part around the current optimization variable $\mathbf{p}^{(t)}$, and solves the resulting convex problem to update $\mathbf{p}^{(t+1)}$.
Therefore, at the $t$-th iteration, the \ac{DC} function is approximated as}
\begin{align}
  \label{eq:CCCP}
    &f_{k}^{Z}(\mathbf{p}) \approx 2 ( \mathbf{p}^{(t)} )^{\mathrm{T}}\boldsymbol{\Gamma}_{Z,k}^{(-)}(\mathbf{p} - \mathbf{p}^{(t)}) + f_{k}^{Z}(\mathbf{p}^{(t)}),
\end{align}
where $f_{k}^{Z}(\mathbf{p}) = \mathbf{p}^{\mathrm{T}}\boldsymbol{\Gamma}_{Z, k}^{(-)}\mathbf{p}$.
Substituting \eqref{eq:CCCP} into \eqref{eq:SINR_denominator}, the quadratic term of the denominator can be transformed into a convex function, and it can be written as
\begin{align}
  &I_k^t(\mathbf{p}) = \mathbf{p}_{\mathrm{N}}^{\mathrm{T}}\left\{ \boldsymbol{\Gamma}_{\mathrm{d}, k} + \boldsymbol{\Gamma}_{\mathrm{N}, k}^{(+)} \right\}\mathbf{p}_{\mathrm{N}} + \mathbf{p}_{\mathrm{L}}^{\mathrm{T}}\boldsymbol{\Gamma}_{\mathrm{L},k}^{(+)} \mathbf{p}_{\mathrm{L}} \nonumber\\
  &+ \left( \boldsymbol{\gamma}_{\mathrm{L},k}^{\mathrm{T}} - 2 ( \mathbf{p}^{(t)} )^{\mathrm{T}}\boldsymbol{\Gamma}_{\mathrm{L},k}^{(-)} \right)\mathbf{p}_{\mathrm{L}} + \left( \boldsymbol{\gamma}_{\mathrm{N},k}^{\mathrm{T}} - 2 ( \mathbf{p}^{(t)} )^{\mathrm{T}}\boldsymbol{\Gamma}_{\mathrm{N},k}^{(-)} \right)\mathbf{p}_{\mathrm{N}}\nonumber\\
  & + \gamma_{k} + \gamma_{\mathrm{L}, k} + \gamma_{\mathrm{N}, k},
\end{align}
where $\gamma_{Z,k} = f_{k}^{Z}(\mathbf{p}_Z^{(t)})$ are constant terms.
\par
Although the denominator is relaxed to a convex function, the objective function itself is still non-convex due to the fraction of the convex functions.
Therefore, by employing \ac{LDT} and \ac{QT} techniques \cite{2018_Wei_FPpart1}, we can effectively transform the original optimization problem into a convex optimization problem as
\begin{subequations}
  \label{eq:opt_final}
\begin{align}
  \underset{\mathbf{p}\in \mathbb{R}_{+}^{L}}{\mathrm{maximize}}\quad &\sum_{k=1}^K f_k^{\mathrm{QT}}(\mathbf{p})\\
  \mathrm{subject~to}\quad & \eqref{eq:opt_original_maxgain}, \eqref{eq:opt_original_maxpow},  \text{ and }\eqref{eq:stability_constraint_original},
\end{align}
\end{subequations}
where the involved terms are defined as follows:
\begin{align}
  \label{eq:obj_QT}
  &f_{k}^{\mathrm{QT}}(\mathbf{p}) = \log_2(1+\delta_{1, k}^{\mathrm{QT}}) - \delta_{1, k}^{\mathrm{QT}} \\
  &+ 2\mathfrak{R}\left\{ \delta_{2, k}^{\mathrm{QT}}\sqrt{(1+\delta_{1, k}^{\mathrm{QT}})D_k(\mathbf{p})} \right\} - (\delta_{2, k}^{\mathrm{QT}})^2(D_k(\mathbf{p}) + I_k^t(\mathbf{p})),\nonumber\\
  &\delta_{1, k}^{\mathrm{QT}} = \frac{D_k(\mathbf{p})}{I_k^t(\mathbf{p})},\quad \delta_{2, k}^{\mathrm{QT}} = \frac{\sqrt{(1+\delta_{1, k}^{\mathrm{QT}})D_k(\mathbf{p})}}{D_k(\mathbf{p}) + I_k^t(\mathbf{p})}.\label{eq:QT_aux1}
\end{align}
By solving this optimization problem via a convex optimization solver like CVX~\cite{CVX}, we obtain the repeater gain.
The above process is summarized in Algorithm \ref{alg:proposed}.
\par
Algorithm \ref{alg:proposed} uses CVX to solve~\eqref{eq:opt_final}, which is based on the interior-point method, to get the solutions for repeater gains.
Therefore, the computational complexity per iteration of the proposed method is of order $\mathcal{O}(L^3)$ \cite{2004_Boyd_Convex}.
Also, note that the proposed repeater gain control is performed only when the large-scale fading characteristics change, leading to infrequent updates~(once in several coherence intervals) of the repeater gains.
The convergence behavior of the proposed method is discussed in Section \ref{sec:results}.
\begin{algorithm}[t]
\caption{Proposed Robust Repeater Gain Control}
  \label{alg:proposed}
  \begin{algorithmic}[1]
    \Statex \textbf{Input:} Initial value $\mathbf{p}^{(0)}=\mathbf{0}_L$
    \vspace{-1.5ex}
    \Statex \hspace{-3ex}\hrulefill
    \State Set: $t=1$ and $T_{\rm max} = 10^2$
    \Repeat
    \State Update $f_k^{\rm QT}(\mathbf{p})$, $\delta_{1,k}^{\rm QT}, ~\delta_{2,k}^{\rm QT}~\forall k$ as in \eqref{eq:obj_QT} and \eqref{eq:QT_aux1}
    \State Update $\mathbf{p}^{(t)}$ as in \eqref{eq:opt_final}
    \State $t \leftarrow t+1$
    \Until{$t > T_{\mathrm{max}}$ or $\frac{\|\mathbf{p}^{(t)} - \mathbf{p}^{(t-1)}\|^2}{\|\mathbf{p}^{(t-1)}\|^2} \le 10^{-5}$}
    \State \textbf{Output:} $\mathbf{p} = \mathbf{p}^{(t)}$
  \end{algorithmic}
\end{algorithm}

\section{Numerical Results}
\label{sec:results}
In this section, we provide numerical   \ac{SE} results based on our proposed analysis framework and repeater gain control method.
A circular cell with a radius of $D=600$ [m] is considered, where the \ac{BS} equipped with $N=64$ antennas, is located at the center of the cell and $K=4$ \acp{UE} are randomly distributed within the cell.
$L=64$ repeaters are assumed to be distributed throughout the entire cell such that they are placed at different angles from the \ac{BS}.
In this paper, we assume that the $L$ repeaters are divided into $N_{\mathrm{s}}$ concentric layers, and that the repeaters in each layer are placed uniformly on a circle with a different radius, where each layer contains $L_{\mathrm{s}} = L/N_{\mathrm{s}}$ repeaters.
The position of the $\ell$-th repeater is then given by the following expression:
    $d_{\ell} = \frac{Dk_{\ell}}{N_{\mathrm{s}}+1} \exp\left[ j2\pi\left( \frac{k_{\ell}-1}{L} + \frac{\ell-1 - (k_{\ell}-1)L_{\mathrm{s}}}{L_{\mathrm{s}}} \right) \right],$
where $k_\ell = \lceil \ell/L_{\mathrm{s}} \rceil$ denotes layer index of the $\ell$-th repeater. 
{Here, real and imaginary parts of $d_\ell$ correspond to horizontal and vertical coordinates of the $\ell$-th repeater, respectively.}
\par
We employ the same channel model as in \cite{2025_Jianan_repeater}.
The carrier frequency, bandwidth, and noise spectral density are set to $f_{\rm c}=6$ [GHz], $B=20$ [MHz], and $-174$ [dBm/Hz], respectively.
The maximum transmit power of the \ac{BS}, \ac{UE} (for uplink channel estimation), and repeaters are set to $\rho=33$ [dBm], $\rho_{\mathrm{p}}=23$ [dBm], and $\rho_{\mathrm{R}}=23$ [dBm], respectively.
The repeater gain is given by $\alpha_{\ell}=\min(\sqrt{\rho_{\mathrm{R}}/(\rho\beta_{g_{\ell}})}, A_{\mathrm{max}})$ unless otherwise  specified, where $A_{\mathrm{max}}=70$ [dB] denotes maximum amplification gain \cite{Sara_Vieira_Erik_Mag}.
In the following simulation, we model the calibration error as $\tilde{e}_Z\sim \mathcal{CN}(0, \sigma_Z^2), Z\in\{\mathrm{B, U, R}\}$ \cite{2018_Emil_reciprocityError} and the number of layers of repeaters is $N_{\mathrm{s}} = 4$.
For simplicity, we assume $t_{\mathrm{U}, k}=1$ and $\mathbf{R}_{\mathrm{B}}=\mathbf{I}_N$, which implies that $e_{\mathrm{U},k}=r_{\mathrm{U},k}$ and $\mathbf{E}_{\mathrm{B}} = \mathbf{T}_{\mathrm{B}}$.
\par
\begin{figure*}[t]
    \centering
    \begin{subfigure}{0.32\linewidth}
        \centering
        \includegraphics[width=\linewidth]{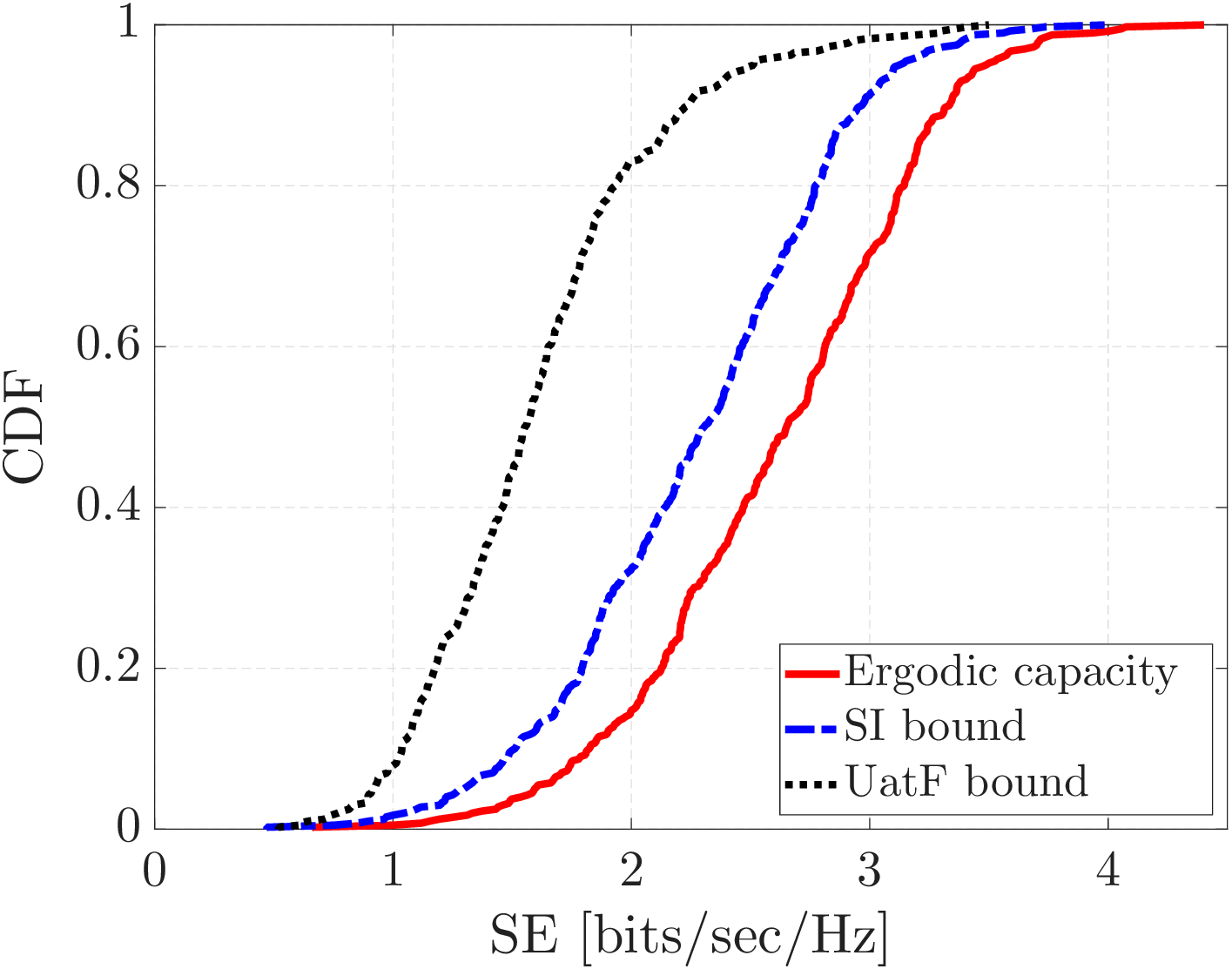}
        \caption{All \ac{NLoS} repeaters}
        \label{fig:CDF_SE_NLOS}
    \end{subfigure}
    \hfill
    \begin{subfigure}{0.32\linewidth}
        \centering
        \includegraphics[width=\linewidth]{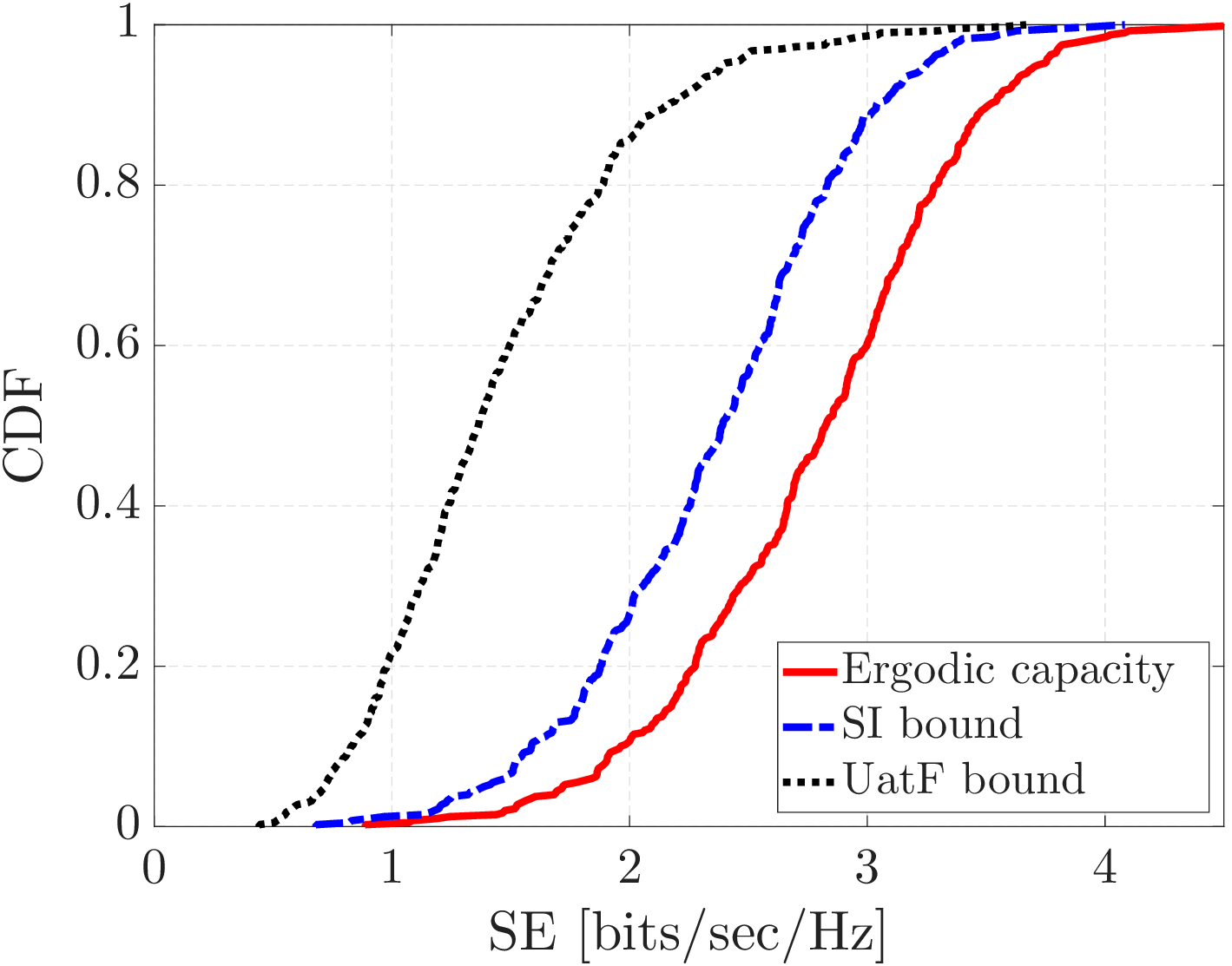}
        \caption{Mixed \ac{LoS} and \ac{NLoS} repeaters}
        \label{fig:CDF_SE_mix}
    \end{subfigure}
    \hfill
    \begin{subfigure}{0.32\linewidth}
        \centering
        \includegraphics[width=\linewidth]{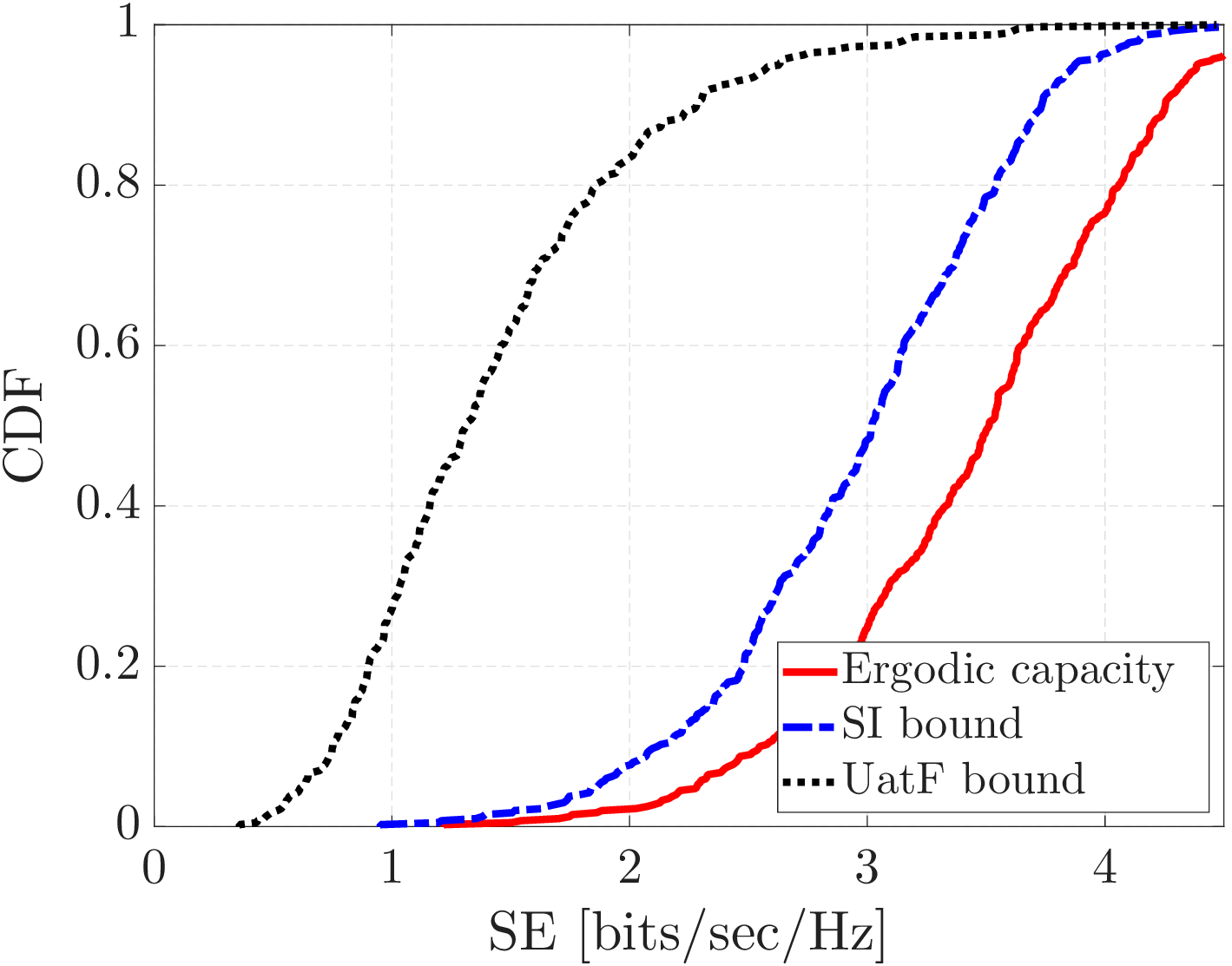}
        \caption{All \ac{LoS} repeaters}
        \label{fig:CDF_SE_LOS}
    \end{subfigure}
    \caption{CDF of the SE using \ac{MRT} precoder with different repeater deployment scenarios.}
    \label{fig:CDF_MRT}
\end{figure*}
\edit{Fig. \ref{fig:CDF_MRT} illustrates the \ac{CDF} of the \ac{SE} using \ac{MRT} precoder, where the randomness stems from calibration errors of each device.
In the ``Mixed \ac{LoS} and \ac{NLoS}'' scenario, the repeaters whose distance from the \ac{BS} is less than half the cell radius, i.e., $|d_{\ell}|< 0.5D$, have a \ac{LoS} path to the \ac{BS}.
We see that the lower bounds can well track the ergodic capacity under imperfect \ac{CSI} and reciprocity calibration.
This gap between the ergodic capacity and the \ac{UatF} bound is noticeably smaller in the ``all-\ac{NLoS}'' case compared to the ``all-\ac{LoS}'' repeater scenario, which stems from the physical characteristics of the propagation environments. Essentially, in the all-NLoS deployment, signal attenuation from the double NLoS channels weakens the repeater-assisted link's overall contribution.
Consequently, the effect of both calibration and channel estimation errors on the repeater link becomes virtually negligible.
In contrast, in the all-LoS scenario, the repeater-assisted link contributes more prominently to the total received power at each \ac{UE}.
Because the \ac{UatF} bound is a pessimistic bound when the effective channel fluctuation around its statistical mean is significant, these accumulated errors penalize the bound more severely, resulting in a wider gap compared to the ergodic capacity in the fully \ac{LoS}-case.
The \ac{SI} bound, which assumes the instantaneous effective channel is known via downlink pilot transmission, consistently yields a tight lower bound on the ergodic capacity, demonstrating robustness regardless of the deployment scenarios.}
\par
\begin{figure*}[t]
    \centering
    \begin{subfigure}{0.32\linewidth}
        \centering
        \includegraphics[width=\linewidth]{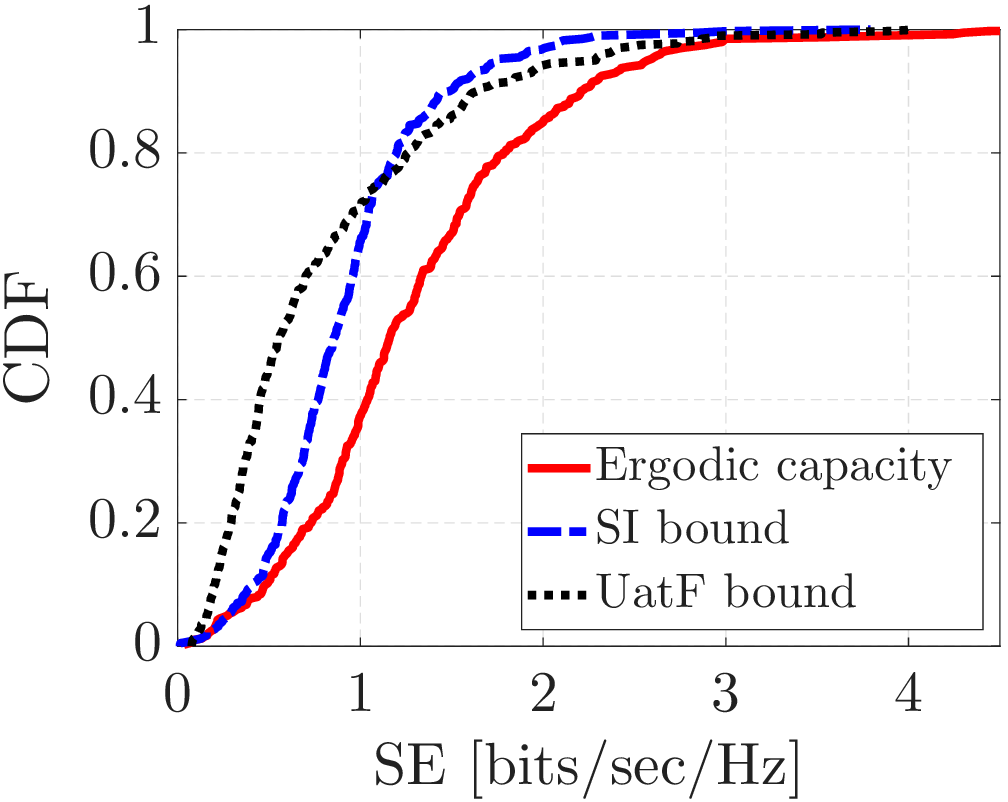}
        \caption{All \ac{NLoS} repeaters}
        \label{fig:CDF_ZF_NLOS}
    \end{subfigure}
    \hfill
    \begin{subfigure}{0.32\linewidth}
        \centering
        \includegraphics[width=\linewidth]{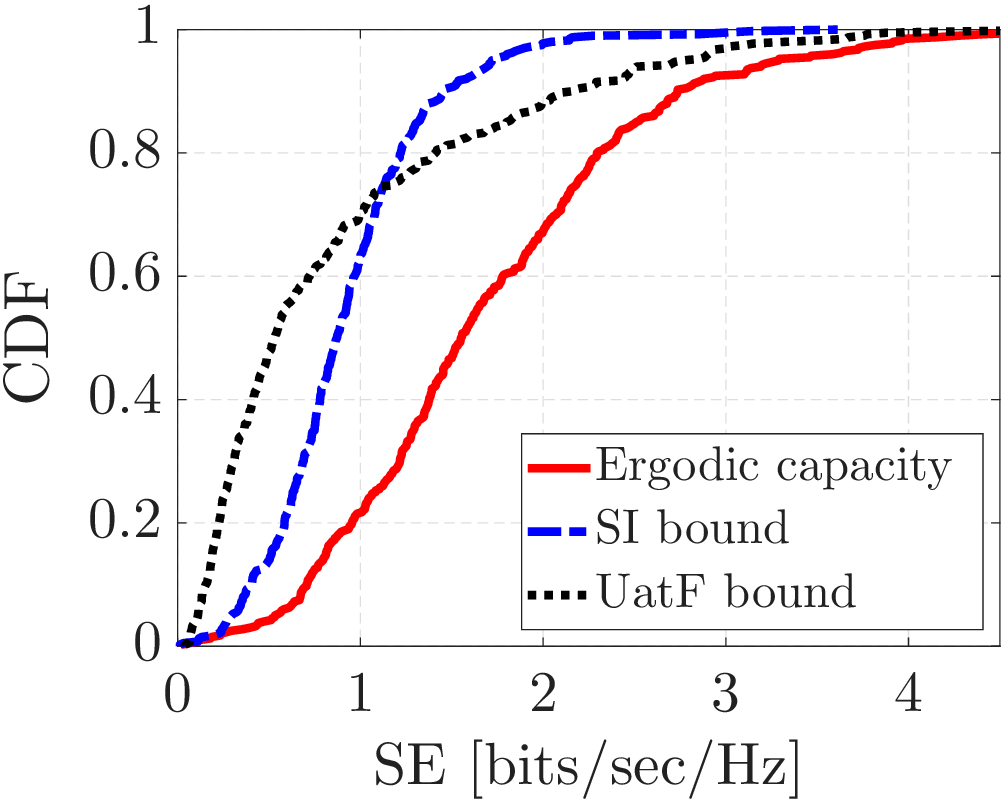}
        \caption{Mixed \ac{LoS} and \ac{NLoS} repeaters}
        \label{fig:CDF_ZF_mix}
    \end{subfigure}
    \hfill
    \begin{subfigure}{0.32\linewidth}
        \centering
        \includegraphics[width=\linewidth]{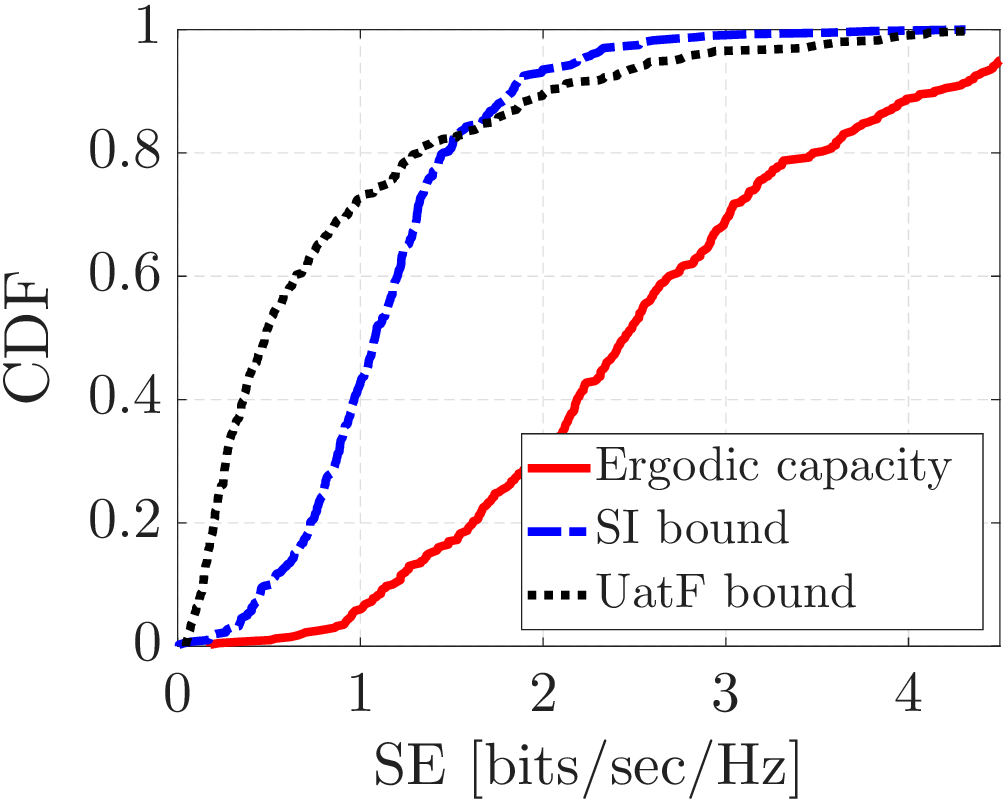}
        \caption{All \ac{LoS} repeaters}
        \label{fig:CDF_ZF_LOS}
    \end{subfigure}
    \caption{CDF of the SE using \ac{ZF} precoder with different repeater deployment scenarios.}
    \label{fig:CDF_ZF}
\end{figure*}
\edit{Fig. \ref{fig:CDF_ZF} illustrates the \ac{CDF} of the \ac{SE} using \ac{ZF} precoder with the different repeater deployment scenarios.
From the figure, similar to the case with \ac{MRT}, the derived closed-form lower bound can well track the ergodic capacity under imperfect \ac{CSI} and reciprocity calibration.
Note that the performance gap between the ergodic capacity and the derived lower bound may become more pronounced in a large calibration error regime due to the increased impact of the calibration errors and imperfect \ac{CSI} related to the repeaters.
However, from the figure, even with the high error regime, where $\sigma_{\mathrm{U}, k}^2=\sigma_{\mathrm{B}}^2=\sigma_{\mathrm{R}, \ell}^2=0.6, \forall k,\ell$, the derived closed-form lower bound still tracks the performance accurately.}
\par
\begin{figure}[t]
    \centering
    \includegraphics[width=0.9\linewidth]{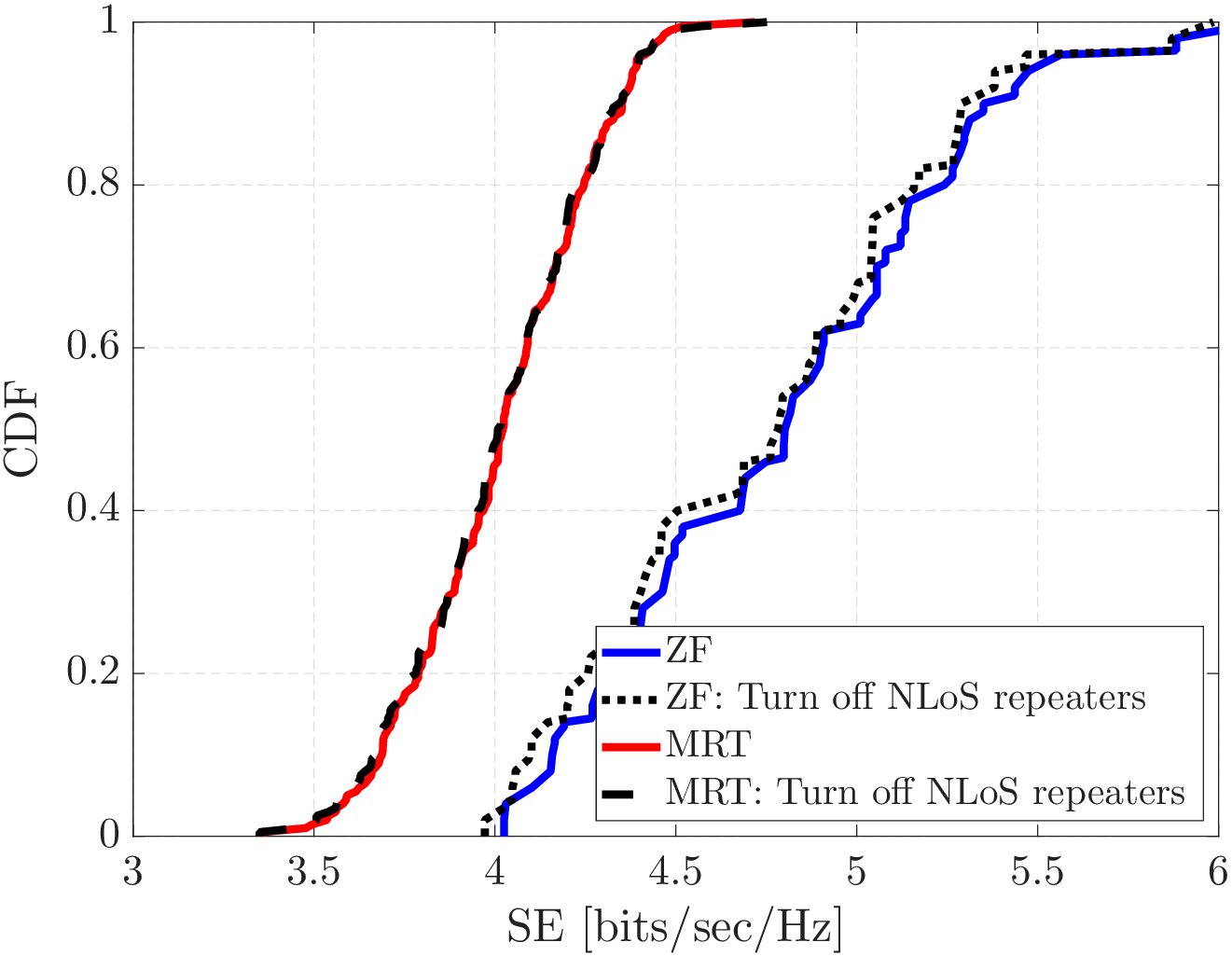}
    \caption{SE vs. CDF performance when the repeaters turn on or turn off with $\sigma_{\mathrm{U}, k}^2=\sigma_{\mathrm{B}}^2=\sigma_{\mathrm{R}, \ell}^2=0, \forall k,\ell$ and perfect \ac{CSI}.}
    \label{fig:NLOS_OnOff}
\end{figure}
Fig. \ref{fig:NLOS_OnOff} illustrates the \ac{CDF} of the \ac{SE} obtained through the ergodic capacity defined in \eqref{eq:ergodic_cap}, where the randomness stems from UE realizations.
To evaluate the contribution of \ac{NLoS} repeaters to the system, we compare the performance with the case where all \ac{NLoS} repeaters are switched off.
From the figure, it can be observed that the ergodic capacity exhibits almost identical behavior regardless of whether the \ac{NLoS} repeaters are present or not.
Therefore, it is obvious that the contribution of the \ac{NLoS} repeaters to the \ac{SE} performance improvement is limited in the environment where both \ac{LoS} and \ac{NLoS} repeaters exist.
This also implies that the effect of calibration errors at the repeaters is dominated by the repeaters that have \ac{LoS} channels to the \ac{BS}.
Thus, in the following evaluation, we assume that all repeaters have \ac{LoS} links to the \ac{BS} to capture the maximum effect of calibration errors in the system.
\par
\begin{figure}[t]
    \centering
    \includegraphics[width=0.9\linewidth]{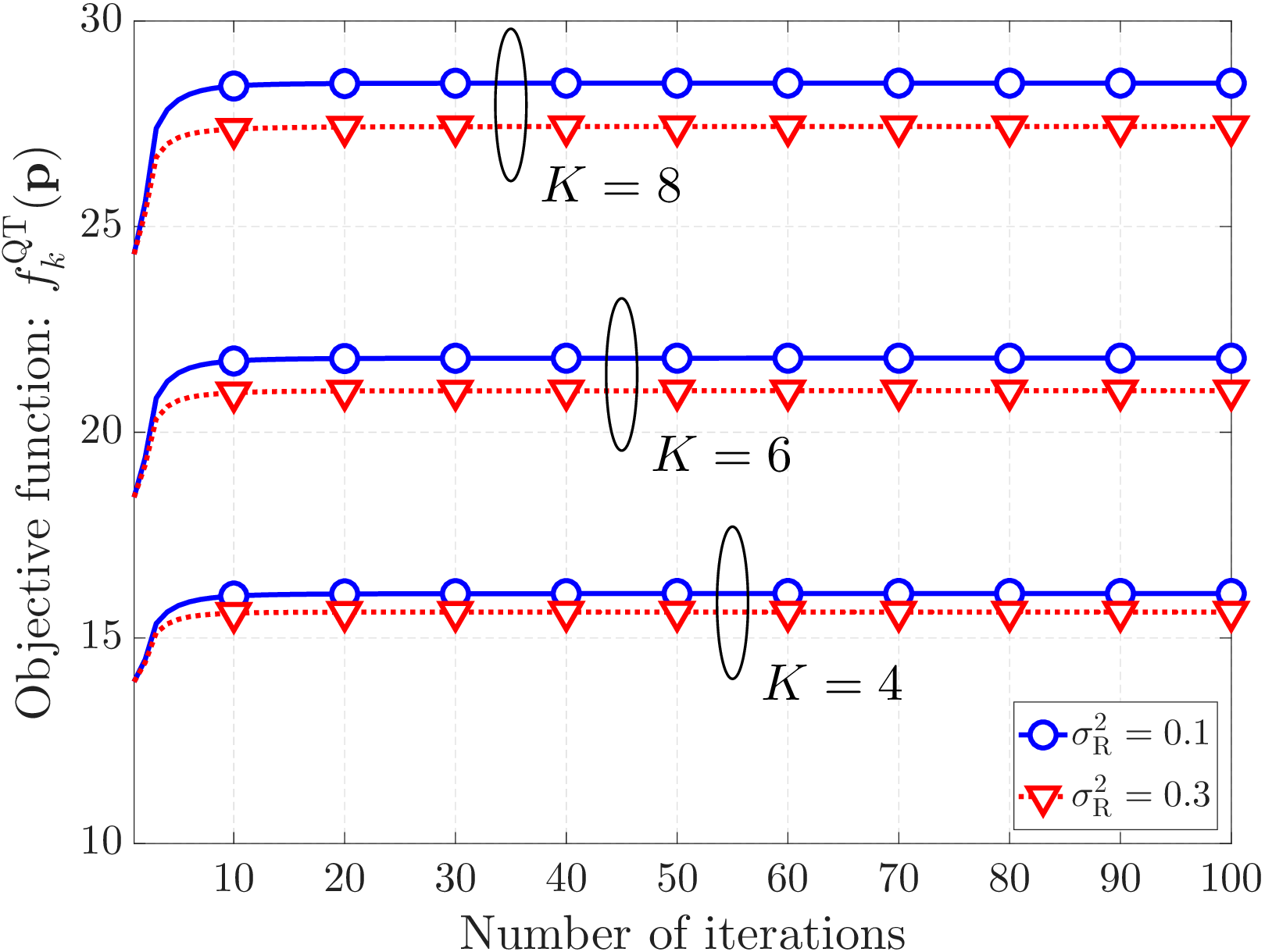}
    \caption{Convergence behavior of the proposed repeater gain control method with different numbers of \acp{UE} and calibration error variance.}
    \label{fig:convergence_K}
\end{figure}
\edit{Fig. \ref{fig:convergence_K} illustrates the convergence behavior of the proposed repeater gain control method with different numbers of \acp{UE} and calibration error variance.
We observe that the proposed method converges within a few iterations, demonstrating its efficiency in optimizing repeater gains. Also, the convergence speed is not significantly affected by the number of \acp{UE} or the calibration error variance, indicating the robustness of Algorithm~\ref{alg:proposed} across various system configurations.
}

\begin{figure}[t]
    \centering
    \includegraphics[width=0.9\linewidth]{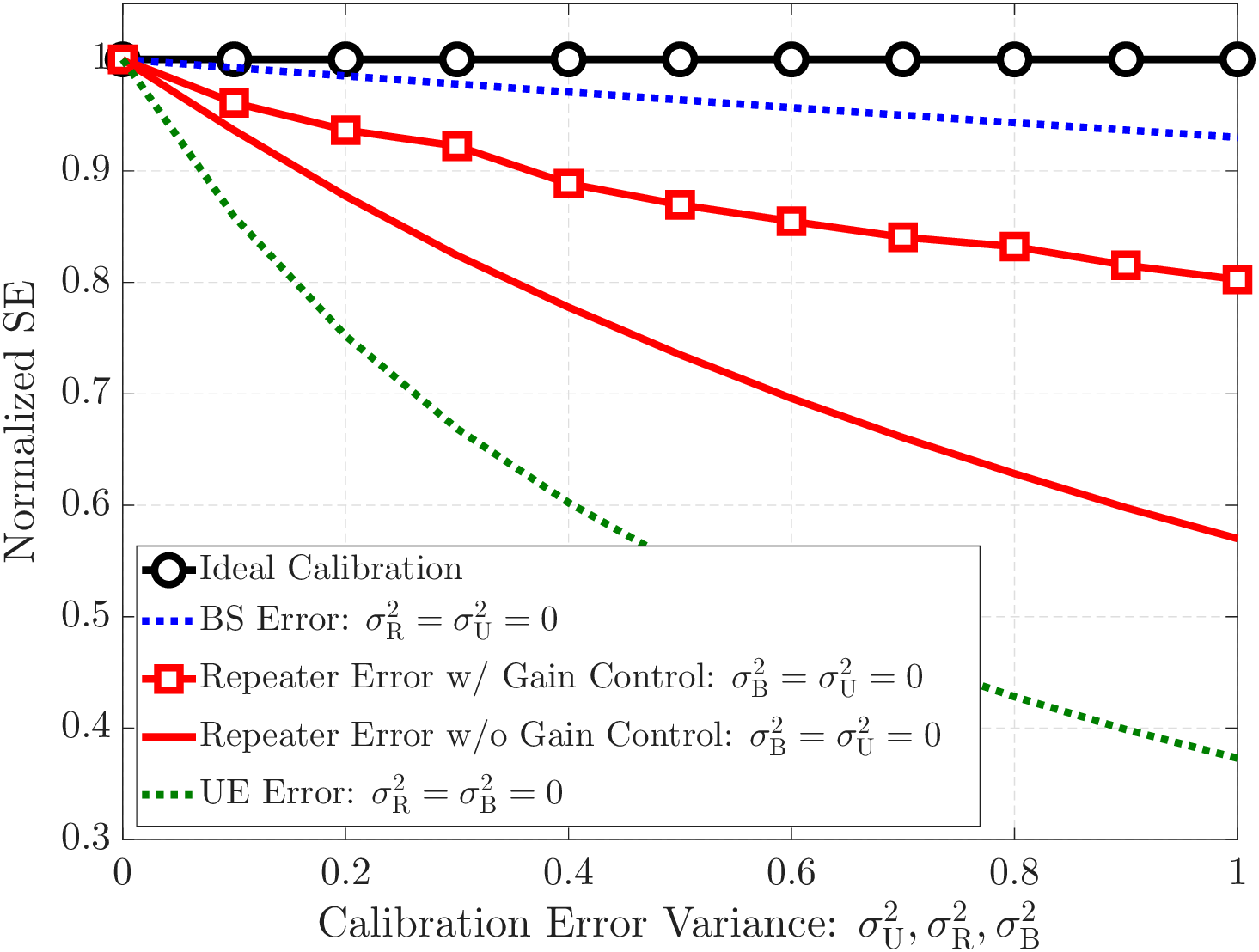}
    \caption{Normalized $90\%$ \gls{SE} of ZF as a function of calibration error variance, with perfect \ac{CSI}.}
    \label{fig:variance_ZFopt}
\end{figure}
\begin{figure}[t]
    \centering
    \includegraphics[width=0.9\linewidth]{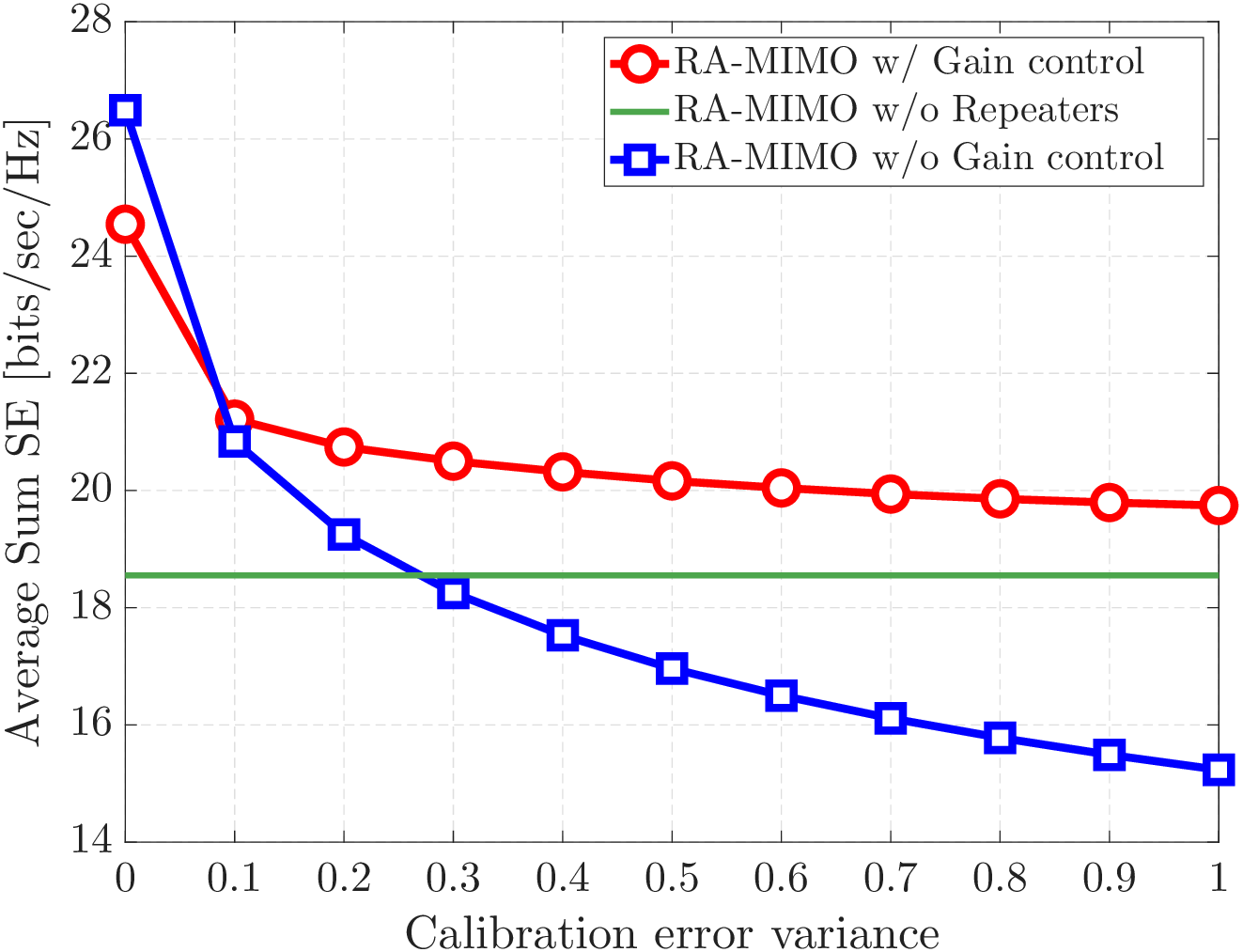}
    \caption{Repeater calibration error variance vs. ergodic average sum-SE performance, with perfect \ac{CSI}.}
    \label{fig:variance_sumSE}
\end{figure}
\begin{figure*}[t]
    \centering
    \begin{subfigure}{0.3\linewidth}
        \centering
        \includegraphics[width=\linewidth]{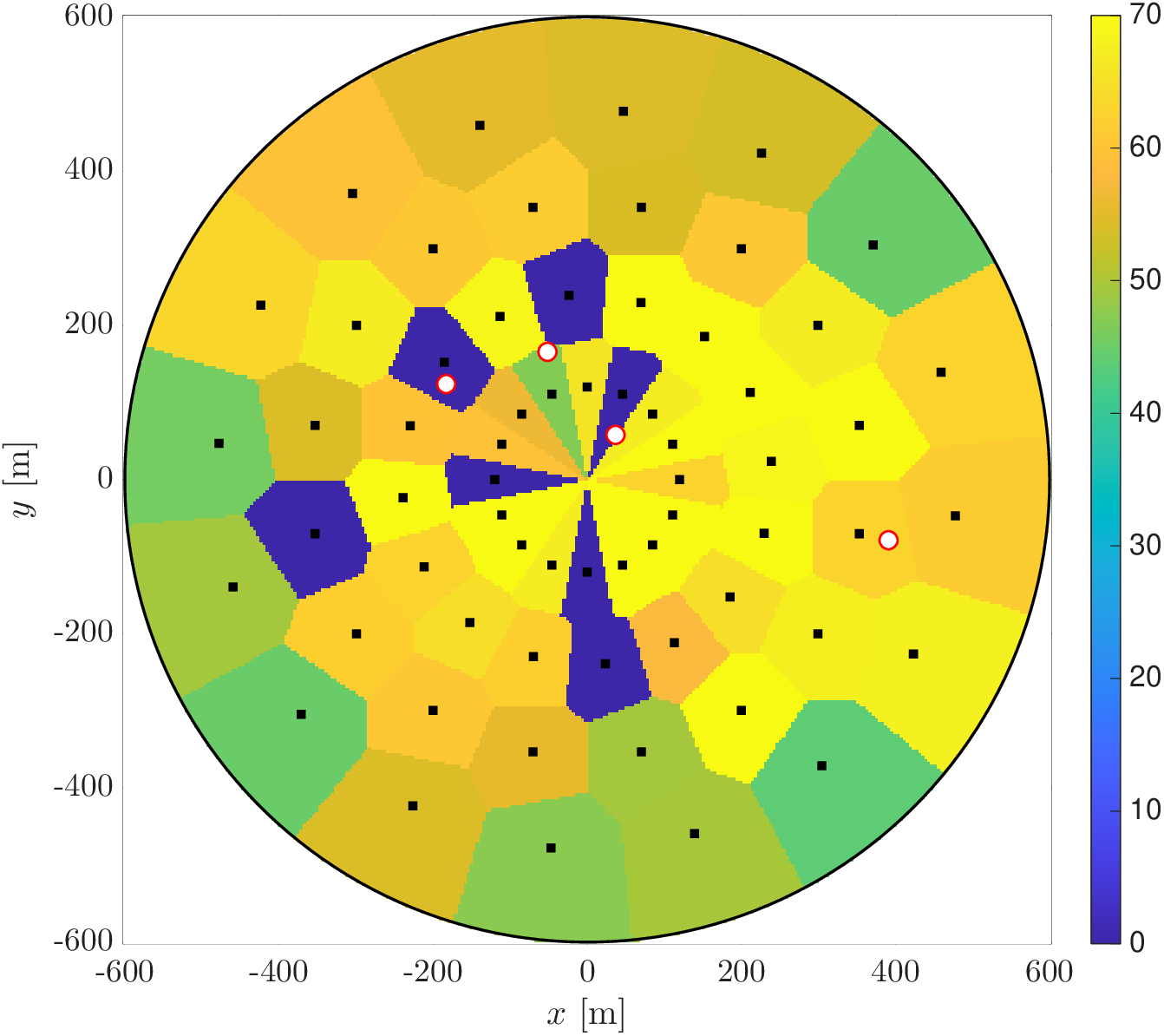}
        \caption{$\sigma_{\mathrm{R}}^2 = 0.1$}
        \label{fig:heatmap_01}
    \end{subfigure}
    \hfill
    \begin{subfigure}{0.3\linewidth}
        \centering
        \includegraphics[width=\linewidth]{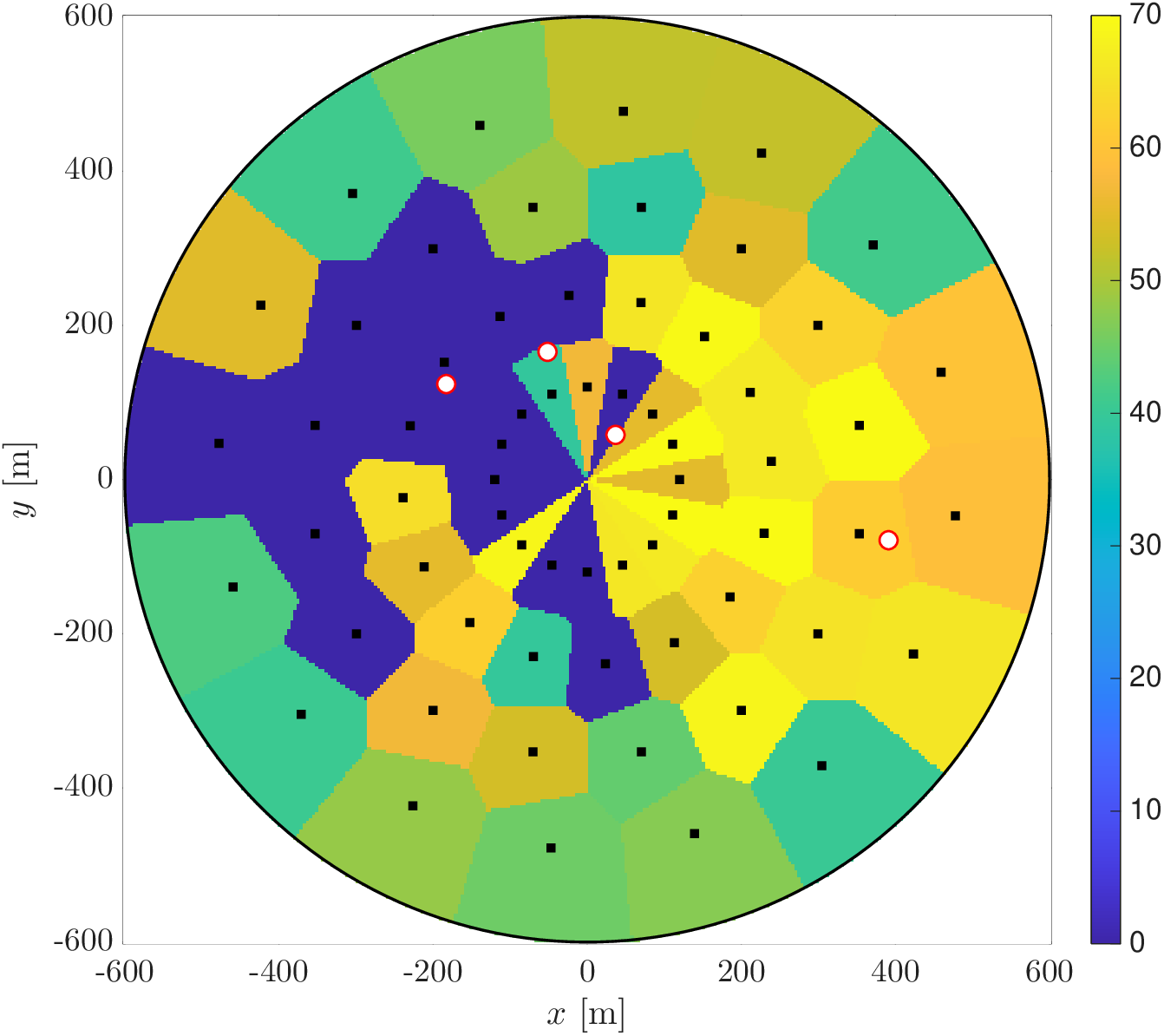}
        \caption{$\sigma_{\mathrm{R}}^2 = 0.5$}
        \label{fig:heatmap_05}
    \end{subfigure}
    \hfill
    \begin{subfigure}{0.3\linewidth}
        \centering
        \includegraphics[width=\linewidth]{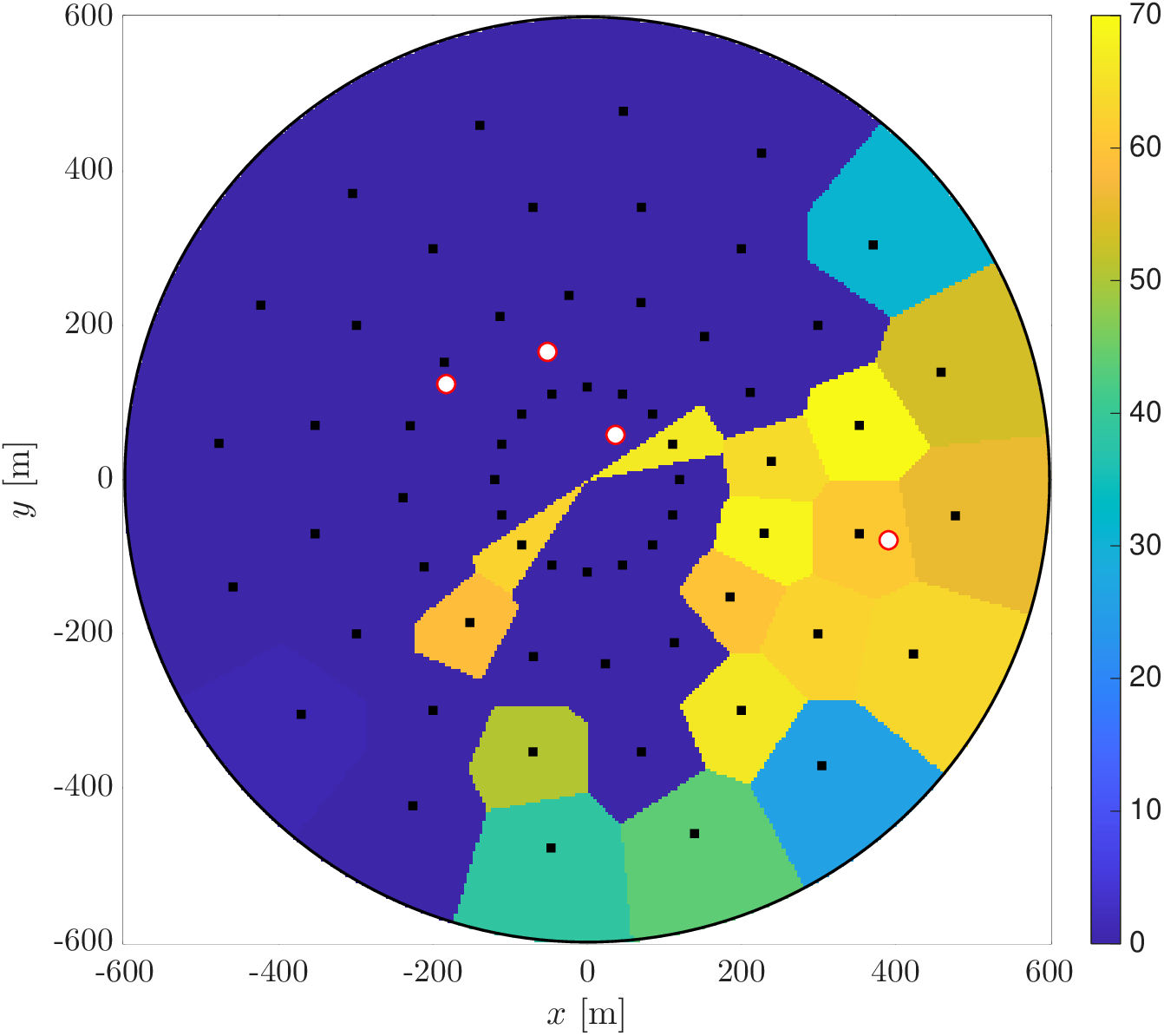}
        \caption{$\sigma_{\mathrm{R}}^2 = 1$}
        \label{fig:heatmap_1}
    \end{subfigure}
    \caption{Heatmaps of the repeater gain under different calibration error variances, where white circle and black square represent \ac{UE} and repeater location, respectively.}
    \label{fig:heatmap}
\end{figure*}
\par
Fig. \ref{fig:variance_ZFopt} shows the normalized 90\%-likely SE as a function of the calibration error variance. Specifically, for each calibration error level, we compute the 90th percentile \ac{SE}, and normalize it by the corresponding value under ideal calibration.
This normalization enables a fair comparison between the optimized and non-optimized schemes, whose absolute \ac{SE} levels differ.
In the repeater gain control process, we set the stability probability using $P_{\rm stab}=0.99$.
While the choice of $P_{\rm stab}$ and resulting $q$ is somewhat flexible depending on system requirements, the \ac{SE} degradation remains minor across a wide range of $P_{\rm stab}$.
Thus, setting $P_{\rm stab}$ to a reasonable level (e.g., $P_{\rm stab} = 0.99$) is sufficient for practical applications without compromising performance.
From Fig. \ref{fig:variance_ZFopt}, the performance loss due to \ac{BS} calibration errors is smaller than that of other calibration errors. This is because the \ac{BS} calibration errors are only related to the limited terms, while \ac{UE} and repeater calibration errors are related to almost all of the terms in the denominator of \eqref{eq:SINR_general}.
From the derived \ac{SINR} in \eqref{eq:SINR_general}, we can say that the effect of calibration errors becomes larger as the repeater gain increases.
Consequently, repeaters that contribute little to improving the \ac{SE} performance may operate with unnecessarily high gains, which correspond to ``w/o Gain Control'' in the figure, leading to a significant degradation in \ac{SE}.
On the contrary, it can be confirmed that the proposed gain control method effectively suppresses the effect of repeater calibration errors by reducing the gain of repeaters whose contribution to the \ac{SE} performance is limited.
\par
Fig. \ref{fig:variance_sumSE} illustrates that, when calibration errors are large, repeaters may act as noise sources.
As a result, operating them at maximum gain significantly degrades the \ac{SE} performance.
In contrast, the proposed repeater gain control method mitigates the effect of calibration errors by turning off repeaters with marginal contribution while simultaneously improving the sum \ac{SE}.
When the calibration error is zero, the ``w/o Gain Control'' scheme, which maximizes the repeater gain, exhibits higher performance than the proposed method.
This behavior comes from the fact that the proposed method maximizes the derived closed-form lower bound rather than directly optimizing the ergodic capacity itself.
However, even in environments with a calibration error of $\sigma_{\mathrm{R},\ell}^2=0.1$, the proposed design outperforms the scheme without gain control.
This demonstrates that the proposed approach is highly effective as a robust repeater gain control strategy against calibration errors.
\par
Fig.~\ref{fig:heatmap} shows a heatmap of the repeater gains optimized by the proposed method with different calibration error variances.
When the calibration error is small ($\sigma_{\mathrm{R}}^2 = 0.1$), many repeaters operate with high amplification gains.
In contrast, when the calibration error becomes large ($\sigma_{\mathrm{R}}^2 = 1$), most repeaters are 
driven to an almost switched-off state.
Furthermore, in the $\sigma_{\mathrm{R}}^2 = 1$ case, repeaters located near the UE farthest from the BS tend to apply high gains, whereas those near the UE close to the BS are nearly switched off.
This behavior confirms that the proposed gain control method effectively mitigates the effect of calibration errors while prioritizing support for UEs with weak direct links.
\section{Conclusions}
This paper developed a framework to evaluate in closed form the \ac{SE} of repeater-aided MIMO systems with imperfect \ac{CSI} and calibration errors, along with a method for robust repeater gain control.
The proposed framework considers both \ac{LoS} and \ac{NLoS} repeaters and two precoders, \ac{MRT} and \ac{ZF}.
The \ac{RAMIMO} system with our proposed gain control method achieves superior \ac{SE} compared to the case when the repeaters are set to their maximum gain, and also compared to the conventional massive \ac{MIMO} systems, even in the presence of large calibration errors at the repeaters. The proposed framework could be further extended to investigate the combined effects of calibration errors caused by measurement noise at the calibration process and  BS/UE oscillator drift.
Furthermore, expanding the analysis to multi-cell scenarios 
remains a promising direction for future work.

\appendix
\subsection{Proof of Proposition~\ref{prop:Uncorrelated}}
\label{app:prop_1}
From \eqref{eq:dl_effective} and \eqref{eq:ul_effective}, both $\hat{\mathbf{h}}_{\mathrm{dl}, k}$ and $\tilde{\mathbf{h}}_{\mathrm{dl}, k}$ are zero mean random variable.
Thus, we can write
\begin{subequations}
  \label{eq:correlation_dl}
\begin{align}
  &\mathbb{E}\left[ \hat{\mathbf{h}}_{\mathrm{dl}, k}\tilde{\mathbf{h}}_{\mathrm{dl}, k}^{\rm H} \right] = \mathbb{E}\left[ \hat{e}_{\mathrm{U},k}\hat{\mathbf{E}}_{\rm B}\hat{\mathbf{h}}_{\mathrm{ul},k}\left( \tilde{e}_{\mathrm{U}, k}\hat{\mathbf{E}}_{\mathrm{B}}\hat{\mathbf{h}}_{\mathrm{ul}, k} \right)^{\mathrm{H}} \right]\\
  &+ \mathbb{E}\left[ \hat{e}_{\mathrm{U},k}\hat{\mathbf{E}}_{\rm B}\hat{\mathbf{h}}_{\mathrm{ul},k}\left( e_{\mathrm{U}, k}\tilde{\mathbf{E}}_{\mathrm{B}}\tilde{\mathbf{h}}_{\mathrm{ul}, k} \right)^{\mathrm{H}} \right]\\
  &+ \mathbb{E}\left[ \hat{e}_{\mathrm{U},k}\hat{\mathbf{E}}_{\rm B}\hat{\mathbf{h}}_{\mathrm{ul},k}\left( e_{\mathrm{U}, k}\hat{\mathbf{E}}_{\mathrm{B}}\tilde{\mathbf{h}}_{\mathrm{ul}, k} \right)^{\mathrm{H}} \right]\\
  &+ \mathbb{E}\left[ \hat{e}_{\mathrm{U},k}\hat{\mathbf{E}}_{\rm B}\hat{\mathbf{h}}_{\mathrm{ul},k}\left( e_{\mathrm{U}, k}\tilde{\mathbf{E}}_{\mathrm{B}}\hat{\mathbf{h}}_{\mathrm{ul}, k} \right)^{\mathrm{H}} \right].
\end{align}
\end{subequations}
Here, $\tilde{e}_{\mathrm{R}, \ell}$, $\tilde{e}_{\mathrm{U}, k}$ and $\tilde{\mathbf{E}}_{\mathrm{B}}$ being zero-mean, each term of the expectation in \eqref{eq:correlation_dl} becomes zero, i.e., $\mathbb{E}[ \hat{\mathbf{h}}_{\mathrm{dl}, k}\tilde{\mathbf{h}}_{\mathrm{dl}, k}^{\rm H} ] = \mathbf{0}_{N\times N}$.
Therefore, $\hat{\mathbf{h}}_{\mathrm{dl}, k}$ and $\tilde{\mathbf{h}}_{\mathrm{dl}, k}$ are mutually uncorrelated.
Then, we calculate the covariance between $z_k$ and $\mathbb{E}[\hat{\mathbf{h}}_{\mathrm{dl}, k}^{\rm T}\mathbf{v}_n]s_{k}$.
Because $\mathbb{E}[\hat{\mathbf{h}}_{\mathrm{dl}, k}^{\rm T}\mathbf{v}_n]$ is the deterministic weight, we can simplify $\mathbb{E}[\hat{\mathbf{h}}_{\mathrm{dl}, k}^{\rm T}\mathbf{v}_n]\propto s_k$ and the covariance between $z_k$ and $\mathbb{E}[\hat{\mathbf{h}}_{\mathrm{dl}, k}^{\rm T}\mathbf{v}_n]s_{k}$ can be obtained as follows:
\begin{align*}
  &\mathbb{E}\left[ z_ks_k^\ast \right] =  \sum_{n \neq k}\sqrt{\rho}\left\{\mathbb{E}\left[\hat{\mathbf{h}}_{\mathrm{dl}, k}^{\rm T}\mathbf{v}_{k}\right] - \mathbb{E}\left[\hat{\mathbf{h}}_{\mathrm{dl}, k}^{\rm T}\mathbf{v}_{k}\right] \right\}\mathbb{E}\left[  s_{k}s_k^\ast \right]\nonumber\\
  &+\!\sqrt{\rho}\mathbb{E}\left[ \tilde{\mathbf{h}}_{\mathrm{dl}, k}^{\rm T}\mathbf{v}_{k} \right]\mathbb{E}\left[ s_{k}s_k^\ast \right] \!+\! \mathbb{E} \left[ s_{k}^\ast w_{k} \right] \!+\!\mathbb{E}\left[ \mathbf{h}_{\mathrm{dl}, k}^{\rm T}\mathbf{v}_{n} \right]\mathbb{E}\left[  s_{n}s_k^\ast \right].
\end{align*}
Here, $\mathbb{E}[ \tilde{\mathbf{h}}_{\mathrm{dl}, k}^{\rm T}\mathbf{v}_{k} ]=0$ because $\mathbf{v}_k$ is designed from $\hat{\mathbf{h}}_{\mathrm{dl}, k}$ and the fact that $\hat{\mathbf{h}}_{\mathrm{dl}, k}$ and $\tilde{\mathbf{h}}_{\mathrm{dl}, k}$ are uncorrelated each other.
Therefore, it can be shown that $\mathbb{E}[ z_ks_k^\ast]=0$, which implies that $z_k$ and $\mathbb{E}[\hat{\mathbf{h}}_{\mathrm{dl}, k}^{\rm T}\mathbf{v}_n]s_{k}$ are uncorrelated each other.\qed
\edit{
\subsection{Measurement Model and Estimated Channel Statistics}
\label{app:channel_statistics}
We condition on the hardware coefficients and large-scale fading parameters throughout this derivation.
Consider a generic random channel vector $\mathbf{x}\sim\mathcal{CN}(\mathbf{0},\boldsymbol{\Sigma})$.
After orthogonal pilot processing, its observation is modeled as $\mathbf{y}
  = \sqrt{\rho_{\mathrm p}}\mathbf{x}+\mathbf{n},$ where $\rho_{\mathrm p}$ denotes the effective pilot energy and
$\mathbf{n}\sim\mathcal{CN}(\mathbf{0},\sigma_{\mathrm n}^2\mathbf{I})$ is independent of $\mathbf{x}$.
Since $\mathbf{x}$ and $\mathbf{y}$ are jointly Gaussian, the MMSE estimate is $\hat{\mathbf{x}}
  = \mathbb{E}\{\mathbf{x}\mathbf{y}^{\mathrm H}\}\left(\mathbb{E}\{\mathbf{y}\mathbf{y}^{\mathrm H}\}\right)^{-1}\mathbf{y}= \sqrt{\rho_{\mathrm p}}\boldsymbol{\Sigma}\left(\rho_{\mathrm p}\boldsymbol{\Sigma}+\sigma_{\mathrm n}^2\mathbf{I}\right)^{-1}\mathbf{y}.$
Thus, $\hat{\mathbf{x}}$ is zero-mean CSCG with covariance $\mathbf{K}= \mathbb{E}\{\hat{\mathbf{x}}\hat{\mathbf{x}}^{\mathrm H}\} =  \rho_{\mathrm p}\boldsymbol{\Sigma}
     \left(\rho_{\mathrm p}\boldsymbol{\Sigma}
     +\sigma_{\mathrm n}^2\mathbf{I}\right)^{-1}
     \boldsymbol{\Sigma}.$
Defining $\tilde{\mathbf{x}}=\mathbf{x}-\hat{\mathbf{x}}$,
the MMSE orthogonality property gives $\mathbb{E}\{\tilde{\mathbf{x}}\hat{\mathbf{x}}^{\mathrm H}\}= \mathbf{0}$ and  $\mathbb{E}\{\tilde{\mathbf{x}}\tilde{\mathbf{x}}^{\mathrm H}\}= \boldsymbol{\Sigma}-\mathbf{K}.$
Consequently, $ \hat{\mathbf{x}}\sim\mathcal{CN}(\mathbf{0},\mathbf{K})$ and  $\tilde{\mathbf{x}}\sim
  \mathcal{CN}(\mathbf{0},\boldsymbol{\Sigma}-\mathbf{K}).$
Moreover, the estimate and estimation error are independent, since they are jointly Gaussian and uncorrelated.
Applying these results to $\bar{\mathbf{h}}_k$ and $\bar{\mathbf{g}}_\ell$, $\ell\in\mathcal{L}_{\mathrm N}$, with their respective prior covariance matrices and $\sigma_{\mathrm n}^2=\sigma_{\mathrm{BS}}^2$, yields the estimate covariance matrices in Section~\ref{sec:analysis}.
\par
For the scalar channel $\bar{f}_{k,\ell}$, the same derivation gives
\begin{align}
  \hat{\sigma}_{f_{k,\ell}}^2
  = \frac{\rho_{\mathrm p}(\sigma_{f_{k,\ell}}^2)^2}
  {\rho_{\mathrm p}\sigma_{f_{k,\ell}}^2+\sigma_{\mathrm n}^2},
\end{align}
with estimation-error variance
$\sigma_{f_{k,\ell}}^2-\hat{\sigma}_{f_{k,\ell}}^2$.
The deterministic \ac{LoS} components are excluded from this zero-mean Gaussian channel model.
}
\subsection{Derivation of $\mathrm{SINR}_{k}$ for~\cref{thm:SINR_general}.}\label{app:SINR_general}
\subsubsection{LoS Repeater Components}
\label{app:SINR_LoS}
In case of the repeaters with \ac{LoS} channel to the \ac{BS}, i.e., $\ell\in\mathcal{L}_{\mathrm{L}}$, the covariance of $\hat{\mathbf{h}}_{\mathrm{ul}, k}$ and $\tilde{\mathbf{h}}_{\mathrm{ul}, k}$ can be defined as follows: 
\begin{align}
  \boldsymbol{\Sigma}_{\hat{\mathbf{h}}_{\mathrm{ul}, k}} &= \mathbf{K}_{\bar{\mathbf{h}}_k} + \sum_{\ell\in\mathcal{L}_{\mathrm{L}}} |\alpha_{\mathrm{u},\ell}|^2\abs{\hat{e}_{\mathrm{R},\ell}}^2 \hat{\sigma}_{f_{k,\ell}}^2\bar{\mathbf{g}}_{\ell, \mathrm{L}}\bar{\mathbf{g}}_{\ell, \mathrm{L}}^{\mathrm{H}},\\
\boldsymbol{\Sigma}_{\tilde{\mathbf{h}}_{\mathrm{ul}, k}} &= \left(\boldsymbol{\Sigma}_{\bar{\mathbf{h}}_k}-\mathbf{K}_{\bar{\mathbf{h}}_k}\right) + \sum_{\ell\in \mathcal{L}_{\mathrm{L}}} |\alpha_{\mathrm{u},\ell}|^2\\
&\hspace{3ex} \times\left\{ |\hat{e}_{\mathrm{R},\ell}|^2\left(\sigma_{f_{k,\ell}}^2-\hat{\sigma}_{f_{k,\ell}}^2\right)+\sigma^2_{\mathrm{R}}\sigma_{f_{k,\ell}}^2 \right\}\bar{\mathbf{g}}_{\ell, \mathrm{L}}\bar{\mathbf{g}}_{\ell, \mathrm{L}}^{\mathrm{H}}.\nonumber
\end{align}
\par
To compute the array gain, we need the following.
\begin{align}
\mathbb{E}\left[\hat{\mathbf{h}}_{\mathrm{dl}, k}^{\rm T}\hat{\mathbf{h}}_{\mathrm{dl}, k}^{*}\right] &= \abs{\hat{e}_{\mathrm{U}, k}}^2\mathrm{Tr}\left\{\boldsymbol{\Sigma}_{\hat{\mathbf{h}}_{\mathrm{ul}, k}}\abs{\hat{\mathbf{E}}_{\mathrm{B}}}^{2}\right\},\label{eq: 1}
\end{align}
where $\abs{\hat{\mathbf{E}}_{\mathrm{B}}}^{2}$ being element-wise absolute values' squared of the diagonal symmetric matrix $\hat{\mathbf{E}}_{\mathrm{B}}$. Next, we evaluate the variance term involved in $\mathrm{BI}_{k}$.
\begin{align}
\mathrm{Var}\left(\hat{\mathbf{h}}_{\mathrm{dl}, k}^{\rm T}\hat{\mathbf{h}}_{\mathrm{dl}, k}^{*}\right)=\Elr{\abs{\hat{\mathbf{h}}_{\mathrm{dl}, k}^{\rm T}\hat{\mathbf{h}}_{\mathrm{dl}, k}^{*}}^2}-\abslr{\mathbb{E}\left[\hat{\mathbf{h}}_{\mathrm{dl}, k}^{\rm T}\hat{\mathbf{h}}_{\mathrm{dl}, k}^{*}\right]}^2.\label{eq:def_variance}
\end{align}
Based on the result\footnote{For a random vector $\mathbf{a}\sim\mathcal{CN}(\vZ_{N},\mathbf{K})$ and a matrix $\mathbf{Z}$ of compatible dimensions, $\mathbb{E}[\mathbf{a}^{H}\mathbf{Z}\mathbf{a}]=\mathrm{Tr}\left\{\mathbf{K}\mathbf{Z}\right\}$ and $\mathbb{E}[|\mathbf{a}^{H}\mathbf{Z}\mathbf{a}|^2]=|\mathrm{Tr}\left\{\mathbf{K}\mathbf{Z}\right\}|^2+\mathrm{Tr}\left\{\mathbf{K}\mathbf{Z}\mathbf{K}\mathbf{Z}^{\rm H}\right\}$.} from Isserlis' (Wick's) theorem~\cite{1918_Isserlis_theorem}, the first term equates
\begin{align}
&\Elr{\abs{\hat{\mathbf{h}}_{\mathrm{dl}, k}^{\rm T}\hat{\mathbf{h}}_{\mathrm{dl}, k}^{*}}^2}=\abs{\hat{e}_{\mathrm{U}, k}}^4\Elr{\abs{\hat{\mathbf{h}}_{\mathrm{ul}, k}^{\rm T}\abs{\hat{\mathbf{E}}_{\mathrm{B}}}^{2}\hat{\mathbf{h}}_{\mathrm{ul}, k}^{*}}^2}\\
&=\abslr{\hat{e}_{\mathrm{U}, k}}^4\!\left(\abslr{\mathrm{Tr}\left\{\boldsymbol{\Sigma}_{\hat{\mathbf{h}}_{\mathrm{ul}, k}}\abs{\hat{\mathbf{E}}_{\mathrm{B}}}^{2}\right\}}^2\!+\!{\mathrm{Tr}\left\{\left(\boldsymbol{\Sigma}_{\hat{\mathbf{h}}_{\mathrm{ul}, k}}\abs{\hat{\mathbf{E}}_{\mathrm{B}}}^2\right)^{2}\right\}}\right),\notag
\end{align}
substituting this and~\eqref{eq: 1}, on~\eqref{eq:def_variance}, we obtain the final expression for $\mathrm{BI}_{k}$ as follows:
\begin{align}
    \mathrm{BI}_k = \rho\eta_k|\hat{e}_{\mathrm{U},k}|^4\mathrm{Tr}\left\{ \left( \boldsymbol{\Sigma}_{\hat{\mathbf{h}}_{\mathrm{ul}, k}}|\hat{\mathbf{E}}_{\rm B}|^2 \right)^2 \right\}.
\end{align}
Next, upon substituting $\tilde{\mathbf{h}}_{\mathrm{dl}, k}$ from~\eqref{eq:tilde_dl_effective} and due to the mutual uncorrelatedness of the involved terms, the expectation in $\mathrm{CI}_{k}$ can be expanded and then evaluated as
\begin{align}
\Elr{\abs{\tilde{\mathbf{h}}_{\mathrm{dl}, k}^{\rm T}\hat{\mathbf{h}}_{\mathrm{dl}, k}^{*}}^2}&=\Elr{\abslr{\tilde{e}_{\mathrm{U}, k}\hat{e}_{\mathrm{U}, k}^{*}\hat{\mathbf{h}}_{\mathrm{ul}, k}^{\rm T}\hat{\mathbf{E}}_{\mathrm{B}}^{\rm T}\hat{\mathbf{E}}_{\mathrm{B}}^{*}\hat{\mathbf{h}}_{\mathrm{ul}, k}}^2}\notag\\
&+\Elr{\abslr{{e}_{\mathrm{U}, k}\hat{e}_{\mathrm{U}, k}^{*}\hat{\mathbf{h}}_{\mathrm{ul}, k}^{\rm T}\tilde{\mathbf{E}}_{\mathrm{B}}^{\rm T}\hat{\mathbf{E}}_{\mathrm{B}}^{*}\hat{\mathbf{h}}_{\mathrm{ul}, k}}^2}\notag\\
&+\Elr{\abslr{{e}_{\mathrm{U}, k}\hat{e}_{\mathrm{U}, k}^{*}\tilde{\mathbf{h}}_{\mathrm{ul}, k}^{\rm T}\hat{\mathbf{E}}_{\mathrm{B}}^{\rm T}\hat{\mathbf{E}}_{\mathrm{B}}^{*}\hat{\mathbf{h}}_{\mathrm{ul}, k}}^2}\notag\\
&+\Elr{\abslr{{e}_{\mathrm{U}, k}\hat{e}_{\mathrm{U}, k}^{*}\tilde{\mathbf{h}}_{\mathrm{ul}, k}^{\rm T}\tilde{\mathbf{E}}_{\mathrm{B}}^{\rm T}\hat{\mathbf{E}}_{\mathrm{B}}^{*}\hat{\mathbf{h}}_{\mathrm{ul}, k}}^2},\label{eq:CI_expand}
\end{align}
where the cross terms in $\mathbb{E}[\abs{\tilde{\mathbf{h}}_{\mathrm{dl}, k}^{\rm T}\hat{\mathbf{h}}_{\mathrm{dl}, k}^{*}}^2]$ vanish because of the orthogonality of the \gls{MMSE} estimate and the zero-mean property of $\tilde{\mathbf{E}}_{\rm B}$.
Now, the first term in~\eqref{eq:CI_expand} evaluates to 
\begin{align}
\mathrm{CI}_{k,1} &= \abslr{\hat{e}_{\mathrm{U}, k}}^2\sigma_{\mathrm{U}, k}^2\times\\
&\left(\abslr{\mathrm{Tr}\left\{\boldsymbol{\Sigma}_{\hat{\mathbf{h}}_{\mathrm{ul}, k}}\abs{\hat{\mathbf{E}}_{\mathrm{B}}}^{2}\right\}}^2+{\mathrm{Tr}\left\{\left(\boldsymbol{\Sigma}_{\hat{\mathbf{h}}_{\mathrm{ul}, k}}\abs{\hat{\mathbf{E}}_{\mathrm{B}}}^2\right)^{2}\right\}}\right).\notag
\end{align}
Next, the second term, denoted by $\mathrm{CI}_{k,2}$ in~\eqref{eq:CI_expand}, follows 
\begin{align}
\mathrm{CI}_{k,2} &=p_{\mathrm{U}, k}\sigma^2_{\mathrm{B}}\Bigg\{\mathrm{Tr}\left\{\hat{\mathbf{E}}_{\mathrm{B}}^{*}\boldsymbol{\Sigma}_{\hat{\mathbf{h}}_{\mathrm{ul}, k}}\odot \left(\hat{\mathbf{E}}_{\mathrm{B}}^{*}\boldsymbol{\Sigma}_{\hat{\mathbf{h}}_{\mathrm{ul}, k}}\right)^{\rm H}\right\}\notag\\
&\hspace{2ex}+\mathrm{Tr}\left\{\boldsymbol{\Sigma}_{\hat{\mathbf{h}}_{\mathrm{ul}, k}}\odot\left(\hat{\mathbf{E}}_{\mathrm{B}}^{*}\boldsymbol{\Sigma}_{\hat{\mathbf{h}}_{\mathrm{ul}, k}}\hat{\mathbf{E}}_{\mathrm{B}}^{\rm T}\right)\right\}\Bigg\},
\end{align}
where we define $p_{\mathrm{U}, k}\triangleq\abslr{\hat{e}_{\mathrm{U}, k}}^2(\abslr{\hat{e}_{\mathrm{U}, k}}^2+\sigma_{\mathrm{U}, k}^2)$.
In the last step, we use another result\footnote{For a diagonal matrix $\mathbf{C}$ whose diagonal elements are \gls{iid} random variables with zero mean and variance $\sigma^2_{\mathbf{C}}$; and for any two deterministic matrices $\mathbf{Z}_{1}$ and $\mathbf{Z}_{2}$ of compatible dimensions, it holds that $\mathbb{E}[|\mathrm{Tr}\left\{\mathbf{C}\mathbf{Z}_{1}\right\}|^2]=\sigma^2_{\mathbf{C}}\mathrm{Tr}\left\{\mathbf{Z}_{1}\odot \mathbf{Z}_{1}^{\rm H}\right\}$ and $\Elr{\mathrm{Tr}\left\{\mathbf{C}^{\rm H}\mathbf{Z}_{1}\mathbf{C}\mathbf{Z}_{2}\right\}}=\sigma^2_{\mathbf{C}}\mathrm{Tr}\left\{\mathbf{Z}_{1}\odot \mathbf{Z}_{2}^{\rm T}\right\}$.
} from Isserlis' (Wick's) theorem~\cite{1918_Isserlis_theorem}.
Then, we evaluate the third term, denoted by $\mathrm{CI}_{k,3}$ in~\eqref{eq:CI_expand}, as
\begin{align}
\mathrm{CI}_{k,3}&=p_{\mathrm{U}, k}\mathrm{Tr}\left\{\boldsymbol{\Sigma}_{\tilde{\mathbf{h}}_{\mathrm{ul}, k}}\abs{\hat{\mathbf{E}}_{\mathrm{B}}}^{2}\boldsymbol{\Sigma}_{\hat{\mathbf{h}}_{\mathrm{ul}, k}}\abs{\hat{\mathbf{E}}_{\mathrm{B}}}^{2}\right\}.
\end{align}
The fourth term, denoted by $\mathrm{CI}_{k,4}$, in~\eqref{eq:CI_expand}, is computed as
\begin{align}
\mathrm{CI}_{k,4}&= p_{\mathrm{U}, k}\sigma^2_{\mathrm{B}}\mathrm{Tr}\left\{\boldsymbol{\Sigma}_{\tilde{\mathbf{h}}_{\mathrm{ul}, k}}\odot\left(\hat{\mathbf{E}}_{\mathrm{B}}^{*}\boldsymbol{\Sigma}_{\hat{\mathbf{h}}_{\mathrm{ul}, k}}\hat{\mathbf{E}}_{\mathrm{B}}^{\rm T}\right)\right\}.
\end{align}
Combining $\left\{\mathrm{CI}_{k, i}\right\}_{i=1}^{4}$, we obtain the final expression for the interference due to calibration error at the $k$-th \gls{UE} as $\mathrm{CI}_k = \rho\eta_k\sum_{i=1}^4\mathrm{CI}_{k,i}$.
Finally, we evaluate the multi-\gls{UE} interference. We first write 
\begin{align}
\mathbf{h}_{\mathrm{dl}, k}^{\rm T}\hat{\mathbf{h}}_{\mathrm{dl}, n}^{*}&=\hat{\mathbf{h}}_{\mathrm{dl}, k}^{\rm T}\hat{\mathbf{h}}_{\mathrm{dl}, n}^{*}+\tilde{\mathbf{h}}_{\mathrm{dl}, k}^{\rm T}\hat{\mathbf{h}}_{\mathrm{dl}, n}^{*}\\
&=\hat{e}_{\mathrm{U}, k}\hat{e}_{\mathrm{U}, n}\hat{\mathbf{h}}_{\mathrm{ul}, k}^{\rm T}\hat{\mathbf{E}}_{\mathrm{B}}\hat{\mathbf{E}}_{\mathrm{B}}^{*}\hat{\mathbf{h}}_{\mathrm{ul}, n}+\hat{e}_{\mathrm{U}, n}^{*}\tilde{\mathbf{h}}_{\mathrm{dl}, k}^{\rm T}\hat{\mathbf{E}}_{\mathrm{B}}^{*}\hat{\mathbf{h}}_{\mathrm{ul}, n}.\nonumber
\end{align}
From the independence between $\hat{\mathbf{h}}_{\mathrm{dl}, k}$ and $\tilde{\mathbf{h}}_{\mathrm{dl}, k}$, the expectation of $\mathrm{MI}_k$ in \eqref{eq:def_MIk} can be rewritten as
\begin{align}
  \label{eq:MI_pow}
  \mathbb{E}\left[ \left| \mathbf{h}_{\mathrm{dl}, k}^{\mathrm{T}}\hat{\mathbf{h}}_{\mathrm{dl}, n}^\ast \right|^2 \right] = &|\hat{e}_{\mathrm{U}, k}|^2|\hat{e}_{\mathrm{U}, n}|^2\mathbb{E}\left[ \left| \hat{\mathbf{h}}_{\mathrm{ul}, k}^{\rm T}\hat{\mathbf{E}}_{\mathrm{B}}\hat{\mathbf{E}}_{\mathrm{B}}^{*}\hat{\mathbf{h}}_{\mathrm{ul}, n} \right|^2 \right]\nonumber\\
  &+ |\hat{e}_{\mathrm{U}, n}|^2\mathbb{E}\left[ \left| \tilde{\mathbf{h}}_{\mathrm{dl}, k}^{\rm T}\hat{\mathbf{E}}_{\mathrm{B}}^{*}\hat{\mathbf{h}}_{\mathrm{ul}, n} \right|^2 \right].
\end{align}
Then, we can show that
\begin{align}
\Elr{\abslr{\hat{\mathbf{h}}_{\mathrm{ul}, k}^{\rm T}\hat{\mathbf{E}}_{\mathrm{B}}\hat{\mathbf{E}}_{\mathrm{B}}^{*}\hat{\mathbf{h}}_{\mathrm{ul}, n}}^2}=\mathrm{Tr}\left\{\boldsymbol{\Sigma}_{\hat{\mathbf{h}}_{\mathrm{ul}, k}}\abs{\hat{\mathbf{E}}_{\mathrm{B}}}^{2}\boldsymbol{\Sigma}_{\hat{\mathbf{h}}_{\mathrm{ul}, n}}\abs{\hat{\mathbf{E}}_{\mathrm{B}}}^{2}\right\}.
\end{align} 
For the power of the second term, we again substitute $\tilde{\mathbf{h}}_{\mathrm{dl}, k}$ from~\eqref{eq:tilde_dl_effective}. This can be computed similarly to the terms involved in $\mathrm{CI}_{k}$. The final expression is presented below.
\begin{align}
&\Elr{\abslr{\tilde{\mathbf{h}}_{\mathrm{dl}, k}^{\rm T}\hat{\mathbf{E}}_{\mathrm{B}}^{*}\hat{\mathbf{h}}_{\mathrm{ul}, n}}^2}=\sigma^2_{\mathrm{U}, k}\mathrm{Tr}\left\{\boldsymbol{\Sigma}_{\hat{\mathbf{h}}_{\mathrm{ul}, k}}\abs{\hat{\mathbf{E}}_{\mathrm{B}}}^{2}\boldsymbol{\Sigma}_{\hat{\mathbf{h}}_{\mathrm{ul}, n}}\abs{\hat{\mathbf{E}}_{\mathrm{B}}}^{2}\right\}\nonumber\\
&+\left(\abslr{\hat{e}_{\mathrm{U}, k}}^2+\sigma_{\mathrm{U}, k}^2\right)\mathrm{Tr}\left\{\boldsymbol{\Sigma}_{\tilde{\mathbf{h}}_{\mathrm{ul}, k}}\abs{\hat{\mathbf{E}}_{\mathrm{B}}}^{2}\boldsymbol{\Sigma}_{\hat{\mathbf{h}}_{\mathrm{ul}, n}}\abs{\hat{\mathbf{E}}_{\mathrm{B}}}^{2}\right\}\notag\\
&+\left(\abslr{\hat{e}_{\mathrm{U}, k}}^2+\sigma_{\mathrm{U}, k}^2\right)\sigma_{\mathrm{B}}^2\mathrm{Tr}\left\{\!\left(\hat{\mathbf{E}}_{\mathrm{B}}^{*}\boldsymbol{\Sigma}_{\hat{\mathbf{h}}_{\mathrm{ul}, n}}\hat{\mathbf{E}}_{\mathrm{B}}^{\rm T}\right)\!\odot\!\boldsymbol{\Sigma}_{\tilde{\mathbf{h}}_{\mathrm{ul}, k}}\!\right\}\notag\\
&+\left(\abslr{\hat{e}_{\mathrm{U}, k}}^2+\sigma_{\mathrm{U}, k}^2\right)\sigma_{\mathrm{B}}^2\mathrm{Tr}\left\{\!\left(\hat{\mathbf{E}}_{\mathrm{B}}^{*}\boldsymbol{\Sigma}_{\hat{\mathbf{h}}_{\mathrm{ul}, n}}\hat{\mathbf{E}}_{\mathrm{B}}^{\rm T}\right)\!\odot\!\boldsymbol{\Sigma}_{\hat{\mathbf{h}}_{\mathrm{ul}, k}}\!\right\}.
\end{align}
Here, cross terms of $\E{\abs{\tilde{\mathbf{h}}_{\mathrm{dl}, k}^{\rm T}\hat{\mathbf{E}}_{\mathrm{B}}^{*}\hat{\mathbf{h}}_{\mathrm{ul}, n}}^2}$ also evaluate to zero due to the orthogonality of the \ac{MMSE} estimate and the zero-mean property of $\tilde{\mathbf{E}}_{\rm B}$.
Combining these, we obtain the multi-\gls{UE} interference. Then, with some algebra, we obtain the final expression corresponding to the direct channel and \ac{LoS} channel, such as $\mu_{kn}^{\mathrm{D}}$ and $\mu_{kn}^{\mathrm{L}}$ in~\Cref{tab:variable}. 
\subsubsection{NLoS Repeater Components}
\label{app:SINR_NLoS}
For repeaters without a \ac{LoS} channel to the BS, the expectations can be expressed in the same form as in the case with a \ac{LoS} path.
According to \eqref{eq:def_Kg}, the array gain can be calculated as follows:
\begin{align}
\label{eq:desire_expectation}
  &\mathbb{E}\left[\hat{\mathbf{h}}_{\mathrm{dl}, k}^{\rm T}\hat{\mathbf{h}}_{\mathrm{dl}, k}^{*}\right]
  \!=\! |\hat{e}_{\mathrm{U}, k}|^2\!\left( \mathrm{Tr}\left\{ \mathbf{K}_{\bar{\mathbf{h}}_{k}}|\hat{\mathbf{E}}_{\rm B}|^2 \right\} \!+\! \mathrm{Tr}\left\{ \hat{\mathbf{K}}^{\rm est}_{\bar{\mathbf{g}}_{k}}|\hat{\mathbf{E}}_{\rm B}|^2 \right\} \right)
\end{align}
Next, we calculate the variance written in \eqref{eq:def_variance}.
The first term of variance in \eqref{eq:def_variance} with \ac{NLoS} repeaters can be expressed as:
\begin{align}
  &\mathbb{E}\left[ \left| \hat{\mathbf{h}}_{\mathrm{dl}, k}^{\rm T}\hat{\mathbf{h}}_{\mathrm{dl}, k}^{*} \right|^2 \right] = |\hat{e}_{\mathrm{U},k}|^4 \mathbb{E}\left[ \left| \hat{\mathbf{h}}_{\mathrm{ul}, k}^{\rm H}|\hat{\mathbf{E}}_{\rm B}|^2\hat{\mathbf{h}}_{\mathrm{ul}, k} \right|^2 \right],
\end{align}
where
\begin{align}
  \label{eq:desire_4thMoment}
  &\mathbb{E}\left[ \left| \hat{\mathbf{h}}_{\mathrm{ul}, k}^{\rm H}|\hat{\mathbf{E}}_{\rm B}|^2\hat{\mathbf{h}}_{\mathrm{ul}, k} \right|^2 \right] = \mathbb{E}\left[ \left| \hat{\bar{\mathbf{h}}}_{k}^{\mathrm{H}}|\hat{\mathbf{E}}_{\rm B}|^2\hat{\bar{\mathbf{h}}}_{k}^{\mathrm{H}} \right|^2 \right]\nonumber\\
  &+ 2 \mathbb{E}\left[ \left| \hat{\bar{\mathbf{h}}}_{k}^{\mathrm{H}}|\hat{\mathbf{E}}_{\rm B}|^2\left( \sum_{\ell=1}^L\hat{e}_{\mathrm{R},\ell}\hat{\bar{f}}_{k,\ell}\hat{\bar{\mathbf{g}}}_{\ell} \right) \right|^2 \right]\nonumber\\
  &+\mathbb{E}\left[ \left| \left( \sum_{\ell=1}^L\hat{e}_{\mathrm{R},\ell}\hat{\bar{f}}_{k,\ell}\hat{\bar{\mathbf{g}}}_{\ell} \right)^{\mathrm{H}}|\hat{\mathbf{E}}_{\rm B}|^2\left( \sum_{m=1}^L\hat{e}_{\mathrm{R},m}\hat{\bar{f}}_{k,m}\hat{\bar{\mathbf{g}}}_{m} \right) \right|^2 \right]\nonumber\\
  &+ 2\mathbb{E}\left[ \left\{ \left( \sum_{\ell=1}^L\hat{e}_{\mathrm{R},\ell}\hat{\bar{f}}_{k,\ell}\hat{\bar{\mathbf{g}}}_{\ell} \right)^{\mathrm{H}}|\hat{\mathbf{E}}_{\rm B}|^2\left( \sum_{\ell=1}^L\hat{e}_{\mathrm{R},\ell}\hat{\bar{f}}_{k,\ell}\hat{\bar{\mathbf{g}}}_{\ell} \right) \right\}^{\mathrm{H}}\right. \nonumber\\
  &\hspace{7ex}\left.\times \left( \hat{\bar{\mathbf{h}}}_{k}^{\mathrm{H}}|\hat{\mathbf{E}}_{\rm B}|^2\hat{\bar{\mathbf{h}}}_{k} \right)\right].
\end{align}
Here, the other cross terms except for the last term of \eqref{eq:desire_4thMoment} vanish due to the circular symmetric nature of $\hat{\bar{f}}_{ k, \ell}$ and the zero mean property of channels.
By substituting this and~\eqref{eq:desire_expectation}, on~\eqref{eq:def_variance}, we obtain the final expression for $\mathrm{BI}_{k}$.
Next, we calculate $\mathrm{CI}_k$, which can be expressed as \eqref{eq:CI_expand}.
Now, the first term in~\eqref{eq:CI_expand} evaluates to $\mathrm{CI}_{k,1} = \abslr{\hat{e}_{\mathrm{U}, k}}^2\sigma_{\mathrm{U}, k}^2\mathbb{E}\left[ \left| \hat{\mathbf{h}}_{\mathrm{ul}, k}^{\rm H}|\hat{\mathbf{E}}_{\rm B}|^2\hat{\mathbf{h}}_{\mathrm{ul}, k} \right|^2 \right],$ 
where the expectation can be calculated in the same manner as \eqref{eq:desire_4thMoment} and the closed-form expression can be obtained via Isserlis' (Wick's) theorem~\cite{1918_Isserlis_theorem}.
Next, the second term, denoted by $\mathrm{CI}_{k,2}$ in~\eqref{eq:CI_expand}, follows $\mathrm{CI}_{k,2} = p_{\mathrm{U}, k}\mathbb{E}\left[ \left| \hat{\mathbf{h}}_{\mathrm{ul}, k}^{\rm H}\tilde{\mathbf{E}}_{\mathrm{B}}^{\rm H}\hat{\mathbf{E}}_{\mathrm{B}}\hat{\mathbf{h}}_{\mathrm{ul}, k} \right|^2 \right],$
where we define $p_{\mathrm{U}, k}\triangleq\abslr{\hat{e}_{\mathrm{U}, k}}^2(\abslr{\hat{e}_{\mathrm{U}, k}}^2+\sigma_{\mathrm{U}, k}^2)$.
The closed-form expression of the expectation can be easily obtained to replace $|\hat{\mathbf{E}}_{\mathrm{B}}|^2$ in \eqref{eq:desire_4thMoment} into $\tilde{\mathbf{E}}_{\mathrm{B}}^{\rm H}\hat{\mathbf{E}}_{\mathrm{B}}$.
Then, we evaluate the third term, denoted by $\mathrm{CI}_{k,3}$ in~\eqref{eq:CI_expand}, as $\mathrm{CI}_{k,3} = p_{\mathrm{U}, k}\mathbb{E}\left[ \left|\tilde{\mathbf{h}}_{\mathrm{ul}, k}^{\rm T}\abs{\hat{\mathbf{E}}_{\mathrm{B}}}^{2}\hat{\mathbf{h}}_{\mathrm{ul}, k}\right|^2 \right].$
Here, we can obtain the closed-form expression of the expectation in the above equation from the independence between $f_{k,\ell}$ and $f_{k,\ell^\prime}, \forall \ell\neq \ell^\prime$ and using Result \ref{res:5}.
Similarly, the fourth term, denoted by $\mathrm{CI}_{k,4}$, in~\eqref{eq:CI_expand}, is computed as $\mathrm{CI}_{k,4} = p_{\mathrm{U}, k}\mathbb{E}\left[ \left| \tilde{\mathbf{h}}_{\mathrm{ul}, k}^{\rm T}\tilde{\mathbf{E}}_{\mathrm{B}}^{\rm H}\hat{\mathbf{E}}_{\mathrm{B}}\hat{\mathbf{h}}_{\mathrm{ul}, k} \right|^2 \right]$,
where the expectation can be calculated by a similar manner in case of $\mathrm{CI}_{k,3}$.
Combining $\left\{\mathrm{CI}_{k, i}\right\}_{i=1}^{4}$, we obtain the final expression for the interference due to calibration error at the $k$-th \gls{UE}.
Finally, we evaluate the multi-\gls{UE} interference. 
The first term of \eqref{eq:MI_pow} can be calculated similarly to \eqref{eq:desire_4thMoment}.
For the power of the second term, we again substitute $\tilde{\mathbf{h}}_{\mathrm{dl}, k}$ from~\eqref{eq:tilde_dl_effective}. This can be computed similarly to the terms involved in $\mathrm{CI}_{k}$.
From the above expressions, we obtain the multi-\gls{UE} interference.
\par
\begin{figure*}[t]
    \centering
    \begin{subfigure}{0.3\linewidth}
        \centering
        \includegraphics[width=\linewidth]{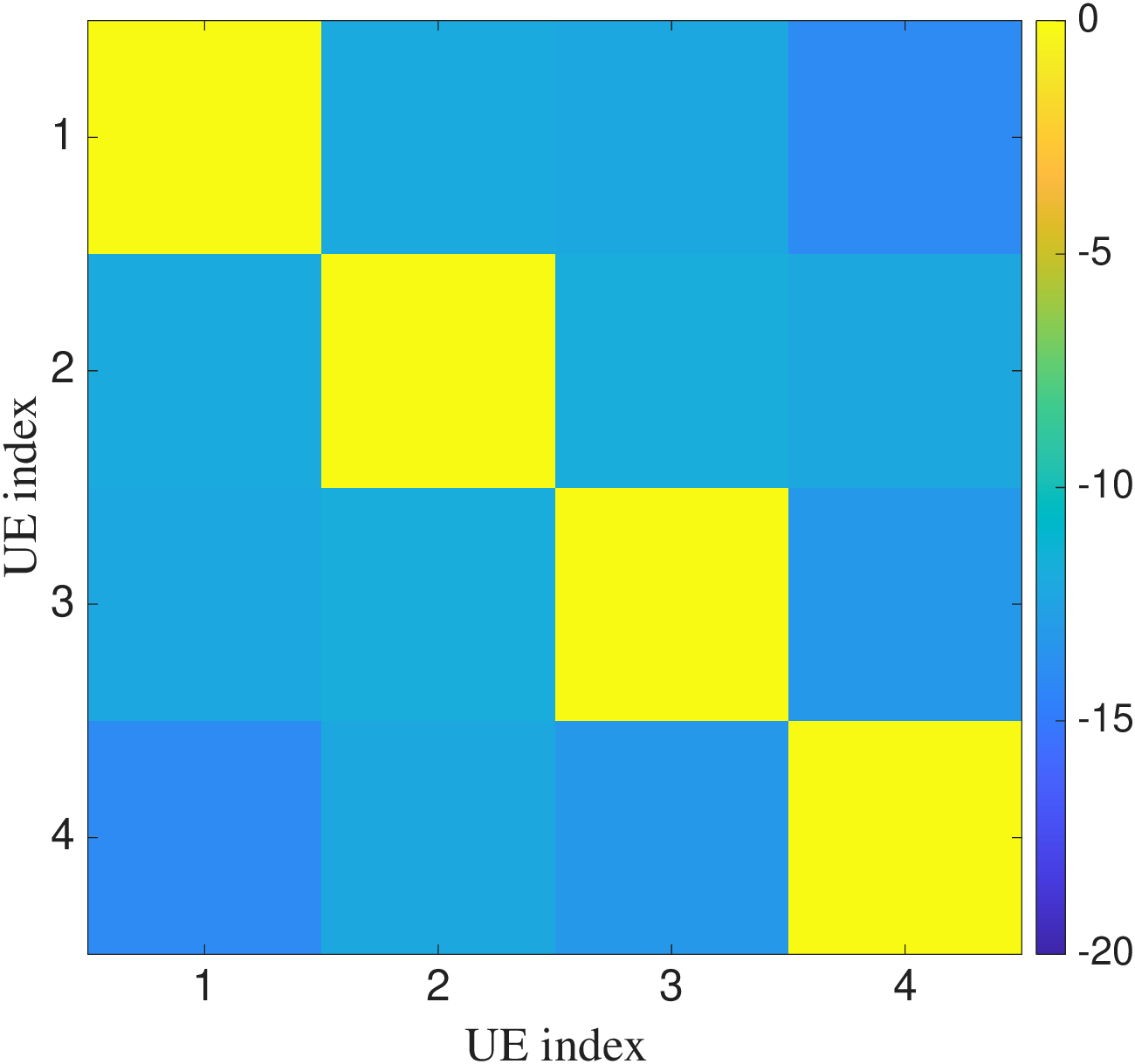}
        \caption{$N=16$}
        \label{fig:heatmap_16}
    \end{subfigure}
    \hfill
    \begin{subfigure}{0.3\linewidth}
        \centering
        \includegraphics[width=\linewidth]{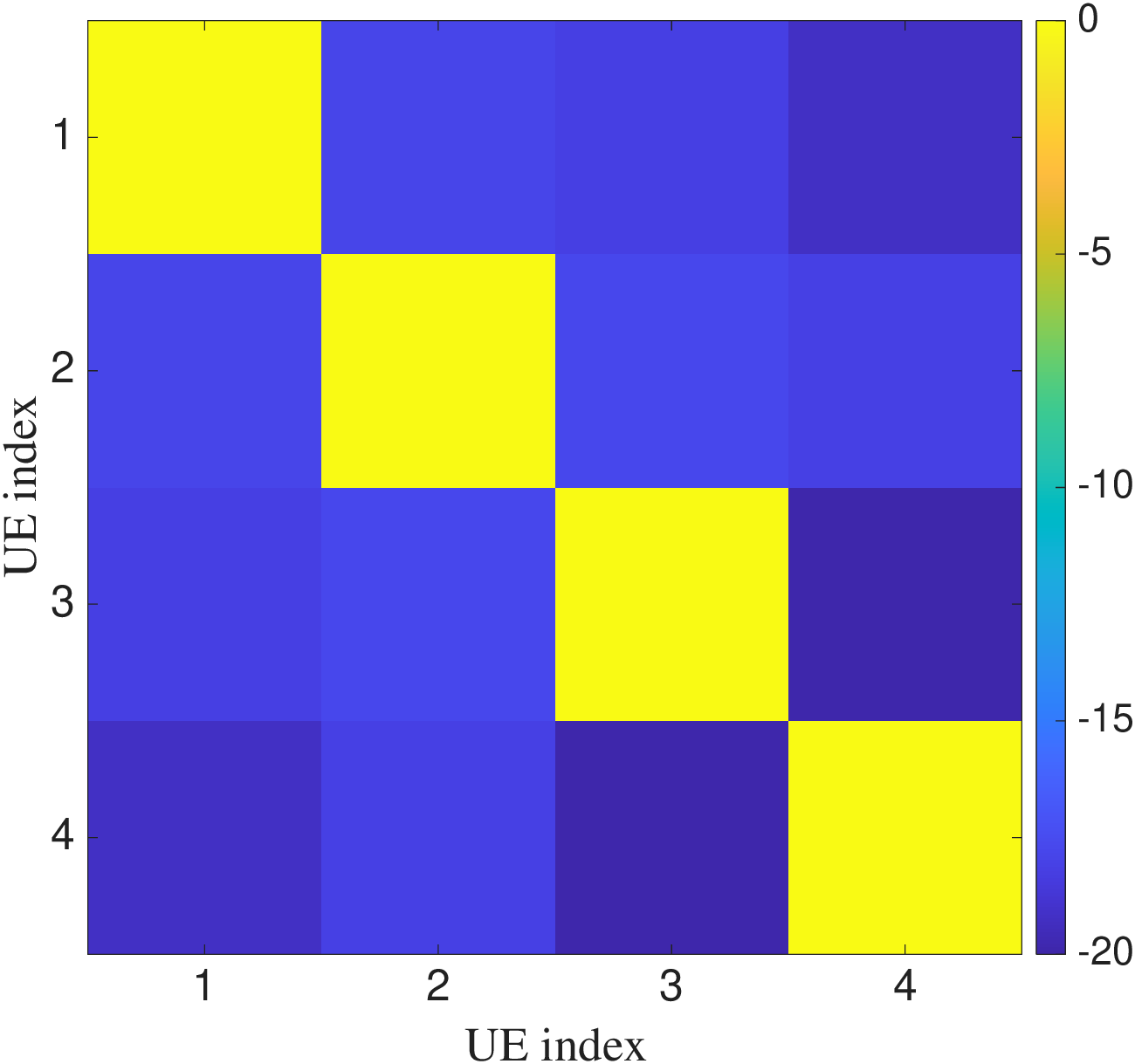}
        \caption{$N=64$}
        \label{fig:heatmap_64}
    \end{subfigure}
    \hfill
    \begin{subfigure}{0.3\linewidth}
        \centering
        \includegraphics[width=\linewidth]{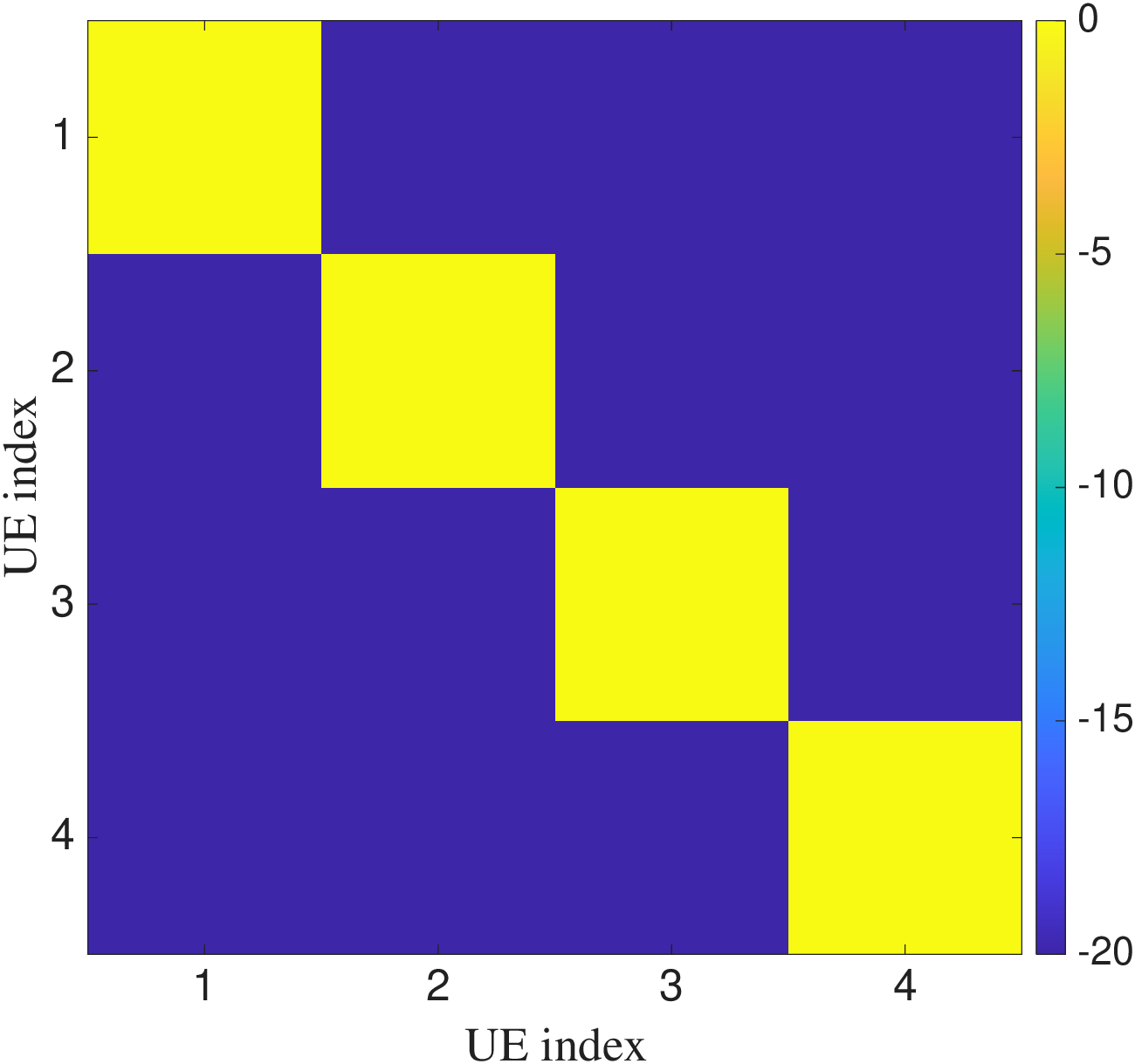}
        \caption{$N=256$}
        \label{fig:heatmap_256}
    \end{subfigure}
    \caption{Heatmaps of the normalized power of $\hat{\mathbf{H}}_{\mathrm{dl}}^{\rm T}\hat{\mathbf{H}}^{\ast}_{\mathrm{dl}}$.}
    \label{fig:heatmap_ZF}
\end{figure*}

We note that since both the \ac{LoS} and \ac{NLoS} components include the term corresponding to the direct BS–UE channel, the \ac{SINR} is obtained by eliminating the overlapping component.
Finally, combining the closed-form expression corresponding to \ac{LoS} and \ac{NLoS} repeaters, provided in Appendix~\ref{app:SINR_LoS} and \ref{app:SINR_NLoS}, we obtain the \gls{SINR} in~\cref{thm:SINR_general}.
Here, the auxiliary variables for the derived \ac{SINR} are summarized in Table \ref{tab:variable}.
\begin{table*}[t]
\caption{Auxiliary variables in the Closed-Form SINR Expressions}
\label{tab:variable}
\centering
\footnotesize
\renewcommand{\arraystretch}{1.8} 
\begin{tabular}{l}
\toprule
\textbf{Common variables:}\quad $\delta_{nk} = \eta_{n}(\sigma_{\mathrm{U}, k}^2 + |\hat{e}_{\mathrm{U}, k}|^2)|\hat{e}_{\mathrm{U}, n}|^2$,\quad $\dot{\delta}_{nk} = \eta_{n}\sigma_{\mathrm{U}, k}^2|\hat{e}_{\mathrm{U}, n}|^2$\\
\textbf{Direct Channel:}\\
$\mu_{kn}^{\mathrm{D}} = \mathrm{Tr}\left\{\boldsymbol{\Sigma}_{\bar{\mathbf{h}}_{k}}|\hat{\mathbf{E}}_{\mathrm{B}}|^{2}\mathbf{K}_{\bar{\mathbf{h}}_n}|\hat{\mathbf{E}}_{\mathrm{B}}|^{2}\right\}$, $\xi_{kn}^{\mathrm{D}} = \mathrm{Tr}\left\{\left(\hat{\mathbf{E}}_{\mathrm{B}}^{*}\mathbf{K}_{\bar{\mathbf{h}}_n}\hat{\mathbf{E}}_{\mathrm{B}}^{\rm T}\right)\odot\boldsymbol{\Sigma}_{\bar{\mathbf{h}}_{k}}^{\mathrm{T}}\right\}$, $\dot{\xi}_{kk}^{\mathrm{D}} = \mathrm{Tr}\left\{\hat{\mathbf{E}}_{\mathrm{B}}^{*}\mathbf{K}_{\bar{\mathbf{h}}_k}\odot \left(\hat{\mathbf{E}}_{\mathrm{B}}^{*}\mathbf{K}_{\bar{\mathbf{h}}_k}\right)^{\rm H}\right\}$, $\nu_{kk}^{\mathrm{D}} = \left| \mathrm{Tr}\left\{\mathbf{K}_{\bar{\mathbf{h}}_k}|\hat{\mathbf{E}}_{\mathrm{B}}|^{2}\right\}\right|^2$\\
\textbf{LoS Repeaters:}\\
$\mu_{kn}^{\mathrm{L}} = \mathrm{Tr}\left\{\boldsymbol{\Sigma}_{\bar{\mathbf{h}}_{k}}|\hat{\mathbf{E}}_{\mathrm{B}}|^{2}{\hat{\mathbf{G}}}_{n}^{\rm est}|\hat{\mathbf{E}}_{\mathrm{B}}|^{2}\right\} + \mathrm{Tr}\left\{{\bar{\mathbf{G}}}_{k}^{\rm sum}|\hat{\mathbf{E}}_{\mathrm{B}}|^{2}\left( \mathbf{K}_{\bar{\mathbf{h}}_n} + {\hat{\mathbf{G}}}_{n}^{\rm est} \right)|\hat{\mathbf{E}}_{\mathrm{B}}|^{2}\right\}$\\
$\xi_{kn}^{\mathrm{L}} = \mathrm{Tr}\left\{\left(\hat{\mathbf{E}}_{\mathrm{B}}^{*}\mathbf{K}_{\bar{\mathbf{h}}_n}\hat{\mathbf{E}}_{\mathrm{B}}^{\rm T}\right)\odot({\bar{\mathbf{G}}}_{k}^{\rm sum})^{\mathrm{T}}\right\} + \mathrm{Tr}\left\{\left(\hat{\mathbf{E}}_{\mathrm{B}}^{*}{\hat{\mathbf{G}}}_{n}^{\rm est}\hat{\mathbf{E}}_{\mathrm{B}}^{\rm T}\right)\odot\left( \boldsymbol{\Sigma}_{\bar{\mathbf{h}}_{k}} + {\bar{\mathbf{G}}}_{k}^{\rm sum} \right)^{\mathrm{T}}\right\}$\\
$\dot{\xi}_{kk}^{\mathrm{L}} = \mathrm{Tr}\left\{\hat{\mathbf{E}}_{\mathrm{B}}^{*}\mathbf{K}_{\bar{\mathbf{h}}_k}\odot \left(\hat{\mathbf{E}}_{\mathrm{B}}^{*}{\hat{\mathbf{G}}}_{k}^{\rm est} \right)^{\rm H}\right\}+ \mathrm{Tr}\left\{\hat{\mathbf{E}}_{\mathrm{B}}^{*}{\hat{\mathbf{G}}}_{k}^{\rm est}\odot \left(\hat{\mathbf{E}}_{\mathrm{B}}^{*}\left( \mathbf{K}_{\bar{\mathbf{h}}_k} + {\hat{\mathbf{G}}}_{k}^{\rm est} \right)\right)^{\rm H}\right\}$\\
$\nu_{kk}^{\mathrm{L}} = 2\mathrm{Tr}\left\{\mathbf{K}_{\bar{\mathbf{h}}_k}|\hat{\mathbf{E}}_{\mathrm{B}}|^{2}\right\}\mathrm{Tr}\left\{{\hat{\mathbf{G}}}_{k}^{\rm est}|\hat{\mathbf{E}}_{\mathrm{B}}|^{2}\right\} +  \left|\mathrm{Tr}\left\{{\hat{\mathbf{G}}}_{k}^{\rm est}|\hat{\mathbf{E}}_{\mathrm{B}}|^{2}\right\}\right|^2$\\
\textbf{NLoS Repeaters:}\\
$\xi_{nk}^{\mathrm{N}} = \mathrm{Tr}\left\{ \left( \hat{\mathbf{E}}_{\mathrm{B}}(\mathbf{K}_{\bar{\mathbf{h}}_n} + \hat{\mathbf{K}}_{\bar{\mathbf{g}}_n}^{\rm est})\hat{\mathbf{E}}_{\mathrm{B}}^{\mathrm{H}} \right)\odot (\bar{\boldsymbol{\Sigma}}^{\rm sum}_{\bar{\mathbf{g}}_k})^{\rm T} \right\}+ \mathrm{Tr}\left\{ \left( \hat{\mathbf{E}}_{\mathrm{B}}\hat{\mathbf{K}}_{\bar{\mathbf{g}}_n}^{\rm est}\hat{\mathbf{E}}_{\mathrm{B}}^{\mathrm{H}} \right)\odot  \boldsymbol{\Sigma}_{\bar{\mathbf{h}}_{k}}^{\rm T} \right\}+ \sum_{\ell\in\mathcal{L}_{\mathrm{N}}} \mathrm{Tr}\left\{ \left( \hat{\mathbf{E}}_{\mathrm{B}}{\hat{\mathbf{K}}}^{\rm est}_{\bar{\mathbf{g}}_{n, \ell}} \right) \odot \left( \hat{\mathbf{E}}_{\mathrm{B}}({\bar{\mathbf{K}}}_{\bar{\mathbf{g}}_{k, \ell}}^{\rm sum} + {\hat{\mathbf{K}}}_{\bar{\mathbf{g}}_{k, \ell}}^{\rm err}) \right)^{\mathrm{H}} \right\} $\\
$\dot{\xi}_{kk}^{\mathrm{N}} = \mathrm{Tr}\left\{ \left( \hat{\mathbf{E}}_{\mathrm{B}}\hat{\mathbf{K}}^{\rm est}_{\bar{\mathbf{g}}_{k}} \right) \odot \left( \hat{\mathbf{E}}_{\mathrm{B}}\hat{\mathbf{K}}^{\rm est}_{\bar{\mathbf{g}}_{k}} \right)^{\mathrm{H}} \right\} + \sum_{\ell\in\mathcal{L}_{\mathrm{N}}} \mathrm{Tr}\left\{ \left( \hat{\mathbf{E}}_{\mathrm{B}}\hat{\mathbf{K}}^{\rm est}_{\bar{\mathbf{g}}_{k, \ell}}\hat{\mathbf{E}}_{\mathrm{B}}^{\mathrm{H}} \right) \odot ({\hat{\boldsymbol{\Sigma}}}^{\rm sum}_{\bar{\mathbf{g}}_{k,\ell}})^{\mathrm{T}} \right\}$\\
$\check{\xi}_{nk}^{\mathrm{N}} = \sum_{\ell\in\mathcal{L}_{\mathrm{N}}} \mathrm{Tr}\left\{ \left( \hat{\mathbf{E}}_{\mathrm{B}}\hat{\mathbf{K}}^{\rm est}_{\bar{\mathbf{g}}_{n, \ell}}\hat{\mathbf{E}}_{\mathrm{B}}^{\mathrm{H}} \right) \odot ({\hat{\mathbf{K}}}^{\rm err}_{\bar{\mathbf{g}}_{k,\ell}})^{\mathrm{T}} \right\}$\\
$\mu_{nk}^{\mathrm{N}} = \mathrm{Tr}\left\{ |\hat{\mathbf{E}}_{\rm B}|^2\left( \mathbf{K}_{\bar{\mathbf{h}}_n}+\hat{\mathbf{K}}_{\bar{\mathbf{g}}_n}^{\rm est} \right) |\hat{\mathbf{E}}_{\rm B}|^2 {\bar{\boldsymbol{\Sigma}}}^{\rm sum}_{\bar{\mathbf{g}}_k} \right\} + \mathrm{Tr}\left\{ |\hat{\mathbf{E}}_{\rm B}|^2\hat{\mathbf{K}}_{\bar{\mathbf{g}}_n}^{\rm est} |\hat{\mathbf{E}}_{\rm B}|^2 \boldsymbol{\Sigma}_{\bar{\mathbf{h}}_k} \right\} + \sum_{\ell\in\mathcal{L}_{\mathrm{N}}} \mathrm{Tr}\left\{ {\bar{\mathbf{K}}}^{\rm sum}_{\bar{\mathbf{g}}_{k,\ell}}|\hat{\mathbf{E}}_{\rm B}|^2 \right\}\mathrm{Tr}\left\{ \hat{\mathbf{K}}^{\rm est}_{\bar{\mathbf{g}}_{n,\ell}} |\hat{\mathbf{E}}_{\rm B}|^2 \right\}$\\
$\dot{\mu}_{kk}^{\mathrm{N}} = \sum_{\ell\in\mathcal{L}_{\mathrm{N}}} \mathrm{Tr}\left\{ |\hat{\mathbf{E}}_{\rm B}|^2\hat{\mathbf{K}}^{\rm est}_{\bar{\mathbf{g}}_{k,\ell}}|\hat{\mathbf{E}}_{\rm B}|^2{\hat{\boldsymbol{\Sigma}}}^{\rm sum}_{\bar{\mathbf{g}}_{k, \ell}}  \right\}$\\
$\check{\mu}_{nk}^{\mathrm{N}} = \sum_{\ell\in\mathcal{L}_{\mathrm{N}}} \mathrm{Tr}\left\{ {\hat{\mathbf{K}}}^{\rm err}_{\bar{\mathbf{g}}_{k,\ell}} |\hat{\mathbf{E}}_{\rm B}|^2 \right\}\mathrm{Tr}\left\{ \hat{\mathbf{K}}^{\rm est}_{\bar{\mathbf{g}}_{n,\ell}} |\hat{\mathbf{E}}_{\rm B}|^2 \right\} + \mathrm{Tr}\left\{ \hat{\mathbf{K}}^{\rm est}_{\bar{\mathbf{g}}_{n,\ell}} |\hat{\mathbf{E}}_{\rm B}|^2{\hat{\mathbf{K}}}_{\bar{\mathbf{g}}_{k,\ell}}^{\rm err} |\hat{\mathbf{E}}_{\rm B}|^2 \right\}$\\
$\nu_{kk}^{\mathrm{N}} = \left| \mathrm{Tr}\left\{ \hat{\mathbf{K}}_{\bar{\mathbf{g}}_k}^{\rm est}|\hat{\mathbf{E}}_{\rm B}|^2 \right\} \right|^2 + \sum_{\ell\in\mathcal{L}_{\mathrm{N}}} 2\mathrm{Tr}\left\{ \left( \hat{\mathbf{K}}^{\rm est}_{\bar{\mathbf{g}}_{k,\ell}} + \mathbf{K}_{\bar{\mathbf{h}}_{k}} \right)|\hat{\mathbf{E}}_{\rm B}|^2 \right\}\mathrm{Tr}\left\{ \hat{\mathbf{K}}^{\rm est}_{\bar{\mathbf{g}}_{k,\ell}} |\hat{\mathbf{E}}_{\rm B}|^2 \right\}$\\
\textbf{Auxiliary Variables:}\\
$\hat{\mathbf{G}}_k^{\rm est} = \sum_{\ell\in\mathcal{L}_{\rm L}} |\alpha_{\mathrm{u},\ell}|^2|\hat{e}_{\mathrm{R},\ell}|^2 \hat{\sigma}_{f_{k,\ell}}^2\mathbf{g}_{\ell, \mathrm{L}}\mathbf{g}_{\ell, \mathrm{L}}^{\mathrm{H}}$,\quad $\bar{\mathbf{G}}^{\rm sum}_k = \sum_{\ell\in \mathcal{L}_{\mathrm{L}}} |\alpha_{\mathrm{u},\ell}|^2\left( |\hat{e}_{\mathrm{R},\ell}|^2+\sigma^2_{\mathrm{R}} \right)\sigma_{f_{k,\ell}}^2\mathbf{g}_{\ell, \mathrm{L}}\mathbf{g}_{\ell, \mathrm{L}}^{\mathrm{H}}$\\
$\hat{\mathbf{K}}^{\rm est}_k = \sum_{\ell\in\mathcal{L}_{\rm N}}\hat{\mathbf{K}}^{\rm est}_{k,\ell} = \sum_{\ell\in \mathcal{L}_{\mathrm{N}}}|\alpha_{\mathrm{u},\ell}|^2|\hat{e}_{\mathrm{R},\ell}|^2 \hat{\sigma}_{f_{k,\ell}}^2\mathbf{K}_{\bar{\mathbf{g}}_{\ell}},\quad
\bar{\mathbf{K}}^{\rm sum}_k = \sum_{\ell\in\mathcal{L}_{\rm N}}\bar{\mathbf{K}}^{\rm sum}_{k,\ell} = \sum_{\ell\in \mathcal{L}_{\mathrm{N}}} |\alpha_{\mathrm{u},\ell}|^2\left( |\hat{e}_{\mathrm{R},\ell}|^2+\sigma^2_{\mathrm{R}} \right)\sigma_{f_{k,\ell}}^2\mathbf{K}_{\bar{\mathbf{g}}_{\ell}}$\\
$\hat{\mathbf{K}}^{\rm err}_k = \sum_{\ell\in\mathcal{L}_{\rm N}}\hat{\mathbf{K}}^{\rm err}_{k,\ell} = \sum_{\ell\in \mathcal{L}_{\mathrm{N}}} |\alpha_{\mathrm{u},\ell}|^2\sigma^2_{\mathrm{R}} \hat{\sigma}_{f_{k,\ell}}^2\mathbf{K}_{\bar{\mathbf{g}}_{\ell}}$\\
$\hat{\boldsymbol{\Sigma}}^{\rm sum}_k = \sum_{\ell\in\mathcal{L}_{\rm N}}\hat{\boldsymbol{\Sigma}}^{\rm sum}_{k,\ell} = \sum_{\ell\in \mathcal{L}_{\mathrm{N}}} |\alpha_{\mathrm{u},\ell}|^2\left( |\hat{e}_{\mathrm{R},\ell}|^2+\sigma^2_{\mathrm{R}} \right)\hat{\sigma}_{f_{k,\ell}}^2\boldsymbol{\Sigma}_{\bar{\mathbf{g}}_{\ell}}$,\quad
$\bar{\boldsymbol{\Sigma}}^{\rm sum}_k = \sum_{\ell\in\mathcal{L}_{\rm N}}\bar{\boldsymbol{\Sigma}}^{\rm sum}_{k,\ell} = \sum_{\ell\in \mathcal{L}_{\mathrm{N}}} |\alpha_{\mathrm{u},\ell}|^2\left( |\hat{e}_{\mathrm{R},\ell}|^2+\sigma^2_{\mathrm{R}} \right)\sigma_{f_{k,\ell}}^2\boldsymbol{\Sigma}_{\bar{\mathbf{g}}_{\ell}}$
\\
\bottomrule
\end{tabular}
\end{table*}
\qed
\edit{
\subsection{Derivation of $\mathrm{SINR}_k$ for~\Cref{thm:SINR_ZF}}
\label{app:SINR_ZF}
\subsubsection{Derivation} To calculate the \ac{SINR}, we need a simplified expression of the above precoding matrix.
First, we assume that the large-scale fading between the \ac{BS} and repeaters are compensated by repeater amplification, i.e., $\beta_{\mathrm{R}} \approx \beta_{g_{\ell}}\alpha_\ell, \forall \ell$.
When $N$ and $L$ are large, we can write~\cite{2013_Hoydis_mMIMO}
\begin{align}
    \label{eq:approx_largeSystem}
    &\frac{1}{N}\hat{\mathbf{h}}^{\rm T}_{\mathrm{dl}, k}\hat{\mathbf{h}}^{\ast}_{\mathrm{dl}, k} - \frac{1}{N}\mathrm{Tr}\left\{ \boldsymbol{\Sigma}_{\hat{\mathbf{h}}_{\mathrm{dl}, k}} \right\}\rightarrow 0.
\end{align}
Different from the conventional massive \ac{MIMO}, the off-diagonal elements $\frac{1}{N}\hat{\mathbf{h}}^{\rm T}_{\mathrm{dl}, k}\hat{\mathbf{h}}^{\ast}_{\mathrm{dl}, j}, \forall j\neq k$ 
do not converge to $0$ due to the common channel from the \ac{BS} to repeaters.
Although the inner products between different users do not vanish and scale as $\mathcal{O}(L)$, they remain much smaller than the diagonal terms, which scale as $\mathcal{O}(L^2)$.
Therefore, when the number of repeaters $L$ is sufficiently large, the diagonal elements of $\hat{\mathbf{H}}_{\mathrm{dl}}^{\rm T}\hat{\mathbf{H}}^{\ast}_{\mathrm{dl}}$ dominate.
The matrix can be well approximated by a diagonal matrix.
Based on the above discussion and assuming $N,L\gg K$, the inverse matrix in \eqref{eq:def_BF} can be approximated as a diagonal matrix expressed as
\begin{align}
   \label{eq:approx_inverse}
    \left( \hat{\mathbf{H}}_{\mathrm{dl}}^{\rm T}\hat{\mathbf{H}}^{\ast}_{\mathrm{dl}} \right)^{-1}\approx \mathrm{diag}\left( \mathrm{Tr}\{ \boldsymbol{\Sigma}_{\hat{\mathbf{h}}_{\mathrm{dl}, 1}} \}^{-1}, \dots, \mathrm{Tr}\{ \boldsymbol{\Sigma}_{\hat{\mathbf{h}}_{\mathrm{dl}, K}} \}^{-1} \right).
\end{align}
\par
To satisfy the transmit power constraint at the \ac{BS}, it is required to be $\mathbb{E}[\|\mathbf{v}_k\|^2]=1,~\forall k$.
Similar to \cite{Adve_TCOM}, the average power of the approximated \ac{ZF} precoder can be obtained as $P_{\mathrm{ZF}, k} \approx \frac{N}{(N-K) \mathrm{Tr}\left\{ \boldsymbol{\Sigma}_{\hat{\mathbf{h}}_{\mathrm{dl},k}} \right\}}.$
With this, we calculate the normalized \ac{ZF} precoder for the $k$-th \ac{UE} as $\mathbf{v}_k = \sqrt{\frac{N-K}{N\mathrm{Tr}\left\{ \boldsymbol{\Sigma}_{\hat{\mathbf{h}}_{\mathrm{dl},k}} \right\}}}\hat{\mathbf{h}}_{\mathrm{dl},k}^{\ast} = \alpha_k\hat{\mathbf{h}}_{\mathrm{dl},k}^{\ast}$.
Using this approximation, we can now evaluate the \ac{SE} with \ac{ZF}.
The beamforming vector $\mathbf{v}_k$ above 
 is obtained by scaling the \ac{MRT} beam with a factor $\alpha$; therefore, $\mathrm{G}_k$, $\mathrm{BI}_k$, and $\mathrm{CI}_k$ are identical to the expressions given in Appendix \ref{app:SINR_general}.
On the other hand, by utilizing the \ac{ZF} beam, the interference corresponding to the estimated channel coefficients can be completely suppressed. Then, the multi-user interference term is rewritten as:
\begin{align}
  \label{eq:ZF_multiUE}
  \mathbf{h}_{\mathrm{dl}, k}^{\rm T}\mathbf{v}_n &= \hat{\mathbf{h}}_{\mathrm{dl}, k}^{\rm T}\mathbf{v}_n + \tilde{\mathbf{h}}_{\mathrm{dl}, k}^{\rm T}\mathbf{v}_n \approx \alpha_n\tilde{\mathbf{h}}_{\mathrm{dl}, k}^{\rm T}\hat{\mathbf{h}}_{\mathrm{dl},n}^{\ast}.
\end{align}
Based on the above expression, the inter-\ac{UE} interference term $\mathrm{MI}_k$ can be written as $\mathrm{MI}_k = \sum\nolimits_{n \neq k}{\rho\eta_{n}}|\alpha_n|^2\mathbb{E}\left[\left|\tilde{\mathbf{h}}_{\mathrm{dl}, k}^{\rm T}\hat{\mathbf{h}}_{\mathrm{dl}, n}^{*}\right|^2\right]$.
Since the expectation $\mathbb{E}[|\tilde{\mathbf{h}}_{\mathrm{dl}, k}^{\rm T}\hat{\mathbf{h}}_{\mathrm{dl}, n}^{*}|^2]$ corresponding to the beam for the $n$-th UE is identical to the \ac{MRT} case.
Finally, by combining these computed terms, we obtain~\cref{thm:SINR_ZF}.\qed
\subsubsection{Numerical Evaluation on Approximation Accuracy}
The aforementioned closed-form expression is based on the approximation in~\eqref{eq:approx_inverse} in the large-antenna regime, which relies on the favorable propagation property, implying that the equivalent channels between different users become asymptotically orthogonal as $N$ increases. To quantify the accuracy of this approximation for finite $N$, we have evaluated the behavior of the Gram matrix $\hat{\mathbf{H}}_{\mathrm{dl}}^{\rm T}\hat{\mathbf{H}}^{\ast}_{\mathrm{dl}}$ (specifically, the convergence of its off-diagonal elements to zero) as a function of $N$.
\par
Fig.~\ref{fig:heatmap_ZF} illustrates the heatmaps of the normalized power of the Gram matrix $\hat{\mathbf{H}}_{\mathrm{dl}}^{\rm T}\hat{\mathbf{H}}^{\ast}_{\mathrm{dl}}$ with different values of $N$.
Here, the channel power of each user is normalized such that the maximum value equals $1$~(i.e., $0$ dB).
We observe that, when $N=16$, noticeable off-diagonal components exist.
However, as $N$ increases to $64$ and $256$, the off-diagonal elements significantly diminish, and the matrix clearly converges toward a strict diagonal matrix even with the finite number of antennas. These results explicitly quantify the accuracy of the large-antenna regime approximation, confirming its validity and tightness under practical antenna configurations.}
\subsection{Useful Result}\label{app:results}
\begin{res}\label{res:5}
    For a random vector $\mathbf{x}= \sum_{\ell=1}^L \mathbf{x}_{\ell} = \sum_{\ell=1}^L\mathbf{a}_{\ell}b_{\ell}$, where $\mathbf{a}_{\ell}\sim\mathcal{CN}(\mathbf{0}, \mathbf{R}_{\ell})$ and $b_{\ell}\sim\mathcal{CN}(0, \sigma_{\ell}^2)$, a matrix $\mathbf{Z}$ of compatible dimensions, and $\mathbf{R} = \sum_{\ell\in\mathcal{L}_{\rm N}}\sigma_\ell^2 \mathbf{R}_{\ell}$,
    \begin{align}
      &\mathbb{E}\left[ \left| \mathbf{x}^{\rm H}\mathbf{Zx} \right|^2 \right] = \left| \mathrm{Tr}\left\{ \mathbf{RZ} \right\} \right|^2 + \mathrm{Tr}\left\{ \mathbf{RZRZ}^{\rm H} \right\}\nonumber\\
      &\hspace{5ex} + \sum_{\ell=1}^L \sigma_{\ell}^4 \left| \mathrm{Tr}\left\{ \mathbf{R}_{\ell}\mathbf{Z} \right\} \right|^2 + \sigma_{\ell}^4\mathrm{Tr}\left\{ \mathbf{R}_{\ell} \mathbf{Z} \mathbf{R}_{\ell} \mathbf{Z}^{\rm H} \right\},
    \end{align}
    where
    \begin{subequations}
      \begin{align*}
        &\mathbb{E}\left[ \left| \mathbf{x}_{\ell}^{\rm H}\mathbf{Z}\mathbf{x}_{\ell} \right|^2 \right] = 2\sigma_{\ell}^4\left( \left|\mathrm{Tr}\left\{ \mathbf{R}_{\ell} \mathbf{Z} \right\}\right|^2 + \mathrm{Tr}\left\{ \mathbf{R}_{\ell} \mathbf{Z} \mathbf{R}_{\ell} \mathbf{Z}^{\rm H} \right\} \right),\\
        &\mathbb{E}\left[ \left( \mathbf{x}_{\ell}^{\rm H}\mathbf{Z}\mathbf{x}_{\ell} \right)^{\rm H}\left( \mathbf{x}_{m}^{\rm H}\mathbf{Z}\mathbf{x}_{m} \right) \right] = \sigma_{\ell}^2\sigma_{m}^2 \mathrm{Tr}\left\{ \mathbf{R}_{\ell}\mathbf{Z}^{\rm H} \right\}\mathrm{Tr}\left\{ \mathbf{R}_{m}\mathbf{Z} \right\},\\
        &\mathbb{E}\left[ \left| \mathbf{x}_{\ell}^{\rm H}\mathbf{Zx}_{n} \right|^2 \right] = \sigma_{\ell}^2\sigma_n^2 \mathrm{Tr}\left\{ \mathbf{R}_{\ell}\mathbf{ZR}_{n}\mathbf{Z}^{\rm H} \right\}.
      \end{align*}
    \end{subequations}
\end{res}
Proofs of the above result can be obtained using Isserlis' (Wick's) theorem~\cite{1918_Isserlis_theorem}.

\ifCLASSOPTIONcaptionsoff
\newpage
\fi
\bibliographystyle{IEEEtran.bst}
\typeout{}
\bibliography{IEEEabrv.bib, Bibliography_list.bib}

@inproceedings{Ueda2026Calibration,
author = {Kohei Ueda and Anubhab Chowdhury and Koji Ishibashi and Erik G. Larsson},
title = {Repeater-Assisted Massive {MIMO} Downlink Performance with Calibration Errors},
booktitle = {Proc. 34th Eur. Signal Process. Conf.},
year = {2026},
note = {accepted for presentation},
eprint = {2606.14412},
archivePrefix = {arXiv},
primaryClass = {eess.SP},
url = {https://arxiv.org/abs/2606.14412}
}

@ARTICLE{Anubhab_Erik_ISAC_Repeater,
  author={Chowdhury, Anubhab and Larsson, Erik G.},
  journal={IEEE Wireless Commun. Lett.}, 
  title={On the Performance of Dual-Antenna Repeater-Assisted Bi-Static {MIMO} {ISAC}}, 
  year={2026},
  volume={15},
  number={},
  pages={2468-2472},
  doi={10.1109/LWC.2026.3679730},
  ISSN={2162-2345},
  month={},}

@INPROCEEDINGS{Martin_Anubhab_Erik_ICASSP,
  author={Andersson, Martin and Chowdhury, Anubhab and Larsson, Erik G.},
  booktitle={Proc. IEEE Int. Conf. Acoust. Speech Signal Process.(ICASSP)}, 
  title={Is Repeater-Assisted Massive {MIMO} Compatible with Dynamic {TDD}?}, 
  year={2026},
  volume={},
  number={},
  pages={22322-22326},
  doi={10.1109/ICASSP55912.2026.11461710},
  ISSN={2379-190X},
  month={May},}

@ARTICLE{Adve_TCOM,
  author={Minasian, Arin and Shahbazpanahi, Shahram and Adve, Raviraj S.},
  journal=IEEE_J_COM, 
  title={Distributed Massive {MIMO} Systems With Non-Reciprocal Channels: Impacts and Robust Beamforming}, 
  year={2018},
  volume={66},
  number={11},
  pages={5261-5277},
  doi={10.1109/TCOMM.2018.2859937},
  ISSN={1558-0857},
  month={Nov.},}

@INPROCEEDINGS{Erik_EUSIPCO,
      author = {Åkesson, Henrik and Osorio, Diana P. M.  and Larsson, Erik G.},
      booktitle ={Proc. IEEE Eur. Signal Process. Conf.},
      title = {Impact of Network-Controlled Repeaters in Integrated Sensing and Communication Systems},
      year = {2025},
      month = {Sep.},
 }

@INPROCEEDINGS{Yiming_PIMRC,
  author={Ma, Yiming and Zhu, Dengkui and Li, Boyu and Liang, Ping},
  booktitle={Proc. IEEE 26th Annu. Int. Symp. Pers., Indoor, Mobile Radio Commun. (PIMRC)}, 
  title={Channel estimation error and beamforming performance in repeater-enhanced massive {MIMO} systems}, 
  year={2015},
  volume={},
  number={},
  pages={672-677},
  doi={10.1109/PIMRC.2015.7343383},
  ISSN={},
  month={Aug.},}

@INPROCEEDINGS{Ozan_repeaters,
  author={Topal, Ozan Alp and others},
  booktitle={Proc. IEEE Int. Symp. Model. Optim. Mobile, Ad Hoc, Wireless Netw. (WiOpt)}, 
  title={Fair and Energy-Efficient Activation Control Mechanisms for Repeater-Assisted Massive {MIMO}}, 
  year={2025},
  volume={},
  number={},
  pages={1-7},
  doi={10.23919/WiOpt66569.2025.11123200},
  ISSN={2690-3342},
  month={May}
}

@ARTICLE{Luo_Calibration,
  author={Luo, Xiliang},
  journal=IEEE_J_WCOM, 
  title={Multiuser Massive {MIMO} Performance With Calibration Errors}, 
  year={2016},
  volume={15},
  number={7},
  pages={4521-4534},
  doi={10.1109/TWC.2016.2542135},
  ISSN={1558-2248},
  month={Jul.},}

@book{Marzetta_Larsson_Yang_Ngo_2016, place={Cambridge}, title={Fundamentals of Massive MIMO}, publisher={Cambridge University Press}, author={Marzetta, Thomas L. and Larsson, Erik G. and Yang, Hong and Ngo, Hien Quoc}, year={2016}}

@ARTICLE{Sara_Vieira_Erik_Mag,
  author={Willhammar, Sara and Iimori, Hiroki and Vieira, Joao and Sundström, Lars and Tufvesson, Fredrik and Larsson, Erik G.},
  journal=IEEE_M_COM, 
  title={Achieving Distributed {MIMO} Performance with Repeater-Assisted Cellular Massive {MIMO}}, 
  year={2025},
  volume={63},
  number={3},
  pages={114-119},
  doi={10.1109/MCOM.001.2400332},
  ISSN={1558-1896},
  month={Mar.},}

@ARTICLE{Erik_WCL,
  author={Larsson, Erik G. and Vieira, Joao and Frenger, Pål},
  journal={IEEE Wireless Commun. Lett.}, 
  title={Reciprocity Calibration of Dual-Antenna Repeaters}, 
  year={2024},
  volume={13},
  number={6},
  pages={1606-1610},
  doi = {10.1109/LWC.2024.3382929},
  ISSN={2162-2345},
  month={Jun.},}

@ARTICLE{Byoung_Magazine,
  author={Wen, Chao-Kai and Tsai, Lung-Sheng and Shojaeifard, Arman and Liao, Pei-Kai and Wong, Kai-Kit and Chae, Chan-Byoung},
  journal={IEEE Commun. Stand. Mag.}, 
  title={Shaping a Smarter Electromagnetic Landscape: {IAB}, {NCR}, and {RIS} in {5G} Standard and Future {6G}}, 
  year={2024},
  volume={8},
  number={1},
  pages={72-78},
  doi = {10.1109/MCOMSTD.0008.2300036},
  ISSN={2471-2833},
  month={Mar.},}

@TechReport{3gpp,
  Title                    = {{New {WID} on {NR} network-controlled repeaters}},
  Author                 = {3GPP},
  Institution           = {3rd Generation Partnership Project {(3GPP)}},
  Year                     = {2022},
  Month                    = sep,
  Number                   = {{222673}},
  Type                     = {RP},
  Note                     = {{TSG RAN} meeting no. 97-e},
  Url                      = {https://www.3gpp.org/ftp/tsg_ran/TSG_RAN/TSGR_97e/Docs/RP-222673.zip},
  Urldate		   = {2023-06-16}
}

@ARTICLE{Sergiy_WCL,
  author={Dong, Kai and Yu, Hao and Taleb, Tarik and Sezgin, Aydin and Vorobyov, Sergiy A.},
  journal={IEEE Wireless Commun. Lett.}, 
  title={Network-Controlled Repeater Aided Time-Sensitive Communications in Urban Vehicular Networks}, 
  year={2025},
  volume={14},
  number={5},
  pages={1511-1515},
  doi={10.1109/LWC.2025.3547810},
  ISSN={2162-2345},
  month={May},}

@ARTICLE{2018_Emil_reciprocityError,
  author={Raeesi, Orod and Gokceoglu, Ahmet and Zou, Yaning and Björnson, Emil and Valkama, Mikko},
  journal=IEEE_J_COM, 
  title={Performance Analysis of Multi-User Massive {MIMO} Downlink Under Channel Non-Reciprocity and Imperfect {CSI}}, 
  year={2018},
  volume={66},
  number={6},
  pages={2456-2471},
  month={Jun.}
}

@ARTICLE{2013_Hoydis_mMIMO,
  author={Hoydis, Jakob and ten Brink, Stephan and Debbah, Merouane},
  journal=IEEE_J_JSAC, 
  title={Massive {MIMO} in the {UL/DL} of Cellular Networks: {How} Many Antennas Do We Need?}, 
  year={2013},
  volume={31},
  number={2},
  pages={160-171},
  month={Feb.}
}

@ARTICLE{2025_Jianan_repeater,
  author={Bai, Jianan and Chowdhury, Anubhab and Hansson, Anders and Larsson, Erik G.},
  journal={IEEE Trans. Wireless Commun.}, 
  title={Repeater Swarm-Assisted Cellular Systems: Interaction Stability and Performance Analysis}, 
  year={2026},
  volume={25},
  number={},
  pages={10018-10034},
  doi={10.1109/TWC.2025.3647294},
  ISSN={1558-2248},
  month={Jan.},}

@inproceedings{2001_CCCPoriginal,
  title        = {The Concave-Convex Procedure ({CCCP})},
  author       = {Yuille, Alan L. and Rangarajan, Anand},
  booktitle    = {Advances in Neural Information Processing Systems 14 (NIPS 2001)},
  pages        = {1033--1040},
  year         = {2001},
  address      = {Vancouver, Canada},
  publisher    = {MIT Press}
}

@ARTICLE{2018_Wei_FPpart1,
  author={Shen, Kaiming and Yu, Wei},
  journal={IEEE Trans. Signal Process.}, 
  title={Fractional Programming for Communication Systems—Part {I: Power} Control and Beamforming}, 
  year={2018},
  volume={66},
  number={10},
  pages={2616-2630},
  month = {May}
}

@misc{CVX,
  author       = {Michael Grant and Stephen Boyd},
  title        = {{CVX}: Matlab Software for Disciplined Convex Programming, version 2.2},
  howpublished = {\url{http://cvxr.com/cvx}},
  year         = {2020}
}

@ARTICLE{2017_Erik_NoPilot,
  author={Ngo, Hien Quoc and Larsson, Erik G.},
  journal={IEEE Trans. Wireless Commun.}, 
  title={No Downlink Pilots Are Needed in {TDD massive MIMO}}, 
  year={2017},
  volume={16},
  number={5},
  pages={2921-2935},
  month={May}
}

@ARTICLE{2017_Vieira_TWC,
  author={Vieira, Joao and Rusek, Fredrik and Edfors, Ove and Malkowsky, Steffen and Liu, Liang and Tufvesson, Fredrik},
  journal={IEEE Trans. Wireless Commun.}, 
  title={Reciprocity Calibration for Massive {MIMO: Proposal}, Modeling, and Validation}, 
  year={2017},
  volume={16},
  number={5},
  pages={3042-3056},
  month={May}
}

@ARTICLE{2014_Erik_Magazine,
  author={Larsson, Erik G. and Edfors, Ove and Tufvesson, Fredrik and Marzetta, Thomas L.},
  journal={IEEE Commun. Mag.}, 
  title={Massive {MIMO} for next generation wireless systems}, 
  year={2014},
  volume={52},
  number={2},
  pages={186-195},
  month={Feb.}
}

@ARTICLE{2017_CFvsSC,
  author={Ngo, Hien Quoc and Ashikhmin, Alexei and Yang, Hong and Larsson, Erik G. and Marzetta, Thomas L.},
  journal={IEEE Trans. Wireless Commun.}, 
  title={Cell-Free Massive {MIMO} Versus Small Cells}, 
  year={2017},
  volume={16},
  number={3},
  pages={1834-1850},
  month={Mar.}
}

@ARTICLE{2014_Caire_calibrationSync,
  author={Rogalin, R. and Bursalioglu, O. Y. and Papadopoulos, H. and Caire, G. and Molisch, A. F. and Michaloliakos, A. and Balan, V. and Psounis, K.},
  journal={IEEE Trans. Wireless Commun.}, 
  title={Scalable Synchronization and Reciprocity Calibration for Distributed Multiuser {MIMO}}, 
  year={2014},
  volume={13},
  number={4},
  pages={1815-1831},
  month={Apr.}}

@ARTICLE{2005_repeater_cellular,
  author={Patwary, M.N. and Rapajic, P.B. and Oppermann, I.},
  journal={IEEE Trans. Commun.}, 
  title={Capacity and coverage increase with repeaters in {UMTS} urban cellular mobile communication environment}, 
  year={2005},
  volume={53},
  number={10},
  pages={1620-1624},
  month={Oct.}
}

@ARTICLE{2007_repeater_WCDMA,
  author={Garcia-Lozano, Mario and Alonso, Luis and Casadevall, Fernando and Ruiz, Silvia and Correia, Luis M.},
  journal={IEEE Trans. Wireless Commun.}, 
  title={Enhanced Analysis of {WCDMA} Networks with Repeaters Deployment}, 
  year={2007},
  volume={6},
  number={9},
  pages={3429-3439},
  month={Sep.}
}

@ARTICLE{2010_repeater_LoSMIMO,
  author={Tsai, Lung-Sheng and Shiu, Da-shan},
  journal={IEEE Trans. Wireless Commun.}, 
  title={Capacity scaling and coverage for repeater-aided {MIMO} systems in line-of-sight environments}, 
  year={2010},
  volume={9},
  number={5},
  pages={1617-1627},
  month={May}}

@article{1918_Isserlis_theorem,
  author  = {Isserlis, Leon},
  title   = {On a Formula for the Product-Moment Coefficient of Any Order of a Normal Frequency Distribution in Any Number of Variables},
  journal = {Biometrika},
  volume  = {12},
  number  = {1-2},
  pages   = {134--139},
  year    = {1918},
  publisher = {Oxford University Press}
}

@inproceedings{2012_ARGOS,
  author={Shepard, Clayton and Yu, Hang and Anand, Narendra and Li, Li Erran and Marzetta, Thomas and Yang, Richard and Zhong, Lin},
  title     = {{ARGOS}: Practical Many-Antenna Base Stations},
  booktitle = {Proc. 18th Annual Int. Conf. Mobile Comput. Netw. (MobiCom)},
  year      = {2012},
  pages     = {53--64},
  publisher = {ACM},
  doi       = {10.1145/2348543.2348553}
}

@inproceedings{Ueda2026CalibrationDMIMO,
author = {Kohei Ueda and Anubhab Chowdhury and Koji Ishibashi and Erik G. Larsson},
title = {On Optimal Strategies for Joint Reciprocity Calibration in Distributed {MIMO}},
booktitle = {Proc. 34th Eur. Signal Process. Conf.},
year = {2026},
note = {accepted for presentation},
eprint = {2606.14419},
archivePrefix = {arXiv},
primaryClass = {eess.SP},
url = {https://arxiv.org/abs/2606.14419}
}

@INPROCEEDINGS{Ueda2026TDDvsFDD,
  author={Ueda, Kohei and Arai, Kabuto and Ishibashi, Koji},
  booktitle={IEEE Int. Conf. Acoust., Speech Signal Process. (ICASSP)}, 
  title={Performance of Repeater-Assisted Massive {MIMO} Systems: {TDD vs FDD}}, 
  year={2026},
  volume={},
  number={},
  pages={22307-22311}
}

@book{2004_Boyd_Convex,
place={Cambridge},
title={Convex Optimization},
publisher={Cambridge University Press},
author={Boyd, Stephen and Vandenberghe, Lieven},
year={2004}
}

@ARTICLE{2026_repeater_calibration_MMSE,
  author={Hara, Shoma and others},
  journal={IEEE Trans. Wireless Commun.}, 
  title={Reciprocity Calibration of Dual-Antenna Repeaters via {MMSE} Estimation}, 
  year={2026},
  volume={25},
  number={},
  pages={21244-21260}
}

@INPROCEEDINGS{2026_repeater_OFDM,
  author={Evg{\"u}r, Do{\u{g}}a and others},
  booktitle={2026 IEEE Int. Conf. Acoust., Speech, Signal Process. (ICASSP)}, 
  title={Capacity Analysis of {OFDM} Systems with a Swarm of Network-Controlled Repeaters}, 
  year={2026},
  volume={},
  number={},
  pages={22327-22331}
}

@INPROCEEDINGS{2026_iimori_repeater_diversity,
  author={Iimori, Hiroki and Hama, Yuto},
  booktitle={IEEE 37th Int. Symp. Personal, Indoor, Mobile Radio Commun. (PIMRC)}, 
  title={Repeater-Assisted {MIMO} Can Also Boost Frequency Diversity: {A} Semi-Analytic Study}, 
  year={2026},
  volume={},
  number={},
  pages={1-6}
}

@INPROCEEDINGS{2026_ueda_VTC,
  author    = {Kohei Ueda and Koji Ishibashi},
  title     = {Reciprocity-Aware Beamforming Design for Repeater-Assisted Massive {MIMO} Systems},
  booktitle = {Proc. IEEE 104th Veh. Technol. Conf. (VTC2026-Fall)},
  pages     = {1-5},
  year      = {2026}
}

@misc{2026_repeater_Mag,
      title={Physical-Layer Aspects of Repeater-Assisted {MIMO}}, 
      author={Diana P. M. Osorio and others},
      year={2026},
      eprint={2609.29846},
      archivePrefix={arXiv},
      primaryClass={eess.SP},
      url={https://arxiv.org/abs/2609.29846}, 
}

@STRING{IEEE_J_JSAC       = "{IEEE} J. Sel. Areas Commun."}

@STRING{IEEE_J_COM        = "{IEEE} Trans. Commun."}

@STRING{IEEE_J_WCOM       = "{IEEE} Trans. Wireless Commun."}

@STRING{IEEE_M_COM        = "{IEEE} Commun. Mag."}
\end{document}